\documentclass[12pt, a4paper]{article}

\usepackage[utf8]{inputenc}
\usepackage[margin=2.5cm]{geometry}
\usepackage{amsmath, amssymb, amsthm, mathtools}
\usepackage{hyperref}
\usepackage{xcolor}
\usepackage{listings}
\usepackage{booktabs}
\usepackage{array}
\usepackage{graphicx}
\graphicspath{{figures/}}
\usepackage{enumitem}
\usepackage{microtype}
\usepackage{tcolorbox}
\usepackage{tikz}
\usepackage{bbm}
\usepackage[T1]{fontenc}
\usepackage{lmodern}
\usepackage{caption}
\usepackage{dsfont}

\usepackage[numbers, sort&compress]{natbib}

\usepackage{amsmath}
\usepackage{amssymb}
\usepackage{amsthm}
\usepackage{mathrsfs}
\usepackage{siunitx}

\hypersetup{
  colorlinks=true,
  linkcolor=blue!60!black,
  citecolor=green!50!black,
  urlcolor=blue!70!black,
}

\usepackage{bm}

\definecolor{codebg}{rgb}{0.97,0.97,0.97}
\definecolor{codeframe}{rgb}{0.80,0.80,0.80}
\definecolor{pystr}{rgb}{0.13,0.55,0.13}
\definecolor{pycom}{rgb}{0.50,0.50,0.50}
\definecolor{pykw}{rgb}{0.00,0.00,0.60}
\definecolor{pynum}{rgb}{0.50,0.00,0.50}

\lstdefinestyle{pycode}{
  language=Python,
  backgroundcolor=\color{codebg},
  frame=single,
  rulecolor=\color{codeframe},
  basicstyle=\ttfamily\small,
  keywordstyle=\color{pykw}\bfseries,
  stringstyle=\color{pystr},
  commentstyle=\color{pycom}\itshape,
  numberstyle=\tiny\color{pycom},
  numbers=left,
  numbersep=8pt,
  tabsize=4,
  showstringspaces=false,
  breaklines=true,
  breakatwhitespace=true,
  captionpos=b,
  belowskip=0.5em,
  aboveskip=0.5em,
}
\newcommand{\jaxvacua}{\texttt{jaxvacua}}

\newcommand{\I}{\mathrm{i}}
\newcommand{\cM}{\mathcal{M}}

\def\p{\partial}
\def\Li{\operatorname{Li}}
\newcommand{\kom}{\, ,\quad}

\newcommand{\ov}{\overline}
\newcommand{\ee}{\mathrm{e}}

\usepackage{hyperref}

\begin{document}
	
	\pagestyle{plain}

	\makeatletter
	\@addtoreset{equation}{section}
	\makeatother
	\renewcommand{\theequation}{\thesection.\arabic{equation}}
	\pagestyle{empty}
	\begin{flushright}
        \end{flushright}
	\vspace{0.5cm}
	 
	\begin{center}
		
		{{\LARGE \bf Conifold Cartography and Monodromy\\[3.6mm] 
		Staircases in the Flux Landscape}\\[6.5mm]
		{\large \emph{}}\\[6mm]
		}

	\end{center}

	\begin{center}
		\scalebox{0.95}[0.95]{{\fontsize{14}{30}\selectfont Andreas Schachner$^{a,b}$}}
	\end{center}

	\begin{center}
		\vspace{0.25 cm}
		\textsl{$^{a}$Institute for Theoretical Physics, Heidelberg University, Philosophenweg 19, 69120~Heidelberg, Germany}\\[0.5em]
		\textsl{$^{b}$Department of Physics, Cornell University, Ithaca, NY 14853 USA}
  
		\vspace{1cm}
		\normalsize{\bf Abstract} \\[8mm]
		
	\end{center}

	\begin{center}
		\begin{minipage}[h]{15.0cm}

		We develop scalable methods for constructing flux compactifications of 
		Type IIB string theory on orientifolds
        of Calabi--Yau threefold hypersurfaces in which a subset of 
        complex structure moduli are stabilised close to conifold loci.
        We combine an analytic approximation for the conifold modulus with
        a numerical solution of the full flux $F$-term equations.
        Using \texttt{jaxvacua}, we find $251{,}678$ $F$-flat solutions
        with non-zero three-form flux through the vanishing cycle across
        $1{,}536$ coni-LCS limits with $h^{1,2}=2,3,4,5$. 
        As a second application, we use monodromies to trace vacua across branches of the multi-valued scalar potential.
        In multi-parameter models we find $89$ monodromy-connected
sequences comprising $1{,}451$ minima. These include finite
arithmetic cycles and chains that extend across flop walls into adjacent chambers of the extended Kähler cone of the mirror Calabi--Yau threefold. 
        
		\end{minipage}
	\end{center}
    \vfill
    \today
    \newpage
	
    \setcounter{page}{1}
    \pagestyle{plain}
    \renewcommand{\thefootnote}{\arabic{footnote}}
    \setcounter{footnote}{0}
    \setcounter{tocdepth}{2}
	\tableofcontents

\section{Introduction}
\label{sec:intro}

Flux compactifications of Type~IIB string theory provide a particularly explicit setting in which discrete ultraviolet data determine a four-dimensional effective field theory (EFT). Quantised three-form fluxes generate a superpotential \cite{Gukov:1999ya} and can stabilise the axio-dilaton and complex structure moduli at tree level~\cite{Giddings:2001yu}, see \cite{Douglas:2006es} for a review. Constructing such vacua nevertheless remains a demanding problem. The periods of the holomorphic three-form are generally multi-valued functions over complex structure moduli space, while the fluxes are constrained by integrality \cite{Bousso:2000xa} and the D3-brane tadpole \cite{Giddings:2001yu}. Explicit calculations must therefore combine detailed geometric information with a search over discrete fluxes.

The problem becomes especially interesting near singular loci in complex structure moduli space.
At a conifold locus, one or more three-cycles collapse at
finite distance in complex structure moduli space.
In the parent Type~IIB compactification, a D3-brane wrapped on the vanishing cycle becomes massless at this locus~\cite{Candelas:1989js,Strominger:1995cz}. The singularity is reflected in the period vector.
We denote by
\begin{equation}\label{eq:zcf_intro} 
    z_{\mathrm{cf}} = \int_{\gamma_{\mathrm{cf}}}\Omega
\end{equation}
the period over the vanishing cycle $\gamma_{\mathrm{cf}}$.
The period over a dual cycle has the local form
\begin{equation}
\label{eq:conifold_period_intro}
    \mathcal{F}_{\mathrm{cf}}=\frac{n_{\mathrm{cf}}}{2\pi\I}\,
    z_{\mathrm{cf}} \ln\left(-2\pi\I z_{\mathrm{cf}}\right)+
    \mathcal{F}_{\mathrm{cf}}^{\mathrm{reg}}\, ,
\end{equation}
up to holomorphic terms contained in $\mathcal{F}_{\mathrm{cf}}^{\mathrm{reg}}$. Here $n_{\mathrm{cf}}$ is the multiplicity of the vanishing homology class.
The logarithm in \eqref{eq:conifold_period_intro} enters the $F$-term equation for $z_{\mathrm{cf}}$ if the RR and NSNS fluxes through the vanishing cycle do not both vanish. For suitable fluxes, this equation stabilises $z_{\mathrm{cf}}$ at an exponentially small value~\cite{Giddings:2001yu}. When the local geometry admits a Klebanov--Strassler throat~\cite{Klebanov:2000hb}, the deformation sets the hierarchy between the tip of the throat and the bulk~\cite{Randall:1999ee,Randall:1999vf,Verlinde:1999fy,Giddings:2001yu}.

Conifold loci are also distinguished statistically. In the continuous flux approximation, the vacuum index density has an integrable enhancement near a generic conifold degeneration~\cite{Douglas:2003um,Ashok:2003gk,Denef:2004ze}. Early searches in low-dimensional moduli spaces confirmed that many flux vacua lie close to such loci~\cite{Giryavets:2003vd,Giryavets:2004zr,Conlon:2004ds,DeWolfe:2004ns,Eguchi:2005eh}. These results establish that conifold regions are important parts of the flux landscape, but do not provide a concrete procedure to construct the corresponding vacua in general multi-parameter compactifications where the period expansion remains under control.

Substantial progress was made in \cite{Demirtas:2020ffz,Alvarez-Garcia:2020pxd}, where the period vector was determined in the regime in which one modulus approaches a conifold locus while the remaining moduli stay at large complex structure. We refer to this mixed regime as the \emph{coni-LCS limit}.
Both works constructed vacua with exponentially small
$|W_0|$ in examples with three complex structure moduli.
A central ingredient was a restricted flux ansatz inspired by the seminal work \cite{Demirtas:2019sip} for which the leading bulk superpotential vanishes, see \cite{McAllister:2025qwq} for a recent comprehensive review. These so-called \emph{conifold perturbatively flat vacua} (coni-PFVs) have since become an important input for explicit moduli stabilisation constructions~\cite{McAllister:2024lnt,McAllister:2025qwq,Compagnin:2026pwm}.
This class of solutions demonstrates the analytic power of the coni-LCS limit, but it leaves a broader question open. How can the local coni-LCS geometry be turned into a systematic and quantitatively controlled construction of large ensembles of near-conifold vacua once the coni-PFV restrictions are relaxed? Answering this question requires treating the bulk and conifold sectors simultaneously.

In this work, we develop such a construction. We begin by deriving the coni-LCS prepotential and period vector from mirror symmetry for a specified conifold class.
We then obtain an analytic approximation for the stabilised conifold modulus that includes the Kähler-covariant correction generated by the bulk superpotential.
We combine this analytic description with an ISD-guided search for vacua with quantised fluxes building on \cite{Dubey:2023dvu}. The analytic conifold solution provides an inexpensive initial estimate, while the final vacuum is obtained by solving the complete $F$-term equations. This separation allows the local approximation to be tested directly against the numerical solution rather than assumed to be accurate.

Using this method, we construct $251{,}678$ $F$-flat vacua across $1{,}536$ coni-LCS limits in explicit orientifolds satisfying $h^{1,2}_{+}=0$ and $h_{-}^{1,2}=2,3,4,5$.
The orientifold data and the associated conifold limits are
available through \texttt{stringforge} and the accompanying
Calabi--Yau database~\cite{Schachner:2026stringforge,Schachner:2026cydatabase}.
All solutions satisfy $|z_{\mathrm{cf}}|\lesssim 10^{-2}$, and the smallest conifold modulus in the catalogue is approximately $1.35\times10^{-10}$.
For a representative sample of coni-LCS limits, we find
that the analytic approximation reproduces the numerical
conifold modulus with a median relative error below one per cent.
The hierarchy between the conifold and bulk moduli also allows
us to investigate the effective theory obtained by integrating
out the heavy conifold direction. We compare the lightest mass
computed by differentiating through the analytic conifold
profile with an independent determination based on the Schur
complement of the full Hessian.

As a second application, we use Picard--Lefschetz monodromy \cite{milnor1968singular,Clemens1977} of Eq.~\eqref{eq:conifold_period_intro} to investigate how flux vacua are organised across the sheets of the multi-valued scalar potential.
Connected sequences of minima were first exhibited in the mirror~quintic~\cite{Danielsson:2006xw} and were subsequently studied in the context of field dynamics, and vacuum tunnelling~\cite{Danielsson:2006xw,Chialva:2007sv,Johnson:2008kc,Ahlqvist:2010ki,Braun:2011av}. 
We revisit the mirror quintic staircase of \cite{Danielsson:2006xw} using a globally continued period vector and consistent integral chart transformations. We recover two minima that were not obtained in the original scan of \cite{Danielsson:2006xw} and obtain a certified sequence of nineteen consecutive sheets, comprising thirteen supersymmetric and six stable non-supersymmetric minima. 
We then extend this analysis to multi-parameter models,
constructing sequences of minima related by successive
conifold monodromies.
We distinguish three complementary classes: finite arithmetic cycles dominated by rational translations of the axions; non-arithmetic chains that remain within a single LCS phase and exhibit substantial multi-field backreaction; and phase-spanning non-arithmetic chains that continue across a flop wall into an adjacent mirror phase. Altogether, we identify $89$ chains comprising $1{,}451$ minima across several orientifolds.

The remainder of this paper is organised as follows. In \S\ref{sec:background}, we review Type~IIB flux compactifications and fix our conventions.
In \S\ref{sec:coniLCS_flux}, we derive 
the coni-LCS prepotential, period vector, and local flux superpotential. Section~\ref{sec:jaxvacua-conilcs} describes their implementation in \texttt{jaxvacua} and benchmarks the general construction against the restricted coni-PFV solutions. In \S\ref{sec:coniLCS-catalogue}, we present the coni-LCS catalogue, compare it with the LCS ensemble of \cite{Schachner:2026jaxvacua}, validate the analytic conifold profile, and analyse the reduced theory obtained by integrating out the conifold modulus. In \S\ref{sec:monodromy-staircases}, we study the organisation of vacua across monodromy sheets, including the mirror quintic benchmark and multi-parameter staircases. We conclude in \S\ref{sec:outlook}.

\section{Type~IIB flux vacua in the coni-LCS regime}
\label{sec:background}

This section fixes the conventions and geometric assumptions needed for the construction developed in the remainder of the paper. We keep the review of flux compactifications deliberately brief, because a more detailed account and the corresponding software implementation are given in the accompanying \texttt{jaxvacua} paper \cite{Schachner:2026jaxvacua}. The discussion here is instead organised around the additional ingredient required in the present work: a controlled analytic continuation from a large complex structure (LCS) patch to a finite-distance conifold locus.
The resulting coni-LCS description is local. It applies to a specified class of conifold degenerations for which the vanishing period can be identified by mirror symmetry with the complexified area of a shrinking curve class on the mirror.

\subsection{Calabi--Yau flux compactifications}
\label{sec:flux_vacua}

We consider ten-dimensional Type~IIB superstring theory compactified on an O3/O7 orientifold
$X_{\mathcal{O}}=X/\mathcal{I}$
of a Calabi--Yau threefold $X$, where $\mathcal{I}$ is a holomorphic and isometric involution and
$h^{1,2}_+=0$.\footnote{In the explicit examples in \S\ref{sec:coniLCS-catalogue}, we additionally impose $h^{1,1}_-=0$ and local cancellation of the D7-brane tadpole. 
In this case, the contribution $Q_{O}$ to the D3-tadpole \eqref{eq:D3tadpole} from localised sources is simply given by $Q_{O}=h^{1,1}+h^{1,2}+2$.}
The condition $h^{1,2}_+=0$ implies that all complex structure deformations lie in the orientifold-odd sector and survive as four-dimensional chiral multiplets. Throughout, we focus on the axio-dilaton
$\tau=C_0+\I\,\mathrm{e}^{-\phi}$
and the complex structure moduli
$z^a$, with $a,b=1,\ldots,h^{2,1}_-$.

We choose a symplectic basis of three-cycles
$\{\Sigma_I,\Sigma^I\}\subset H_3(X,\mathbb{Z})$,
together with Poincar\'e-dual three-forms
$\{\alpha^I,\beta_I\}$.
Our convention for the symplectic pairing is
\begin{equation}
    \int_X \alpha^I\wedge\beta_J=-\delta^I{}_J\, ,
    \qquad
    \int_X \alpha^I\wedge\alpha^J=
    \int_X \beta_I\wedge\beta_J=0\, ,
    \qquad
    I,J=0,\ldots,h^{2,1}_-\, .
\end{equation}
With this convention, the holomorphic three-form $\Omega$ has the expansion
\begin{equation}
    \Omega=-\mathcal{F}_I\alpha^I+X^I\beta_I\, ,
\end{equation}
and its periods are
\begin{equation}\label{eq:perdef}
    X^I=\int_X\Omega\wedge\alpha^I\, ,
    \qquad
    \mathcal{F}_I=\int_X\Omega\wedge\beta_I\, ,
\end{equation}
which we collect in the period vector
\begin{equation}\label{eq:PeriodVecGen}
    \bm{\Pi}=
    \left(
    \begin{array}{c}
        \mathcal{F}_I\\[0.3em]
        X^I
    \end{array}
    \right)\, .
\end{equation}
The $X^I$ are homogeneous coordinates on a local patch of complex structure moduli space. On the patch $X^0\neq0$, we introduce affine coordinates
\begin{equation}
    z^a=\frac{X^a}{X^0}\, ,
    \qquad
    a=1,\ldots,h^{1,2}\, ,
\end{equation}
and fix the projective normalisation by setting $X^0=1$. Locally, in a symplectic frame admitting special coordinates, the remaining periods are generated by a holomorphic prepotential $F(z^{a})$,
\begin{equation}
    \mathcal{F}_a(z^{a})
    =
    \partial_{z^a}F(z^{a})\, ,
    \qquad
    \mathcal{F}_0(z^{a})
    =
    2F(z^{a})-z^a\partial_{z^a}F(z^{a})\, .
\end{equation}

We next turn on quantised background fluxes $(\bm{f},\bm{h})$ for the RR and NSNS three-form field strengths, $F_3$ and $H_3$. Their integral quanta are assembled into the vectors
\begin{equation}
\label{eq:fluxdef}
    \bm{f}=
    \left(
    \begin{array}{c}
        \bm{f}_{1}\\[0.2em]
        \bm{f}_{2}
    \end{array}
    \right)\, ,
    \qquad
    \bm{h}=
    \left(
    \begin{array}{c}
        \bm{h}_{1}\\[0.2em]
        \bm{h}_{2}
    \end{array}
    \right)\, ,
    \qquad
    \bm{f},\bm{h}\in\mathbb{Z}^{b_3}\, ,
\end{equation}
where $b_3(X)=2(h^{1,2}(X)+1)$. In the chosen symplectic basis, the RR components are
\begin{equation}\label{eq:fcomp}
    \bm{f}_{1}=\left(P_0,\ldots,P_{h^{1,2}}\right)^{\mathsf T}
    \kom
    \bm{f}_{2}=\left(M^0,\ldots,M^{h^{1,2}}\right)^{\mathsf T}\, ,
\end{equation}
while the NSNS components are
\begin{equation}\label{eq:hcomp}
    \bm{h}_{1}=\left(K_0,\ldots,K_{h^{1,2}}\right)^{\mathsf T}
    \kom
    \bm{h}_{2}=\left(H^0,\ldots,H^{h^{1,2}}\right)^{\mathsf T}\, .
\end{equation}
In this basis, we have
\begin{equation}
    F_3=-P_I\alpha^I+M^I\beta_I\, ,
    \qquad
    H_3=-K_I\alpha^I+H^I\beta_I\, .
\end{equation}
The fluxes induce D3-brane charge
\begin{equation}
\label{eq:fluxtadpole}
    N_{\mathrm{flux}}
    =
    \int_X F_3\wedge H_3
    =
    \bm{f}^{\;\mathsf T}\cdot\Sigma\cdot\bm{h}\, ,
    \qquad
    \Sigma=
    \left(
    \begin{array}{cc}
        0 & \mathds{1}\\
        -\mathds{1} & 0
    \end{array}
    \right)\, .
\end{equation}
The D3-brane tadpole cancellation condition reads\footnote{The factor of two reflects the orientifold double-cover convention adopted here; see
\cite{Giddings:2001yu,Grimm:2004uq,Crino:2022zjk}
for further details.}
\begin{equation}
\label{eq:D3tadpole}
    2\left(N_{\mathrm{D3}}-N_{\overline{\mathrm{D3}}}\right)
    +N_{\mathrm{flux}}
    =
    Q_O\, .
\end{equation}
Here $N_{\mathrm{D3}}$ and $N_{\overline{\mathrm{D3}}}$ count spacetime-filling D3- and anti-D3-branes, respectively, and $Q_O$ accounts for the contributions from orientifold planes and D7-branes. In the absence of anti-D3-branes, \eqref{eq:D3tadpole} requires $N_{\mathrm{flux}}\leq Q_O$. In this double-cover convention, mobile D3-branes alone can supply the remaining charge only if $Q_O-N_{\mathrm{flux}}$ is even.

The periods and fluxes determine the four-dimensional no-scale theory for the axio-dilaton and complex structure moduli which we denote collectively as $\phi^I=(z^a,\tau)$. At string tree level, their K\"ahler potential is\footnote{The full K\"ahler potential contains the additional term
$-2\ln\mathcal{V}$, where $\mathcal{V}$ is the dimensionless Calabi--Yau volume in string units. Since the tree-level superpotential is independent of the K\"ahler moduli, their contribution cancels from the scalar potential through the no-scale identity, giving $V_{F}=V_{\mathrm{flux}}/\mathcal{V}^2$.}
\begin{equation}
\label{eq:TreeLevKP}
    K =
    -\ln\left(-\I\,\bm{\Pi}^\dagger\cdot\Sigma\cdot\bm{\Pi}\right)
    -\ln\left(-\I(\tau-\ov{\tau})\right)\, .
\end{equation}
The flux induced scalar potential is given by
\begin{equation}\label{eq:scalarpotential}
    V_{\mathrm{flux}}  = \ee^K K^{I\bar J}D_IW\,D_{\bar J}\overline W\, ,\qquad D_IW=\partial_IW+K_IW
\end{equation}
with $K^{I\bar J}$ the inverse of the K\"ahler metric
$K_{I\bar J}=\p_I\p_{\bar J}K$
derived from \eqref{eq:TreeLevKP}.\footnote{Throughout this
work, we employ the unwarped K\"ahler potential
\eqref{eq:TreeLevKP} and scalar potential \eqref{eq:scalarpotential}.
Near a conifold locus, warping can substantially modify both
the kinetic terms of the conifold modulus~\cite{Douglas:2008jx}
and its effective potential~\cite{Lust:2022xoq,Hebecker:2025tui}.}
The superpotential is the Gukov--Vafa--Witten superpotential~\cite{Gukov:1999ya},
\begin{equation}
\label{eq:WGVW}
    W
    =
    \sqrt{\tfrac{2}{\pi}}
    \int_X G_3\wedge\Omega
    =
    \sqrt{\tfrac{2}{\pi}}
    (\bm{f}-\tau\bm{h})^{\mathsf T}\cdot\Sigma\cdot\bm{\Pi}(z^{a})\, ,
\end{equation}
where the normalisation factor $\sqrt{2/\pi}$ follows
\cite{Kachru:2019dvo,Demirtas:2019sip,Demirtas:2021nlu,McAllister:2024lnt}.
The potential in \eqref{eq:scalarpotential} is positive semi-definite in the physical region of moduli space. We focus on $F$-flat minima, obtained by imposing
\begin{subequations}
\label{eq:fflat}
\begin{align}
    D_\tau W &=
    \sqrt{\tfrac{2}{\pi}}
    \frac{1}{\ov{\tau}-\tau}
    (\bm{f}-\bar{\tau}\bm{h})^{\mathsf T}\cdot\Sigma\cdot\bm{\Pi}(z^{a})
    = 0\, , \label{eq:fflat1}\\
    D_aW &=
    \sqrt{\tfrac{2}{\pi}}
    (\bm{f}-\tau\bm{h})^{\mathsf T}\cdot\Sigma\cdot
    \left(
        \partial_a\bm{\Pi}(z^{a})+K_a\bm{\Pi}(z^{a})
    \right) = 0\, . \label{eq:fflat2}
\end{align}
\end{subequations}
At an isolated solution with a non-singular Jacobian, these equations fix the axio-dilaton and all complex structure moduli at tree level. They do not stabilise the K\"ahler moduli. In particular, when $W\neq0$ at the minimum, the $F$-terms for the K\"ahler moduli remain non-zero even though the no-scale potential vanishes.

The $F$-flat conditions \eqref{eq:fflat} also admit a direct ten-dimensional interpretation. They are equivalent to $G_{3}$ being imaginary self-dual (ISD), i.e.,
\begin{equation}\label{eq:ISD}
    \star_6G_3=\I G_3\, ,
\end{equation}
where $\star_6$ is the Hodge star on $X$~\cite{Giddings:2001yu}. This condition can be used for the construction of the solutions discussed in \S\ref{sec:coniLCS-catalogue}: it relates the discrete fluxes to the moduli-dependent Hodge structure and provides the starting point for constructing the coni-LCS vacua via the procedure described in \S\ref{sec:catalogue-construction} modifying the standard algorithm for LCS vacua described in \cite{Schachner:2026jaxvacua}, see also \cite{Dubey:2023dvu,Chauhan:2025rdj}.

\subsection{Mirror symmetry and large complex structure}\label{sec:LCS}

The period vector \eqref{eq:PeriodVecGen} is the principal geometric input for the effective theory. Its components are defined directly on the Type~IIB Calabi--Yau threefold $X$ as integrals of the holomorphic three-form $\Omega$, as in \eqref{eq:perdef}.
These integrals are however difficult to compute in full generality.
Therefore, in explicit applications, the periods are usually obtained indirectly, for example by solving the corresponding Picard--Fuchs system \cite{Hosono:1994av} or, near an LCS point, by exploiting mirror symmetry.

Let us emphasise at this point that the period interface of \texttt{jaxvacua} is not intrinsically tied to the subsequent mirror symmetry construction described below. Once a consistent local period vector is supplied in a fixed symplectic frame, the same vacuum finding routines can be applied in other regions of moduli space. The mirror quintic studied in \S\ref{sec:mirror quintic-staircase} is itself a one-parameter hypergeometric family which will later serve as a global benchmark for analytic continuation and monodromy across several period charts. Further hypergeometric families and their implementation in \texttt{jaxvacua} are discussed in \cite{Schachner:2026jaxvacua}.

For the multi-parameter coni-LCS construction developed in this paper, mirror symmetry provides a particularly effective route to the periods.
Let $X$ be mirror to a Calabi--Yau threefold $\widetilde X$.
Mirror symmetry identifies the complex structure moduli of $X$ with the complexified Kähler moduli of $\widetilde X$~\cite{Candelas:1990rm}.
More specifically,
$h^{2,1}(X)=h^{1,1}(\widetilde X)$, and the large complex structure (LCS) limit of $X$ is mapped to a large volume limit of $\widetilde X$. This correspondence expresses the periods \eqref{eq:PeriodVecGen} of $X$ in terms of topological and enumerative data of the mirror $\widetilde{X}$.

As demonstrated in the seminal works~\cite{Candelas:1990rm,Ceresole:1992su,Candelas:1993dm,Hosono:1993qy,Hosono:1994av,Demirtas:2023als}, the prepotential at LCS takes the form
\begin{equation}
    \label{eq:lcs_prepotential}
    F(z^{a})=F_{\text{poly}}(z^{a}) + F_{\text{inst}}(z^{a})\kom F_{\text{poly}}(z^{a})=-\frac{1}{6}\widetilde{\kappa}_{abc}\, z^a\,z^b\,z^c+\frac{1}{2}\widetilde{a}_{ab}\,z^a\,z^b+\widetilde{b}_a\,z^a +\tilde{\xi}\, .
\end{equation}
The cubic coefficients are the triple intersection numbers of $\widetilde X$. Choosing an integral basis
$\widetilde{\omega}_a\in H^2(\widetilde X,\mathbb{Z})$,
with $a=1,\ldots,h^{1,1}(\widetilde X)$, they are
\begin{equation}
    \widetilde{\kappa}_{abc}
    =
    \int_{\widetilde X}\,
    \widetilde{\omega}_a
    \wedge
    \widetilde{\omega}_b
    \wedge
    \widetilde{\omega}_c\, .
\end{equation}
The remaining perturbative coefficients are
\begin{equation}\label{eq:a_matrix_convention}
    \widetilde b_a
    =
    \frac{\widetilde c_a}{24}\, ,
    \quad
    \widetilde c_a
    =
    \int_{\widetilde X}
    c_2(\widetilde X)\wedge\widetilde{\omega}_a\, ,
    \quad
    \widetilde\xi
    =
    \frac{\zeta(3)\chi(\widetilde X)}
         {2(2\pi\I)^3}\, ,
         \quad
         \widetilde a_{ab}
    =
    \frac{1}{2}
    \begin{cases}
        \widetilde{\kappa}_{aab}\, , & a\geq b\\[0.3em]
        \widetilde{\kappa}_{abb}\, , & a<b
    \end{cases}\, ,
\end{equation}
where $\widetilde\xi$ is the mirror dual one-loop $(\alpha')^{3}$ correction \cite{Antoniadis:1997eg} expressed in terms of the Euler character
\begin{equation}
    \chi(\widetilde X)
    =
    \int_{\widetilde X}c_3(\widetilde X)\, .
\end{equation}
The term $F_{\text{inst}}$ in \eqref{eq:lcs_prepotential} contains the worldsheet instanton corrections, which can be expressed as~\cite{Hosono:1994av, Hosono:1994ax}
\begin{equation}
\label{eq:InstCorrections} 
    F_{\text{inst}}(z^{a})=-\dfrac{1}{(2\pi \I)^{3}}\sum_{\tilde{\mathbf{q}} \in \cM_{\widetilde{X}}}\, \mathscr{N}_{\tilde{\mathbf{q}}}\, \text{Li}_{3}\left (\ee^{2\pi \I\, \tilde{q}_a\, z^a}\right )\kom \text{Li}_{3}(x)=\sum_{m=1}^{\infty}\, \dfrac{x^{m}}{m^{3}}\, .
\end{equation}
Here $\mathcal{M}_{\widetilde X}\subset H_2(\widetilde X,\mathbb{R})$ is the Mori cone generated by effective curve classes, and $\mathscr N_{\tilde{\mathbf q}}$ is the genus-zero Gopakumar--Vafa (GV) invariant of the curve class $\tilde{\mathbf q}\in \mathcal{M}_{\widetilde X}$~\cite{Gopakumar:1998ii,Gopakumar:1998jq}.

The expression \eqref{eq:lcs_prepotential} yields a local representation of the periods near the chosen LCS point, rather than a global formula on $\mathcal M_{\mathrm{cs}}(X)$. Its instanton expansion is controlled when the complexified volumes of the relevant non-zero effective curve classes have sufficiently large positive imaginary parts. Positivity follows when the Kähler form of $\widetilde X$ lies in the interior of the Kähler cone $\mathcal K_{\widetilde X}$, but this condition alone does not quantify the error of a finite instanton truncation.\footnote{See \cite{Chauhan:2026dss} for a recent analysis of the truncation of the mirror worldsheet instanton expansion for flux vacua near the boundary of the LCS region.}
A finite-distance component of the discriminant generally lies at or beyond the boundary of the domain in which the LCS series converges. Reaching such a locus therefore requires an analytic continuation of the period vector. A finite truncation of the LCS expansion is not, in general, sufficient to reconstruct this continuation. Additional information about the singular sector must be retained.
The construction used in this paper provides such information for a particular class of conifold degenerations.

Let $\gamma_{\mathrm{cf}}\in H_3(X,\mathbb Z)$ be a vanishing three-cycle, and let
$\tilde{\mathbf{q}}^{\mathrm{cf}}\in H_2(\widetilde X,\mathbb Z)$ be an effective curve class whose complexified area is mirror to the period of $\Omega$ over $\gamma_{\mathrm{cf}}$ as in \eqref{eq:zcf_intro} \cite{Demirtas:2020ffz,Alvarez-Garcia:2020pxd}, see also \cite{Bastian:2021eom,Bastian:2021hpc,Bastian:2023shf}.
The LCS expansion reviewed above identifies the instanton sector associated with each effective curve class of the mirror. To approach a conifold locus, however, the contribution of the shrinking class $\tilde{\mathbf{q}}^{\mathrm{cf}}$ must be continued beyond the domain in which its ordinary LCS series is convergent. We now explain the assumptions under which this continuation can be carried out explicitly.

\subsection{The coni-LCS limit from mirror symmetry}\label{sec:coniLCS}

Geometrically, we assume that the class $\tilde{\mathbf{q}}^{\mathrm{cf}}$ is represented by finitely many isolated rigid rational curves whose contraction produces ordinary double points. In the situations considered here these curves are homologous, so the mirror degeneration has one independent vanishing period with multiplicity $n_{\mathrm{cf}}$. The coefficient $n_{\mathrm{cf}}$ is the genus-zero GV invariant of the curve class $\tilde{\mathbf{q}}^{\mathrm{cf}}$ and, under the stated rigidity assumptions, counts the isolated curves that are contracted.\footnote{Degenerations with several independent vanishing homology classes require one local modulus for each independent vanishing period and are not analysed here. At the level of the implementation, the corresponding polylogarithmic sectors can in principle be continued simultaneously. However, the compact single-conifold formulae derived below must then be replaced by their multi-conifold generalisation.}
Further, the conifold class is taken to be GV-nilpotent of order one: its genus-zero GV invariant is non-zero, while the GV invariants of the higher multiples $k\tilde{\mathbf{q}}^{\mathrm{cf}}$ vanish for $k>1$. Moreover, $\tilde{\mathbf{q}}^{\mathrm{cf}}$ lies outside the closure of the cone generated by all other effective classes with non-zero genus-zero GV invariants, see e.g. \cite{Gendler:2022ztv}. These conditions ensure that there is a wall of the Kähler cone on which the conifold class shrinks while the remaining instanton sectors stay regular. They also ensure that the sums of GV invariants for classes differing by multiples of $\tilde{\mathbf{q}}^{\mathrm{cf}}$ terminate in the conifold limit. 
Finally, the bulk directions are required to remain in a controlled large volume chamber. More precisely, as the conifold area tends to zero, each effective class not generated by $\tilde{\mathbf{q}}^{\mathrm{cf}}$ must retain positive volumes large enough for its instanton series to be convergent at the chosen truncation.
This is the origin of the term coni-LCS: the normal direction is a finite-distance conifold degeneration, while the tangent directions remain in an LCS regime.

Having specified the class of degenerations under consideration, we now introduce coordinates adapted to the conifold limit. In what follows, we refer to $\tilde{\mathbf q}^{\mathrm{cf}}$ as the conifold class.
The natural coordinate normal to the conifold locus is the complexified area of the conifold class,
\begin{equation}
\label{eq:zcf_complexified_area}
    z_{\mathrm{cf}} =  \tilde{q}^{\mathrm{cf}}_a z^a \, .
\end{equation}
The conifold point is reached when $|z_{\mathrm{cf}}|\rightarrow 0$. 
Let ${\omega^a}_{\alpha}$, with $\alpha=1,\ldots,h^{2,1}(X)-1$, 
span the lattice orthogonal to $\tilde{\mathbf{q}}^{\mathrm{cf}}$, so that $\tilde{q}^{\mathrm{cf}}_a{\omega^a}_{\alpha}=0$,
and choose an integral vector $\xi^a$ satisfying $\tilde{q}^{\mathrm{cf}}_a\xi^a=1$.
The complex structure coordinates may then be decomposed as
\begin{equation}
\label{eq:zdecompconi}
    z^a
    =
    {\omega^a}_{\alpha}z^\alpha
    +
    \xi^a z_{\mathrm{cf}}\, .
\end{equation}
The coordinates $z^\alpha$ are referred to as the bulk moduli. Equivalently, one may perform a suitable change of basis in which
\begin{equation}\label{eq:conifold_basis} 
    \tilde{\mathbf{q}}^{\mathrm{cf}}
    =
    (1,0,\ldots,0)^{\mathsf T}\, ,
    \qquad
    z_{\mathrm{cf}}=z^1\, .
\end{equation}
We typically refer to this choice as the conifold basis below.

The coni-LCS regime is defined by $|z_{\mathrm{cf}}|\ll 1$, while the bulk moduli remain sufficiently deep in the projected large-volume chamber that the non-singular instanton contributions stay under control. The contribution of the conifold class is already resummed in the LCS prepotential \eqref{eq:lcs_prepotential} into a polylogarithm. Under the above assumptions, this is the only instanton sector that becomes non-analytic as $z_{\mathrm{cf}}\to0$. Separating it from the regular instanton sum gives
\begin{equation}
\label{eq:coniLCS_prepotential_main}
    F_{\mathrm{coni\text{-}LCS}}(z^{a})
    =
    F_{\mathrm{poly}}(z^{a})
    +
    F_{\mathrm{inst}}^{\mathrm{reg}}(z^{a})
    -
    \frac{n_{\mathrm{cf}}}{(2\pi\I)^3}
    \operatorname{Li}_3\!\left(
        \ee^{2\pi\I z_{\mathrm{cf}}}
    \right)\, ,
\end{equation}
where $F_{\mathrm{inst}}^{\mathrm{reg}}$ denotes the contribution that remains regular in the coni-LCS limit.
Analytic continuation of the polylogarithm around its branch point yields
\begin{equation}
\label{eq:coniLCS_logarithm_main}
    F_{\mathrm{coni\text{-}LCS}}
    =
    F_{\mathrm{reg}}(z_{\mathrm{cf}},z^\alpha)
    +
    n_{\mathrm{cf}}
    \frac{z_{\mathrm{cf}}^2}{4\pi\I}
    \ln(-2\pi\I z_{\mathrm{cf}})\, ,
\end{equation}
where $F_{\mathrm{reg}}$ is holomorphic at $z_{\mathrm{cf}}=0$.
The logarithmic coefficient is fixed by the local Picard--Lefschetz monodromy.\footnote{At the exact conifold locus, a D3-brane wrapped on $\gamma_{\mathrm{cf}}$ becomes massless \cite{Candelas:1989js,Strominger:1995cz}. The logarithmic singularity in \eqref{eq:coniLCS_logarithm_main} is the result of integrating out this state.}
By contrast, the holomorphic terms depend on the geometry, the continuation path, and the chosen integral symplectic frame. The detailed expansion of the regular part is derived in App.~\ref{app:coniLCS-details} and is given by
\begin{equation}\label{eq:Freg_main} 
	F_{\mathrm{reg}}(z_{\mathrm{cf}},z^\alpha) = \sum_{n=0}^{\infty}\, \frac{F^{(n)}(z^\alpha)}{n!}\, z_{\text{cf}}^n\, ,
\end{equation}
where the coefficient functions are given by
\begin{equation}\label{eq:FnExplicit_main} 
    F^{(n)}(z^\alpha) = (\partial_{z_{\text{cf}}}^n F_{\mathrm{poly}})\bigl |_{z_{\text{cf}}=0} - n_{\text{cf}}\dfrac{\hat{\zeta}(3-n)}{(2\pi\mathrm{i})^{3-n}}+F^{(n)}_{\mathrm{inst}}(z^\alpha) \, ,
\end{equation}
in terms of
\begin{align}\label{eq:FnInstExplicit_main} 
	F^{(n)}_{\mathrm{inst}}(z^\alpha) &=  - \dfrac{1}{(2\pi\mathrm{i})^{3-n}}\, \sum_{\tilde{\mathbf{q}} \in \cM_{\widetilde{X}}\, ,\, \tilde{\mathbf{q}}\neq \tilde{\mathbf{q}}^{\text{cf}}}\, \mathscr{N}_{\tilde{\mathbf{q}}}\, (\tilde{q}_1)^n\, \text{Li}_{3-n}\left (\mathrm{e}^{2\pi \I\, \tilde{q}_a\, z^a}\right )\bigl |_{z_{\text{cf}}=0}\, .
\end{align}
To reiterate, the local expression \eqref{eq:coniLCS_logarithm_main} should be understood as a double expansion. The first is an expansion in the conifold modulus and is controlled by $|z_{\mathrm{cf}}|\ll1$. The second is the instanton expansion in \eqref{eq:FnInstExplicit_main} of the non-vanishing bulk curve classes and is controlled by the position of the bulk moduli $z^{\alpha}$.

The logarithmic term also determines the local monodromy. Let $\gamma_{\mathrm{cf}}$ denote the primitive vanishing three-cycle. For a single vanishing cycle, the Picard--Lefschetz transformation acts on a three-cycle $\Sigma$ as
\begin{equation}
    \Sigma \longrightarrow \Sigma + (\Sigma\circ\gamma_{\rm cf})\,\gamma_{\rm cf}\, ,
\end{equation}
where $\Sigma\circ\gamma_{\rm cf}$ is the integral symplectic intersection pairing. When $n_{\mathrm{cf}}$ homologous cycles vanish simultaneously, their contributions add and produce the multiplicity appearing below. In the period basis of \eqref{eq:PeriodVecGen}, the resulting transformation is represented by
\begin{equation}\label{eq:T_coni}
    T_{\mathrm{cf}} =
    \begin{pmatrix}
        \hphantom{-}1 & \hphantom{-}0 & \hphantom{-}0 & \hphantom{-}0 \\[0.3em]
        \hphantom{-}0 & \hphantom{-}\delta^a_b & \hphantom{-}0 & n_{\rm cf}\,\tilde{q}^{\mathrm{cf}}_{a}\tilde{q}^{\mathrm{cf}}_{b} \\[0.3em]
        \hphantom{-}0 & \hphantom{-}0 & \hphantom{-}1 & \hphantom{-}0 \\[0.3em]
        \hphantom{-}0 & \hphantom{-}0 & \hphantom{-}0 & \hphantom{-}\delta^a_b
    \end{pmatrix}\, .
\end{equation}
The action of this matrix on the period vector $\bm{\Pi}(z^{a})$ in \eqref{eq:PeriodVecGen} implies that the periods dual to the vanishing cycle transform as
\begin{equation}\label{eq:ConiMonFi} 
    \mathcal{F}_a
    \longrightarrow
    \mathcal{F}_a
    +
    n_{\rm cf}\,\tilde{q}^{\mathrm{cf}}_{a}\, z_{\mathrm{cf}}\, .
\end{equation}
This behaviour follows directly from the logarithm in \eqref{eq:coniLCS_logarithm_main}. Taking $z_{\rm cf}\mapsto \mathrm{e}^{2\pi\I}z_{\rm cf}$ shifts the prepotential by
\begin{equation}
    F_{\mathrm{coni\text{-}LCS}}
    \longrightarrow
    F_{\mathrm{coni\text{-}LCS}}
    +
    \frac{n_{\rm cf}}{2}
    z_{\rm cf}^2\, ,
\end{equation}
and differentiation with respect to $z^a$ reproduces \eqref{eq:ConiMonFi}. The analytic continuation and the Picard--Lefschetz description therefore encode the same local geometry.

In the conifold basis \eqref{eq:conifold_basis}, the period vector separates naturally into the vanishing period, its symplectic dual, and the periods associated with the regular bulk directions,
\begin{equation}\label{eq:PiConiLCSConv} 
    \bm{\Pi}(z_{\mathrm{cf}}, z^\alpha) = \left (\begin{array}{c}
        \mathcal{F}_0\\[0.2em]
        \p_{z_{\mathrm{cf}}}F\\[0.2em]
        \p_{z^\alpha}F\\[0.2em]
        1\\[0.2em]
        z_{\mathrm{cf}}\\[0.2em]
        z^\alpha
    \end{array}\right )\, .
\end{equation}
Here $z_{\mathrm{cf}}$ is the period of the holomorphic three-form over the vanishing cycle $\gamma_{\mathrm{cf}}$ and therefore tends to zero at the conifold locus. Its symplectic dual is $\partial_{z_{\mathrm{cf}}}F$, which develops the characteristic logarithmic dependence
\begin{equation}\label{eq:FcfPer_main} 
    \partial_{z_{\text{cf}}} F_{\mathrm{coni-LCS}}(z^{a}) = n_{\text{cf}}\,\dfrac{z_{\text{cf}}}{2\pi\mathrm{i}}\, \biggl [\ln(-2\pi\mathrm{i}z_{\text{cf}})+\dfrac{1}{2}\biggl ]+\ldots \, ,
\end{equation}
where the ellipsis denotes terms holomorphic at $z_{\mathrm{cf}}=0$. These include a generally non-zero contribution depending only on the bulk moduli, followed by higher powers of $z_{\mathrm{cf}}$.
The full coefficient expansion and the expressions for all period components are collected in App.~\ref{app:coniLCS-periods}.

\subsection{Flux compactifications near coni-LCS limits}
\label{sec:coniLCS_flux}

We now use the coni-LCS period vector \eqref{eq:PiConiLCSConv} derived implicitly in the previous subsection to construct the corresponding flux superpotential. The purpose of this subsection is twofold. First, we separate the dependence on the conifold modulus from the regular dependence on the bulk fields. Secondly, we provide an analytic expression for the solution to the conifold $F$-term equation at leading order in the conifold expansion as a function of the bulk moduli, and the quantised fluxes.

Initially, we split the RR and NSNS flux vectors according to the ordering of the coni-LCS period vector in \eqref{eq:PiConiLCSConv} so that the $1$-components $(P_1, M^1, K_1, H^1)$ are the conifold sector fluxes associated with $(\partial_{z_{\mathrm{cf}}}F, z_{\mathrm{cf}})$.
With these conventions, the GVW superpotential \eqref{eq:WGVW} becomes
\begin{align}
     -\sqrt{\tfrac{\pi}{2}}\, W  &= (M^0-\tau H^0)\mathcal{F}_0+ (M^1-\tau H^1)\p_{z_{\mathrm{cf}}}F  +(M^\alpha-\tau H^\alpha)\p_{z^\alpha}F \nonumber\\[0.3em]
    &\quad -(P_0-\tau K_0)-(P_1-\tau K_1)z_{\mathrm{cf}}-(P_\alpha-\tau K_\alpha)z^\alpha\, .
\end{align}
This expression is exact within the coni-LCS effective theory specified in the previous subsection. The approximation introduced below concerns only its local expansion in the conifold modulus.

The local period expansion induces a corresponding decomposition of the superpotential,
\begin{equation}
\label{eq:Wdecomp_main}
    W = -\sqrt{\tfrac{2}{\pi}}\left (W_{\mathrm{bulk}}(z^{\alpha},\tau) + W_{\mathrm{coni}}(z_{\rm cf},z^{\alpha},\tau)\right )\, .
\end{equation}
We define $W_{\mathrm{bulk}}$ to contain all terms that remain finite and independent of $z_{\mathrm{cf}}$ at the conifold locus. The remaining terms are collected in $W_{\mathrm{coni}}$, which vanishes as $z_{\mathrm{cf}}\to0$, although its derivative is logarithmically singular.
As derived in App.~\ref{app:coniLCS-superpotential},
the bulk superpotential can be written in the form
\begin{align}\label{eq:WbulkExplicit_main}
    W_{\text{bulk}} = W_{\text{bulk}}^{\mathrm{poly}} + W_{\text{bulk}}^{\mathrm{inst}}\, ,
\end{align}
where we separated the polynomial contributions
\begin{align}\label{eq:WbulkPoly_main} 
\begin{split}
W_{\text{bulk}}^{\mathrm{poly}}  &= -(P_0-\tau K_0)-(P_\alpha-\tau K_\alpha)\,z^\alpha
    \\[0.3em]
    &\quad +(M^0-\tau H^0)\biggl[
        \tfrac{1}{6}\widetilde{\kappa}_{\alpha\beta\gamma}\,z^\alpha z^\beta z^\gamma
        +\widetilde{b}_\alpha\,z^\alpha+2\tilde{\xi}
        -\tfrac{2n_{\mathrm{cf}}\hat{\zeta}(3)}{(2\pi\I)^3}  \biggr]
    \\[0.3em]
    &\quad +(M^a-\tau H^a)\biggl[
        -\tfrac{1}{2}\widetilde{\kappa}_{a\beta\gamma}\,z^\beta z^\gamma+\widetilde{a}_{a\beta}\,z^\beta+\widetilde{b}_a+\tfrac{n_{\mathrm{cf}}}{24}\delta_{a,1} \biggr]\, ,
        \end{split}
\end{align}
from the instanton contributions
\begin{align}\label{eq:WbulkInst_main} 
\begin{split}
W_{\text{bulk}}^{\mathrm{inst}}  &= 
        -\dfrac{M^0-\tau H^0}{(2\pi\I)^3}\sum_{\tilde{\mathbf q}\neq \tilde{\mathbf q}^{\mathrm{cf}}}
        \mathscr N_{\tilde{\mathbf q}}\,
        \biggl(2\Li_3\!\left(\mathrm{e}^{2\pi \I \tilde q_a z^a}\right)-2\pi\I\,\tilde{q}_\alpha z^\alpha\,\Li_2\!\left(\mathrm{e}^{2\pi \I \tilde q_a z^a}\right)\biggr)\biggr |_{z_{\text{cf}}=0}
    \\[0.3em]
    &\quad -\dfrac{M^a-\tau H^a}{(2\pi\mathrm{i})^{2}}\, \sum_{\tilde{\mathbf q}\neq \tilde{\mathbf q}^{\mathrm{cf}}}
        \mathscr N_{\tilde{\mathbf q}}\,\tilde{q}_a\,
        \Li_2\!\left(\mathrm{e}^{2\pi \I \tilde q_a z^a}\right) \bigl |_{z_{\text{cf}}=0}
    \, .
\end{split}
\end{align}
The conifold modulus dependence enters through $W_{\text{coni}}$ which can be expressed in the form
\begin{equation}\label{eq:WconiExp_main}
    W_{\text{coni}} = (M^1-\tau H^1) \, n_{\text{cf}}\,\dfrac{z_{\text{cf}}}{2\pi\mathrm{i}} \ln(-2\pi\mathrm{i}z_{\text{cf}})+ \sum_{n=1}^\infty\, W_n(z^\alpha,\tau)\, z_{\text{cf}}^n\, .
\end{equation}
The coefficients $W_n$ are regular at the conifold locus and determined by the bulk moduli $z^{\alpha}$, the axio-dilaton $\tau$, and the flux quanta.

Within the coni-LCS regime, terms quadratic and higher in $z_{\mathrm{cf}}$ in \eqref{eq:WconiExp_main} are highly suppressed.
Thus sufficiently close to the conifold locus,
it is justified to retain only the universal non-analytic contribution $z_{\mathrm{cf}}\ln(z_{\mathrm{cf}})$ in \eqref{eq:WconiExp_main} together with the regular term $W_{1}$ linear in $z_{\mathrm{cf}}$, while neglecting higher-order corrections, see however \eqref{eq:WconiComp}.
At this order, and provided that the coefficient of the logarithmic term is non-zero, the conifold $F$-term can be solved analytically, as in the well-known analysis of flux stabilisation near a conifold~\cite{Giddings:2001yu}.
In the multi-field coni-LCS setting considered here, however, the regular terms in this equation depend on the bulk fields as we will see momentarily.

Let us now solve the $F$-term equation for the conifold modulus
\begin{equation}\label{eq:ConiFterm} 
    D_{z_{\mathrm{cf}}}W =  \partial_{z_{\mathrm{cf}}}W  + (\partial_{z_{\mathrm{cf}}}K)\,W\, .
\end{equation}
Differentiating \eqref{eq:WconiExp_main} gives
\begin{align}\label{eq:dWconi} 
    \p_{z_{\text{cf}}}W_\text{coni} = (M^1-\tau H^1) \,\dfrac{n_{\text{cf}}}{2\pi\mathrm{i}} \ln(-2\pi\mathrm{i}z_{\text{cf}})+ \widetilde{W}_1+\mathcal{O}(z_{\text{cf}})\, ,
\end{align}
where we introduced
\begin{equation}
	\widetilde{W}_{1}(z^{\alpha},\tau) = W_1(z^{\alpha},\tau)+ (M^1-\tau H^1) \,\frac{n_{\text{cf}}}{2\pi\mathrm{i}} \, .
\end{equation}
Here, the second term is generated by differentiating $z_{\mathrm{cf}}\ln(z_{\mathrm{cf}})$, while $W_{1}$ encodes the bulk contribution to linear order in \eqref{eq:WconiExp_main}.
More explicitly, we can write
\begin{align}\label{eq:Wtilde1Explicit_main}
    \widetilde{W}_{1} &= -(P_1-\tau K_1)+(M^0-\tau H^0)\biggl \{\tfrac{1}{2}\widetilde{\kappa}_{1\alpha\beta} z^\alpha z^\beta+\widetilde{b}_{1}- \tfrac{\pi^2 \, n_{\text{cf}}}{6(2\pi\mathrm{i})^{2}}\,\nonumber\\
    &\quad - \dfrac{1}{(2\pi\mathrm{i})^{2}}\, \sum_{\tilde{\mathbf q}\neq \tilde{\mathbf q}^{\mathrm{cf}}}
        \mathscr N_{\tilde{\mathbf q}}\,
        \tilde q_1
        \biggl [
            \Li_2\!\left(\mathrm{e}^{2\pi \I \tilde q_a z^a}\right)
            -(2\pi \I\, z^\alpha \tilde q_\alpha)\,
            \Li_1\!\left(\mathrm{e}^{2\pi \I \tilde q_a z^a}\right)
        \biggr ]\biggl |_{z_{\text{cf}}=0}\biggl \} \nonumber\\
    &\quad +(M^a-\tau H^a)\biggl \{-\widetilde{\kappa}_{1a\beta} z^\beta+\widetilde{a}_{1a}- \dfrac{1}{2\pi\mathrm{i}}\, \sum_{\tilde{\mathbf q}\neq \tilde{\mathbf q}^{\mathrm{cf}}}
        \mathscr N_{\tilde{\mathbf q}}\,
        \tilde q_a \tilde q_1\, \Li_1\!\left(\mathrm{e}^{2\pi \I \tilde q_a z^a}\right)\bigl |_{z_{\text{cf}}=0}\biggl \}\, .
\end{align}
The K\"ahler connection in \eqref{eq:ConiFterm} contributes at
the same order as $\widetilde W_1$. As shown in
App.~\ref{app:dKcf}, $\partial_{z_{\mathrm{cf}}}K$ has a finite,
generically non-zero limit at the conifold.
We therefore define
\begin{equation}\label{eq:delta-W1} 
	\delta\widetilde{W}_{1}(z^{\alpha},\tau) \coloneqq (\partial_{z_{\mathrm{cf}}} K)\big|_{z_{\mathrm{cf}}=0}\times W_{\mathrm{bulk}}(z^{\alpha},\tau)\, .
\end{equation}
Keeping the logarithm and the terms of order unity in the conifold $F$-term, we obtain the covariant conifold equation
\begin{equation}\label{eq:Dzcf_linear_main}
	(M^{1}-\tau H^{1})\,\frac{n_{\mathrm{cf}}}{2\pi\I}\,\ln(-2\pi\I z_{\mathrm{cf}}) +\widetilde{W}_{1} + \delta\widetilde{W}_{1}=0\, .
\end{equation}
Provided that $(M^{1}-\tau H^{1})\,n_{\mathrm{cf}}\neq0$, one finds\footnote{In contrast, the authors of~\cite{Gao:2025geq} study conifold
transitions in an extended EFT containing wrapped-D3 fields, assuming
vanishing RR and NSNS flux through the shrinking cycle.}
\begin{equation}\label{eq:zcf_corrected}
\langle z_{\mathrm{cf}}\rangle_{\mathrm{lin}}
=
-\frac{1}{2\pi\I}
\exp\left(
-\frac{
2\pi\I
\bigl[
\widetilde W_{1}
+
\delta\widetilde W_{1}
\bigr]
}{
(M^{1}-\tau H^{1})\, n_{\mathrm{cf}}
}
\right)\, .
\end{equation}
The right hand side depends only on $(z^\alpha,\tau;\bm{f},\bm{h})$ and therefore defines a local profile for the conifold modulus over the bulk field space and the flux lattice. An approximate vacuum may be obtained either by evaluating this profile at a solution for the bulk fields $(z^{\alpha},\tau)$ or by substituting it into the remaining $F$-term equations. In the numerical construction of \S\ref{sec:coniLCS-catalogue}, the expression \eqref{eq:zcf_corrected} is used both as an analytic seed and as an independent diagnostic, while the final vacuum is determined by solving the complete $F$-term equations \eqref{eq:fflat}.
This separation between the singular logarithm and the regular bulk data is the central simplification of the coni-LCS construction.

Compared with the expressions\footnote{See \cite{McAllister:2025qwq} for a detailed derivation.} for perturbatively flat vacua in coni-LCS limits of \cite{Demirtas:2020ffz,Alvarez-Garcia:2020pxd}, the linear approximation in Eq.~\eqref{eq:zcf_corrected} for $z_{\mathrm{cf}}$ receives the additional Kähler-covariant contribution $\delta\widetilde W_{1}$.\footnote{Related observations have been made in \cite{CaboBizet:2016uzv,Blumenhagen:2016bfp}.}
This term is proportional to the bulk superpotential $W_{\mathrm{bulk}}$ of \eqref{eq:WbulkExplicit_main} and need not be parametrically suppressed for general flux choices. For coni-PFVs, by contrast, the polynomial contribution \eqref{eq:WbulkPoly_main} satisfies $W_{\mathrm{bulk}}^{\mathrm{poly}}=0$, cf.~\S\ref{sec:coniPFV}. In that case, $W_{\mathrm{bulk}}$ is controlled by regular instanton corrections in \eqref{eq:WbulkInst_main}, and the Kähler-covariant term is generically subleading in the LCS regime.
No analogous cancellation is imposed for the general flux choices studied in this paper, so $\delta\widetilde W_{1}$ must be retained when evaluating \eqref{eq:zcf_corrected}.
As shown in \S\ref{sec:coniLCS-catalogue}, this correction can shift the quantitative prediction for $z_{\mathrm{cf}}$ while the solutions retained in the catalogue remain within the regime $|z_{\mathrm{cf}}|\ll1$, see Fig.~\ref{fig:conilcs-linear-zcf-correction}.

\section{Coni-LCS workflows in \texttt{jaxvacua}}
\label{sec:jaxvacua-conilcs}

The general architecture of \texttt{jaxvacua}, including the construction of the no-scale effective theory and the numerical solution of its vacuum equations, is described in the accompanying package paper~\cite{Schachner:2026jaxvacua}. Here we focus on the additional information required by the coni-LCS limit: a distinguished conifold class, the corresponding analytic continuation of the periods, and the local profile \eqref{eq:zcf_corrected}. Rather than listing the available interfaces in isolation which can be found in the full \href{https://jaxvacua.readthedocs.io/en/latest/}{documentation}, we discuss a single example at $h^{1,2}=3$ from its geometric input to a full vacuum solution and use it to introduce the relevant computational objectives.

For reproducibility, we use the geometry studied in \cite{Demirtas:2020ffz}. Its published flux choices lie on the coni-PFV locus, so the calculation also provides a direct benchmark of the implementation. The same period and vacuum-finding interfaces are subsequently used without the coni-PFV restrictions in the catalogue of \S\ref{sec:coniLCS-catalogue}. The complete executable workflow is given in the public
\href{https://github.com/StringJAX/jaxvacua/blob/main/documentation/source/notebooks/03_geometry_and_limits/10_coniLCS_pipeline.ipynb}{coni-LCS tutorial notebook}; the short listings below use the same geometry, basis convention, and public methods.

\subsection{Constructing the coni-LCS model}
\label{sec:jaxvacua-conilcs-model}

The mirror Calabi--Yau $\widetilde{X}$ has $h^{1,1}=3$ and is constructed directly with \texttt{CYTools}~\cite{Demirtas:2022hqf,Demirtas:2023als} by running the following lines
\begin{lstlisting}[language=Python]
import numpy as np
import jax
import jaxvacua as jvc
from cytools import Polytope
# Define polytope
poly = Polytope([[-1, 3, -2, -1], [1, -1, 0, 0], [-1, 0, 0, 1],
    [-1, 0, 0, 0], [-1, 0, 1, 1], [-1, 0, 2, 0], [-1, 0, 1, 0]] ,deterministic_glsm_basis=True)
# Get triangulation
t = poly.triangulate()
# Construct Calabi-Yau
cy = t.cy()
cy
# A Calabi-Yau 3-fold hypersurface with h11=3 and h21=99 in a 4-dimensional toric variety
\end{lstlisting}
Its intersection numbers and GV invariants provide the input to the prepotential in \eqref{eq:lcs_prepotential} which determines the periods in \eqref{eq:PiConiLCSConv}.
For example, the GV invariants up to maximum degree $2$ with respect to the default grading vector are computed as
\begin{lstlisting}[language=Python]
# Compute GVs up to degree 2
gvs = cy.compute_gvs(max_deg=2)
gvs.dok
# {(1, -1, 1): 2, (-1, 1, 0): 2, (1, 0, 0): 252, (0, 0, 1): 2, (0, 1, 0): 2376, (2, 0, 0): -9252}
\end{lstlisting}
For more details, we refer to the \href{https://cy.tools}{\texttt{CYTools} documentation}.

To analytically continue the LCS periods to a coni-LCS regime as outlined in \S\ref{sec:coniLCS}, we need to determine suitable conifold limits.
For this, we can use the helper function \texttt{find\_conifolds} which searches toric hypersurface geometries for conifold transitions represented by suitable flop edges. Given a
\texttt{Polytope}, it examines fine, regular, star triangulations of the dual polytope, identifies flippable interior edges in the relevant two-faces, and retains candidates whose associated curve is an extremal ray of the Mori cone. It returns a list of \texttt{Conifold} objects containing the charge and basis data needed by the subsequent period construction.
A basic call for the above polytope would be\footnote{We note that, if we set instead \texttt{FRSTs=None}, the routine computes all FRSTs internally which can be expensive for geometries with many triangulations.}
\begin{lstlisting}[language=Python]
candidates = jvc.find_conifolds(poly.dual(), FRSTs=[t])
candidates
# [A conifold limit dual to flop with GV = 2,
#  A conifold limit dual to flop with GV = 2]
\end{lstlisting}
For this triangulation, \texttt{find\_conifolds} returns two
candidate shrinking curve classes of the type described in \S\ref{sec:coniLCS}.
To print the curve charges associated with each conifold limit, we can run the following
\begin{lstlisting}[language=Python]
charges = [c.conifold_curve for c in candidates]
charges
# [Array([-1,  1,  0]), Array([ 1, -1,  1])]
\end{lstlisting}
The conifold class used in \cite{Demirtas:2020ffz} is
$\tilde{\mathbf{q}}^{\mathrm{cf}}=(-1,1,0)$ in the original Mori cone basis and has multiplicity $n_{\mathrm{cf}}=2$.
We select this conifold as follows 
\begin{lstlisting}[language=Python]
conifold = candidates[0]
conifold_curve = conifold.conifold_curve
basis_matrix = conifold.basis_change()
\end{lstlisting}
Here, the matrix \texttt{basis\_matrix} is an integral change of basis satisfying
$\tilde{\mathbf{q}}^{\mathrm{cf}}\cdot\Lambda^{\mathsf T}=(1,0,0)$ which is not unique.

From this data, it is straight forward to construct the full flux EFT in the coni-LCS regime as outlined in \S\ref{sec:background} as a class implemented in \texttt{jaxvacua}
\begin{lstlisting}[language=Python]
import jaxvacua as jvc
# Construct flux EFT
model = jvc.FluxEFT(
	mirror_cy=cy, # Mirror CY
    limit="coniLCS", # Moduli space limit
    conifold_curve=conifold_curve,
    basis_change=basis_matrix,
    conifold_basis=True, # Work in conifold basis
    Q=cy.h11()+cy.h12()+2, # Max. tadpole charge
)
\end{lstlisting}
The class object \texttt{model} stores the conifold data in a \texttt{Conifold} object.
The boolean \texttt{conifold\_basis=True} identifies $z_{\mathrm{cf}}$ with $z^{1}$ as in \eqref{eq:conifold_basis} by using the basis transformation supplied by \texttt{basis\_matrix}.
The code also supports a non-aligned integral basis by setting
\texttt{conifold\_basis=False}; in that case the same split is implemented by the stored lattice projections rather than by array slicing.

The argument \texttt{limit="coniLCS"} selects the analytically continued prepotential \eqref{eq:coniLCS_prepotential_main} and is the reference representation used for the complete numerical solver. Two related limits are available. The choice \texttt{"coniLCS\_series"} keeps the universal logarithm explicitly and expands the regular part around $z_{\mathrm{cf}}=0$ up to some maximal power in $z_{\mathrm{cf}}$ by directly implementing \eqref{eq:FnExplicit_main}. It is useful for testing the local truncation when $|z_{\mathrm{cf}}|$ is sufficiently small. The second choice \texttt{"coniLCS\_bulk"} keeps only the leading bulk approximation effectively setting $z_{\mathrm{cf}}=0$ in \eqref{eq:Freg_main}. This representation is particularly useful when the bulk directions are stabilised first in the lower-dimensional subspace. The resulting solution can then be inserted into the analytic conifold profile or used as an initial condition for the complete \texttt{"coniLCS"} solution.

\subsection{Coni-PFVs as an analytic benchmark}
\label{sec:coniPFV}

The coni-PFV construction~\cite{Demirtas:2020ffz,Alvarez-Garcia:2020pxd}
provides an analytic starting point for the numerical solution of
\eqref{eq:fflat}. We use the five flux choices of
\cite{Demirtas:2020ffz} to compare the resulting conifold moduli
with their analytic estimates implemented in \texttt{jaxvacua}.

We recall that in the setting of \cite{Demirtas:2020ffz,Alvarez-Garcia:2020pxd}, the bulk fluxes are chosen so that the polynomial bulk superpotential vanishes along a perturbatively flat direction, while regular instanton corrections stabilise the remaining light combination and the conifold logarithm fixes $z_{\mathrm{cf}}$.
In the conifold basis \eqref{eq:conifold_basis}, the coni-PFV flux ansatz is
\begin{equation}
\label{eq:coniPFV-flux-ansatz}
    \bm{f}
    =
    \bigl(
        P_0,
        P_1,
        P_\alpha,
        0,
        M^1,
        M^\alpha
    \bigr)^{\mathsf T}\, ,
    \qquad
    \bm{h}
    =
    \bigl(
        0,
        K_1,
        K_\alpha,
        0,
        0,
        0
    \bigr)^{\mathsf T}\, .
\end{equation}
The electric RR fluxes relevant to the bulk sector obey
\begin{equation}
\label{eq:coniPFV-relations}
    P_\beta = M^a\widetilde a_{a\beta}\, , \qquad
    P_0 = \frac{1}{24}
    M^a\widetilde c^{\,\prime}_a\, ,
    \qquad \widetilde c^{\,\prime}_a = \widetilde c_a + n_{\mathrm{cf}}\,\delta_{a,1}\, .
\end{equation}
It is convenient to define the flux quanta associated with the conifold direction by
\begin{equation}
\label{eq:catalogue-MK}
    M \coloneqq M^1\, ,
    \qquad
    K \coloneqq -K_1\, .
\end{equation}

The relations \eqref{eq:coniPFV-relations} cancel the polynomial bulk superpotential \eqref{eq:WbulkPoly_main},
\begin{equation}
\label{eq:catalogue-Wbulk-poly-zero}
    W_{\mathrm{bulk}}^{\mathrm{poly}} = 0\, ,
\end{equation}
along the flat direction set by
\begin{equation}\label{eq:PFV_flat_direction}
	z^{\alpha}=p^{\alpha}\tau\; ,\qquad p^{\alpha} = N^{\alpha \beta}K_{\beta}\; ,\qquad N_{\alpha\beta} = M^{a}\widetilde{\kappa}_{a\alpha\beta}\; ,\qquad K_{\alpha}N^{\alpha\beta}K_{\beta}=0 \, .
\end{equation}
The cancellation of the polynomial bulk superpotential fixes
$P_\alpha$ but leaves $P_1$ undetermined. \footnote{The routine \texttt{pfv\_to\_flux} extends the
prescription $P_\alpha=\widetilde a_{\alpha a}M^a$
to the conifold direction, yielding $P_1=-8$ for
this example. Since $n_{\mathrm{cf}}M^1=8$, this choice
is related to $P_1=0$ in Eq.~(4.51) of
\cite{Demirtas:2020ffz} by a single conifold monodromy,
accompanied by the corresponding change of period branch, as discussed in \S\ref{sec:monodromy-staircases}.}
On the locus \eqref{eq:PFV_flat_direction}, the regular worldsheet
instantons generate the bulk superpotential
\begin{align}
\label{eq:WbulkInst_coniPFV}
    W_{\mathrm{bulk}}^{\mathrm{inst}} &= -\frac{1}{(2\pi\I)^2}
    \sum_{\tilde{\mathbf{q}} \neq \tilde{\mathbf{q}}^{\mathrm{cf}} }
    \mathscr N_{\tilde{\mathbf{q}}}\,
    M^b\tilde{q}_b\,
        \operatorname{Li}_2\!\left(
            \mathrm{e}^{2\pi\I\tilde{q}_\alpha p^\alpha \, \tau}
        \right)\, .
\end{align}
After the directions transverse to \eqref{eq:PFV_flat_direction} have been eliminated at polynomial order, \eqref{eq:WbulkInst_coniPFV} defines the effective bulk superpotential for the remaining light field $\tau$. Competition among its leading instanton terms can stabilise the axio-dilaton at weak coupling through a racetrack mechanism. The resulting approximate solution is subsequently used as an initial condition for solving the complete $F$-term equations \eqref{eq:fflat} numerically.

Next, we substitute \eqref{eq:coniPFV-flux-ansatz} and
\eqref{eq:coniPFV-relations} into the general coefficient
$\widetilde W_1$ in \eqref{eq:Wtilde1Explicit_main} to obtain along the locus
\eqref{eq:PFV_flat_direction}
\begin{align}
\label{eq:coniPFV-W1}
    \widetilde W_1
    &=
    -P_1-\tau K
    +
    M^a
    \biggl[
        -\widetilde\kappa_{1a\beta}z^\beta
        +
        \widetilde a_{1a}
        -
        \frac{1}{2\pi\I}
        \sum_{
            \tilde{\mathbf{q}}
            \neq
            \tilde{\mathbf{q}}^{\mathrm{cf}}
        }
        \mathscr N_{\tilde{\mathbf{q}}}\,
        \tilde{q}_a\tilde{q}_1
            \operatorname{Li}_1\!\left(
                \mathrm{e}^{2\pi\I \tilde{q}_\alpha p^\alpha \, \tau}
            \right)
    \biggr]\, .
\end{align}
This is the regular coefficient entering the standard coni-PFV conifold
$F$-term in agreement with \cite{Demirtas:2020ffz,McAllister:2024lnt}.
The logarithmic contribution to the conifold $F$-term is the same as in the general construction in \eqref{eq:Dzcf_linear_main} with $H^{1}=0$. What distinguishes the coni-PFV locus is the cancellation
\eqref{eq:catalogue-Wbulk-poly-zero}, which suppresses the regular bulk contribution and hence the K\"ahler-covariant correction $\delta\widetilde W_1$ defined in \eqref{eq:delta-W1} entering the exponent of \eqref{eq:zcf_corrected}.

\begin{table}[t]
    \centering
    \small
    \begin{tabular}{c l c c c c}
        \toprule
        \textbf{Benchmark}
        &
        \textbf{Source in \cite{Demirtas:2020ffz}}
        &
        $\boldsymbol{\vec M}$
        &
        $\boldsymbol{\vec K}$
        &
        $\boldsymbol{|W|}$
        &
        $\boldsymbol{|z_{\mathrm{cf}}|}$
        \\
        \midrule
        1
        &
        Worked example
        &
        $(4,-8,8)$
        &
        $(-8,3,-6)$
        &
        $6.9\times10^{-4}$
        &
        $5\times10^{-6}$
        \\
        2
        &
        Table~1, row 1
        &
        $(4,-8,10)$
        &
        $(-6,3,-4)$
        &
        $7.4\times10^{-9}$
        &
        $5.4\times10^{-14}$
        \\
        3
        &
        Table~1, row 2
        &
        $(8,-12,6)$
        &
        $(-5,1,-2)$
        &
        $6.9\times10^{-4}$
        &
        $1.4\times10^{-5}$
        \\
        4
        &
        Table~1, row 3
        &
        $(-8,4,12)$
        &
        $(5,1,-4)$
        &
        $4.1\times10^{-2}$
        &
        $5.2\times10^{-3}$
        \\
        5
        &
        Table~1, row 4
        &
        $(-14,6,27)$
        &
        $(4,1,-2)$
        &
        $1.4\times10^{-3}$
        &
        $5.3\times10^{-5}$
        \\
        \bottomrule
    \end{tabular}
    \caption{Flux choices and analytic estimates from
\S4.3 (first row) and Table~1 (remaining rows) of
\cite{Demirtas:2020ffz}. The quantity denoted by $|W_0|$
there corresponds to $|W|$ in \eqref{eq:WGVW}, without the
factor $\mathrm{e}^{K/2}$ in \eqref{eq:superpotGI}.}
    \label{tab:coniPFV-benchmark-fluxes}
\end{table}

We illustrate the procedure for the first row of
Tab.~\ref{tab:coniPFV-benchmark-fluxes}. Starting from the model
constructed in \S\ref{sec:jaxvacua-conilcs-model}, we assemble
the flux vector from $(\vec M,\vec K)$, as in the
\href{https://github.com/StringJAX/jaxvacua/blob/main/documentation/source/notebooks/03_geometry_and_limits/10_coniLCS_pipeline.ipynb}{coni-LCS tutorial notebook}:
\begin{lstlisting}[language=Python]
import jax.numpy as jnp
# Define M,K-flux vectors from Sec. 4.3 of 2009.03312
M_vec = jnp.array([  4,  -8,  8])
K_vec = jnp.array([-8, 3, -6])
# Compute full flux vector
flux = model.pfv_to_flux(M_vec, K_vec)
print(f"Coni-PFV flux: {flux.astype(int)}")
#Coni-PFV flux: [ 3 -8 -4  0  0  4 -8  8  0 -8  3 -6  0  0  0  0]
\end{lstlisting}
The method \texttt{pfv\_to\_flux} implements the relations \eqref{eq:coniPFV-relations} and returns the complete flux vector in the ordering of \eqref{eq:coniPFV-flux-ansatz}.
With this flux vector fixed, the next step is to evaluate an initial seed using the perturbatively flat direction \eqref{eq:PFV_flat_direction}:
\begin{lstlisting}[language=Python]
tau0 = 5*1j 
z0 = model.pfv_to_moduli(M_vec, K_vec, tau0)
z0    
# Array([0.+4.726e-10j, 0.+3.75j, 0.+1.875j])
\end{lstlisting}
The method \texttt{pfv\_to\_moduli} evaluates the perturbatively flat bulk profile \eqref{eq:PFV_flat_direction} at the supplied value $\tau_0$ and combines it with the leading analytic estimate \eqref{eq:zcf_corrected} for the conifold modulus which here gives
\begin{equation}
|\langle z_{\mathrm{cf}}\rangle_{\mathrm{lin}}|\approx 4.726\times 10^{-10}\, .
\end{equation}
The resulting moduli values stored in \texttt{z0} are used as the initial condition for solving the complete $F$-term equations \eqref{eq:fflat}.
Following the tutorial, we solve these equations in real coordinates with \texttt{scipy.optimize.root}:
\begin{lstlisting}[language=Python]
from scipy.optimize import root
# Get array of real moduli values (for optimisation purposes)
cz0 = jnp.conj(z0)
ctau0 = jnp.conj(tau0)
x0 = model._convert_complex_to_real(z0,cz0,tau0,ctau0)
# Run scipy.optimize.root method to find solutions to DW=0
res = root(model.DW_x,x0,args=(flux,),jac=model.dDW_x,
			tol=1e-10,method="hybr")
res
# message: The solution converged.
# success: True
# status: 1
# fun: [1.72e-14  7.94e-14  ... ]
# x: [0.0 4.89e-06 0.0 1.98e+00 0.0 9.91e-01 0.0 2.65e+00]
# ...
\end{lstlisting}
The solver converges with all displayed components of the $F$-term residual below $10^{-13}$ and yields the approximate solution
\begin{equation}\label{eq:coniPFVsol1} 
|z^{1}|\equiv |z_{\mathrm{cf}}|\approx 4.89\times 10^{-6}\, ,\qquad z^{2} \approx  1.98\I\, ,\qquad z^{3}\approx0.99\I\, ,\qquad\tau\approx  2.65\I\, .
\end{equation}
The normalised flux superpotential \eqref{eq:WGVW} at this solution is evaluated as follows:
\begin{lstlisting}[language=Python]
z,_,tau,_ = model._convert_real_to_complex(res.x)
W = model.W(z, tau, flux, normalise=True)
print("Value of W: ",np.abs(W))
# Value of W:  0.0006881548097066153
\end{lstlisting}
This agrees with Eq.~(4.59) in \cite{Demirtas:2020ffz}.
At the numerical solution \eqref{eq:coniPFVsol1}, \texttt{compute\_zcf} evaluates the linearised conifold profile \eqref{eq:zcf_corrected} at the numerical bulk moduli and axio-dilaton. The result can then be compared directly with the numerical value obtained above:
\begin{lstlisting}[language=Python]
# Extract bulk moduli (in conifold basis)
zb = z[1:]
czb = jnp.conj(zb)
ctau = jnp.conj(tau)
# <z_cf>_lin in terms of the bulk fields
zcf_lin = model.compute_zcf(zb,czb,tau,ctau,flux)
# <z_cf>_lin using the PFV formulas (\delta \tilde{W}_1=0)
zcf_pfv = model.compute_zcf(zb,czb,tau,ctau,flux,mode="pfv")
print(f"Numerical <z_cf>: {np.abs(z[0])}")
print(f"Full linearised <z_cf>_lin: {np.abs(zcf_lin)}")
print(f"PFV <z_cf>_lin: {np.abs(zcf_pfv)}")
# Numerical <z_cf>: 4.894372672814794e-06
# Full linearised <z_cf>_lin: 4.891864027307839e-06
# PFV <z_cf>_lin: 4.909465652546943e-06
\end{lstlisting}
The default call evaluates the general linearised profile at the refined bulk fields, while \texttt{mode="pfv"} evaluates the specialised perturbatively flat approximation with $\delta\widetilde W_1=0$. For this benchmark, the magnitudes of the general and PFV estimates differ only slightly from the numerical result by approximately $5.1\times 10^{-4}$ and $3.1\times 10^{-3}$ in relative terms, respectively.

\begin{figure}[t]
    \centering
    \includegraphics[width=\textwidth]{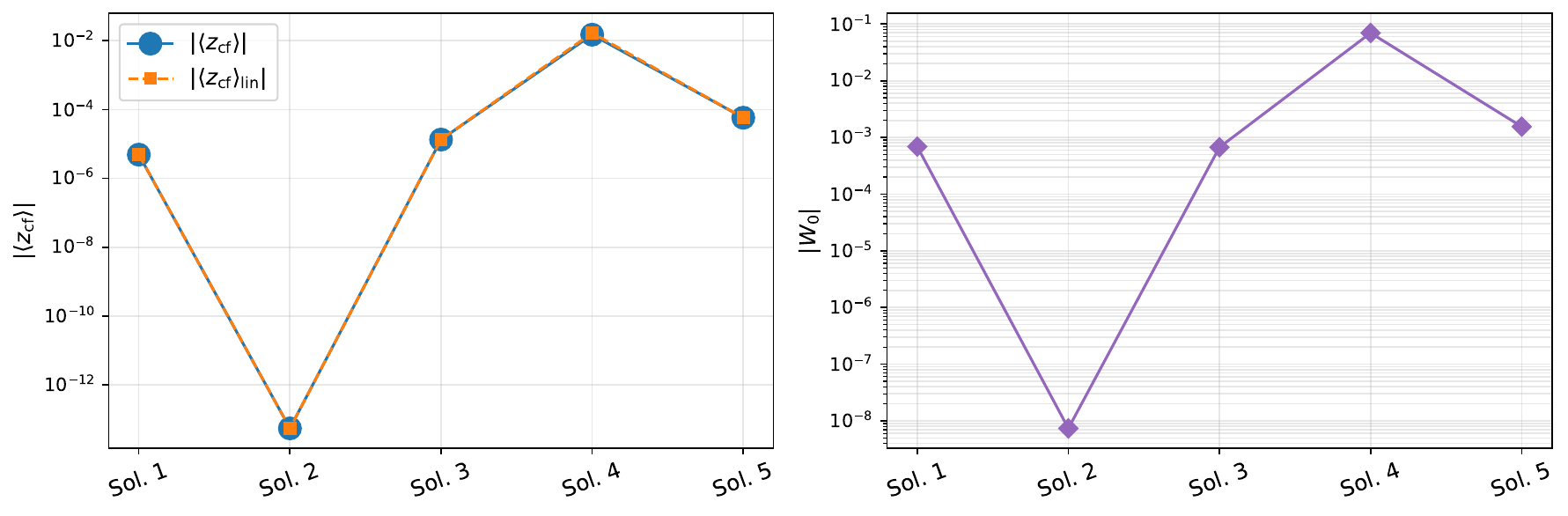}
    \caption{The five flux choices of
Tab.~\ref{tab:coniPFV-benchmark-fluxes}, in table order.
\emph{Left:} Numerical values of $|z_{\mathrm{cf}}|$ and leading
coni-PFV estimates evaluated at the refined axio-dilaton.
\emph{Right:} $|W|$ at the numerical solutions in the convention
of \eqref{eq:WGVW}.}
    \label{fig:coniPFV-benchmark}
\end{figure}

Applying the same workflow to the remaining four flux choices of \cite{Demirtas:2020ffz} gives the results summarised in Tab.~\ref{tab:coniPFV-benchmark-fluxes} and visualised in Fig.~\ref{fig:coniPFV-benchmark}.
The five numerical solutions span more than ten orders of
magnitude in $|z_{\mathrm{cf}}|$. The leading coni-PFV estimate
in Fig.~\ref{fig:coniPFV-benchmark} differs from the numerical
magnitude by less than one per cent in four cases. 
The right panel shows that the benchmark values of $|W_0|$ cover a broad range. This is expected: the five flux choices were selected to illustrate different properties of the coni-PFV construction, not to sample a common distribution. The comparison of $z_{\mathrm{cf}}$ therefore tests the analytic conifold profile across solutions with substantially different bulk superpotentials and throat hierarchies.

Let us stress that the current high-level interface does not reproduce the complete arithmetic search of admissible pairs $(\vec M,\vec K)$ performed in
\cite{Demirtas:2020ffz}.
In particular, \texttt{pfv\_to\_flux} converts a supplied flux pair, but it does not solve the Diophantine search problem that generated the original ensemble.
That enumeration is a separate combinatorial problem, which can be addressed using the strategies described in \cite{McAllister:2024lnt,McAllister:2025qwq,Compagnin:2026pwm}. A public implementation for constructing and verifying PFV and coni-PFV candidates is provided by the \texttt{pfvs} package~\cite{Nate:2026pfvs}.

\subsection{From the benchmark to general coni-LCS vacua}
\label{sec:jaxvacua-general-conilcs}

The benchmark above uses special flux choices \eqref{eq:coniPFV-flux-ansatz} and relations \eqref{eq:coniPFV-relations} in order to arrive at an analytic bulk starting point.
These restrictions are not part of the general coni-LCS implementation as introduced in \S\ref{sec:coniLCS_flux}.
Indeed, for a general integral flux vector with $M^{1}-\tau H^{1}\neq 0$, the profile
\eqref{eq:zcf_corrected} defines a local approximation for $z_{\mathrm{cf}}$ at specified values of the bulk fields.
We proceed as follows:
\begin{enumerate}
    \item We propose bulk fields and fluxes using the ISD-guided
    construction of~\cite{Schachner:2026jaxvacua}.
    \item For seed fluxes with $M^1-\tau H^1\neq0$, we evaluate
    \eqref{eq:zcf_corrected} to obtain an initial value for the conifold modulus
    $z_{\mathrm{cf}}$.
    \item At this point in moduli space we update the conifold fluxes using the ISD condition \eqref{eq:ISD} evaluated using the value from \eqref{eq:zcf_corrected}.
    \item With the resulting integral fluxes held fixed, we solve the complete $F$-term equations \eqref{eq:fflat} for all complex structure moduli and the axio-dilaton.
\end{enumerate}

The analytic profile also makes it possible to formulate a reduced theory in which the conifold modulus is treated as a heavy mode that has been integrated out. 
The same model can be passed to \texttt{ConifoldFreezer}, which evaluates the field-dependent conifold profile and reconstructs the complete moduli vector from the bulk fields. The resulting reduced potential, pullback metric, and Schur-complement spectrum are analysed in
\S\ref{sec:catalogue-integrating-out}. Their derivation is given in
App.~\ref{app:integrating-out-conifold}. 

As already demonstrated above, the helper
\texttt{find\_conifolds} searches triangulations of a toric polytope for the implemented shrinking-curve realisation: a flippable edge in an appropriate two-face whose associated curve is an extremal generator of the Mori cone. It returns \texttt{Conifold} objects containing the charge, multiplicity, and basis data required by the period construction. When triangulations are not supplied, they are generated internally, which can be expensive. 
For the search below we use the geometric data supplied through
\texttt{stringforge}~\cite{Schachner:2026stringforge}. The
accompanying database~\cite{Schachner:2026cydatabase} contains
$950{,}909$ orientifold models with $h^{1,2}\leq11$ and
$3{,}934{,}640$ associated conifold limits.

\section{New catalogue of coni-LCS flux vacua}
\label{sec:coniLCS-catalogue}

We now apply this construction to obtain a catalogue of Type~IIB
flux vacua near conifold loci.\footnote{For earlier searches near
conifold points see e.g.~\cite{Giryavets:2003vd,Giryavets:2004zr,Conlon:2004ds,DeWolfe:2004ns,CaboBizet:2016uzv,Blumenhagen:2016bfp,Cole:2019enn,Plauschinn:2023hjw}.}
For each solution we record the geometry, integral
fluxes and stabilised fields, together with the residuals of the $F$-term equations.
The catalogue addresses a different question from earlier constructions based on the coni-PFV flux ansatz~\cite{Demirtas:2020ffz,Alvarez-Garcia:2020pxd}. The restricted flux locus is reviewed in \S\ref{sec:coniPFV}, with the explicit ansatz and flux relations given in \eqref{eq:coniPFV-flux-ansatz} and \eqref{eq:coniPFV-relations}. Here we instead consider flux choices that are not constrained by those relations. The aim is to determine whether the coni-LCS regime can be used to construct and certify broad ensembles of near-conifold solutions of the complete $F$-term equations \eqref{eq:fflat}.

Throughout this section, a \emph{vacuum} means an $F$-flat solution of the tree-level no-scale effective theory for the axio-dilaton and complex structure moduli, satisfying \eqref{eq:fflat}. The K\"ahler moduli are not stabilised, and the solutions should not be interpreted as complete four-dimensional string vacua.

The catalogue allows us to test the coni-LCS expansion for a range of geometries and integral fluxes satisfying the flux-charge bound $N_{\mathrm{flux}}\leq Q_O$. We compare the analytic profile
\eqref{eq:zcf_corrected} with the numerical solutions and study the reduced theory obtained by integrating out the conifold modulus when it is sufficiently heavy.

\subsection{Catalogue construction}
\label{sec:catalogue-construction}

\begin{table}[t!]
    \centering
    \begin{tabular}{c r r r}
        \toprule
        $h^{1,2}$ & \#phases & \#coni-LCS limits & \#solutions\\
        \midrule
        $2$ & $2$   & $2$       & $1{,}356$\\
        $3$ & $24$  & $32$      & $13{,}499$\\
        $4$ & $129$ & $200$     & $76{,}634$\\
        $5$ & $564$ & $1{,}302$ & $160{,}189$\\
        \midrule
        Total & $719$ & $1{,}536$ & $251{,}678$\\
        \bottomrule
    \end{tabular}
    \caption{Number of triangulation phases, coni-LCS limits and
$F$-flat solutions in the catalogue, grouped by $h^{1,2}$.}
    \label{tab:conilcs-catalogue-size}
\end{table}

We consider Calabi--Yau threefold hypersurfaces associated with four-dimensional reflexive polytopes in the Kreuzer--Skarke list \cite{Kreuzer:2000xy}, restricting to models with $h^{1,2}=2,3,4,5$. For this range, the relevant fine, regular, star triangulations have been enumerated, and for each triangulation the conifold limits satisfying the geometric assumptions of \S\ref{sec:coniLCS} have been identified~\cite{Schachner:2026stringforge}. We keep only those models for which a suitable O3/O7 orientifold with $h^{2,1}_{+}=h^{1,1}_{-}=0$ is known to exist, using the systematic toric orientifold constructions of \cite{Moritz:2023jdb,Jefferson:2022ssj}; see also \cite{Crino:2022zjk}. We furthermore impose local cancellation of the D7-brane tadpole.\footnote{The catalogue imposes the flux-charge bound
$N_{\mathrm{flux}}\leq Q_O$, not full D3-brane tadpole cancellation.
For $119{,}984$ of the $251{,}678$ solutions, $Q_O-N_{\mathrm{flux}}$ is
odd and hence cannot be supplied by mobile D3-branes alone in the
double-cover convention of \eqref{eq:D3tadpole}. Non-trivial D7-brane
gauge bundles can also carry D3-brane charge: explicit
$\mathrm{PSO}(8)$ bundles that cancel the mod-two flux-quantisation
obstruction in a specific orientifold were constructed
in~\cite{Compagnin:2026pwm}. We did not attempt to construct such bundles here.}
In the orientifold double-cover convention of \eqref{eq:D3tadpole}, the resulting contribution from localised sources is then
\begin{equation}
    Q_O = h^{1,1}+h^{1,2}+2\, .
\end{equation}
We specify a coni-LCS limit by the Hodge numbers and the identifiers
of the polytope, triangulation and shrinking curve class in the
conventions of~\cite{Schachner:2026stringforge,Schachner:2026cydatabase}. A given triangulation
phase can admit several conifold limits. We therefore count phases
and limits separately; neither count measures the number of
topologically distinct Calabi--Yau threefolds.

The search begins with the ISD-guided construction described in the accompanying \texttt{jaxvacua} paper~\cite{Schachner:2026jaxvacua}. At a sampled point in moduli space, part of the integral flux data is chosen from a finite proposal range. The complementary flux components are first determined over the reals by the ISD condition \eqref{eq:ISD} and are then projected onto the integral flux lattice.
For $M^1-\tau H^1\neq0$ we use \eqref{eq:zcf_corrected} to initialise
the conifold modulus. After updating the fluxes, we solve
\eqref{eq:fflat}, map the fields to the chosen axion and
$\mathrm{SL}(2,\mathbb Z)$ fundamental domains, transform the fluxes
accordingly and remove duplicates.
We require $N_{\mathrm{flux}}\leq Q_O$, a positive-definite
K\"ahler metric and convergence of the mirror worldsheet instanton
expansion.

The resulting catalogue contains the model choices and solutions listed in
Table~\ref{tab:conilcs-catalogue-size}.
The target numbers of solutions per model choice were $100$, $50$, $10$, and $5$ for $h^{1,2}=2,3,4,5$, respectively. These unequal targets are a computational choice. In particular, we stress that the counts in Table~\ref{tab:conilcs-catalogue-size} cannot be used to compare the relative abundance of vacua at different Hodge numbers.
The aim is to obtain examples across the coni-LCS limits at $h^{1,2}\leq 5$ in the database~\cite{Schachner:2026stringforge,Schachner:2026cydatabase},
rather than to estimate their relative abundance.

We use \texttt{jaxvacua} to construct the solutions and
\texttt{stringforge}~\cite{Schachner:2026stringforge} to organise
the catalogue for release through the \texttt{vacua\_vault}~\cite{vacuavault}.
For reproducibility, each vacuum record identifies the parent geometry, triangulation, and conifold direction together with all data to reproduce the solution.
This initial release is designed to be extensible. Subsequent revisions can add the results of K\"ahler moduli stabilisation without changing the identity of the underlying solution. In particular, the conifold class stored with each row makes the catalogue a natural source of seeds for the monodromy-continuation analysis discussed in \S\ref{sec:monodromy-staircases}.

\begin{figure}[t!]
    \centering
    \includegraphics[width=0.9\textwidth]{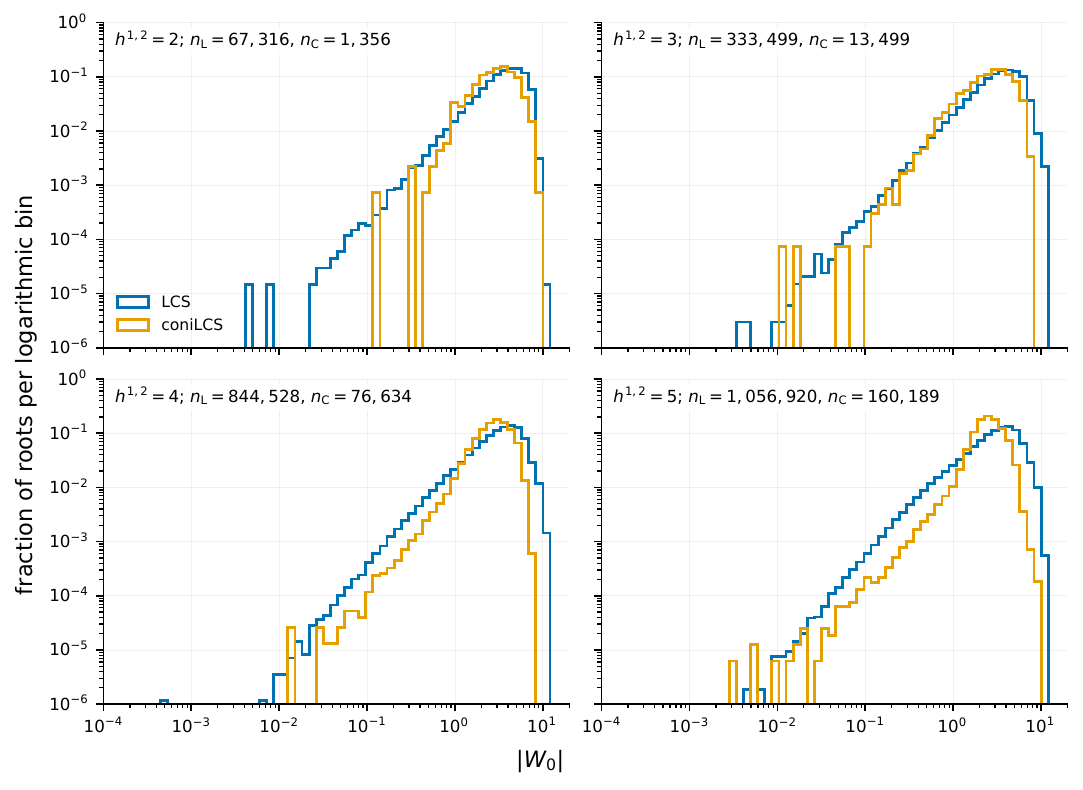}
    \caption{Distribution of the gauge-invariant flux superpotential
    $|W_0|$ defined in \eqref{eq:superpotGI} for the LCS (blue) and
    coni-LCS (orange) catalogues. Each panel shows a fixed $h^{1,2}$.
    The bin heights give the fraction of solutions in each logarithmic
    bin, normalised separately to the sample sizes $n_{\mathrm L}$
    and $n_{\mathrm C}$ indicated in the panel.
    }
    \label{fig:landscape-W0}
\end{figure}

\begin{figure}[t!]
    \centering
    \includegraphics[width=0.9\textwidth]{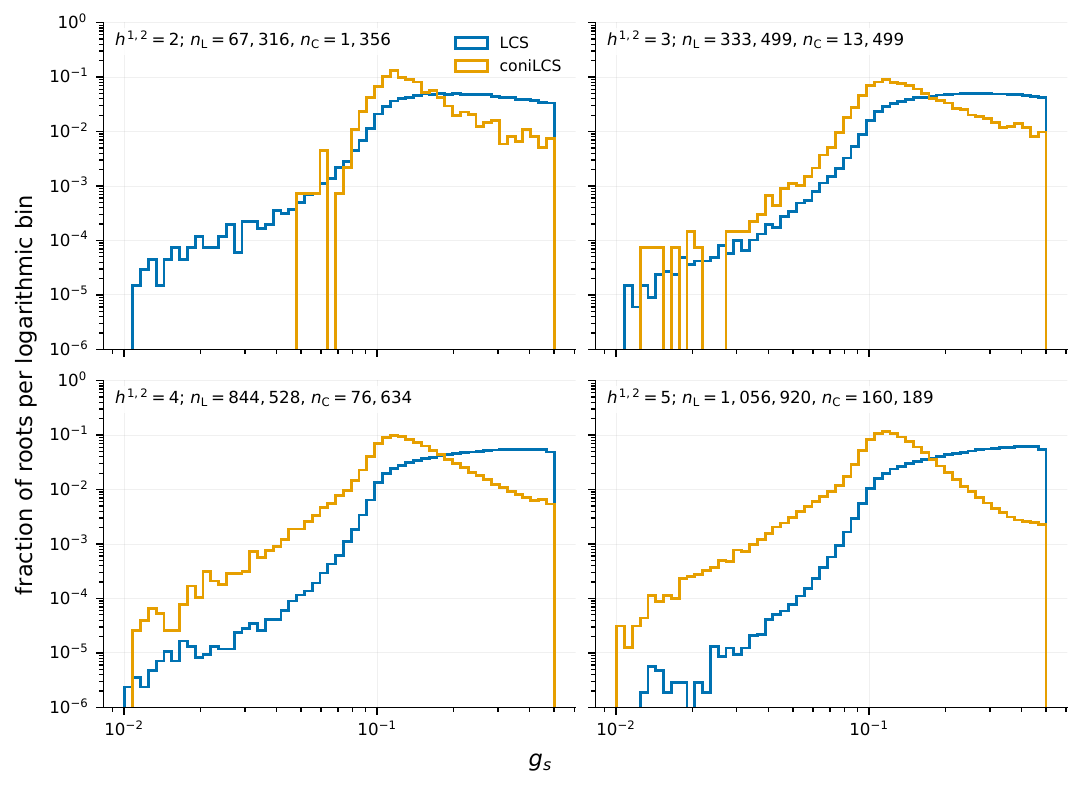}
    \caption{Distribution of the string coupling
    $g_s=1/\mathrm{Im}(\tau)$ in the LCS (blue) and coni-LCS
    (orange) catalogues. As in Fig.~\ref{fig:landscape-W0}, each
    histogram gives the fraction of the $n_{\mathrm L}$ or
    $n_{\mathrm C}$ solutions in the panel falling in each
    logarithmic bin. The bin heights are not densities per unit
    $g_s$.
    }
    \label{fig:landscape-gs}
\end{figure}

\subsection{Catalogue overview and comparison with the LCS ensemble}
\label{sec:catalogue-overview}

We compare the $251{,}678$ coni-LCS solutions in
Tab.~\ref{tab:conilcs-catalogue-size} with the LCS catalogue of
the accompanying \texttt{jaxvacua} paper~\cite{Schachner:2026jaxvacua}. We first consider the
gauge-invariant flux superpotential
\begin{equation}
\label{eq:superpotGI}
    W_0 = \left\langle \ee^{K/2} W \right\rangle\, ,
\end{equation}
and the string coupling $g_s$. The LCS catalogue covers $1{,}021$
triangulation phases, including all $719$ phases represented in the
coni-LCS catalogue. It contains $67{,}316$, $333{,}499$, $844{,}528$
and $1{,}056{,}920$ solutions for $h^{1,2}=2,3,4,5$, respectively,
giving a total of $2{,}302{,}263$ solutions. The comparison uses the
full LCS catalogue, without restricting it to the common phases.

The two catalogues differ both in their geometric coverage and in
the way the fluxes are sampled. We therefore compare the shapes of
the observed distributions at fixed $h^{1,2}$, without interpreting
them as a measure on the space of flux vacua.
The distributions of $|W_0|$ in Fig.~\ref{fig:landscape-W0} overlap
substantially. The median is lower in the coni-LCS sample for each
of the four Hodge numbers. For $h^{1,2}=2,3,4,5$ the respective
medians are $3.01$, $2.76$, $2.84$ and $2.51$, compared with
$3.78$, $3.48$, $3.39$ and $3.20$ at LCS.

In the continuous flux approximation
it has been argued that 
$\mathrm{d}N/\mathrm{d}\log|W_0|\propto |W_0|^2$ \cite{Denef:2008wq}.
Hence, the suppression at small
$|W_0|$ in Fig.~\ref{fig:landscape-W0} is compatible with this prediction.
The similarity of the two distributions has a direct interpretation in the
coni-LCS expansion. According to
\eqref{eq:Wdecomp_main} and \eqref{eq:WconiExp_main}, the
conifold contribution $W_{\mathrm{coni}}$ to the superpotential vanishes as
$z_{\mathrm{cf}}\ln(z_{\mathrm{cf}})$, whereas
$W_{\mathrm{bulk}}$ remains finite at the conifold locus. For general flux
choices, the magnitude of $W_0$ is therefore controlled predominantly by the
regular bulk periods rather than by the small conifold modulus. The resulting
broad distributions are qualitatively consistent with the approximately
Gaussian distributions of the complex $W_0$ found in explicit LCS ensembles
in \cite{Ebelt:2023clh}.

\begin{figure}[t]
    \centering
    \includegraphics[width=0.9\textwidth]{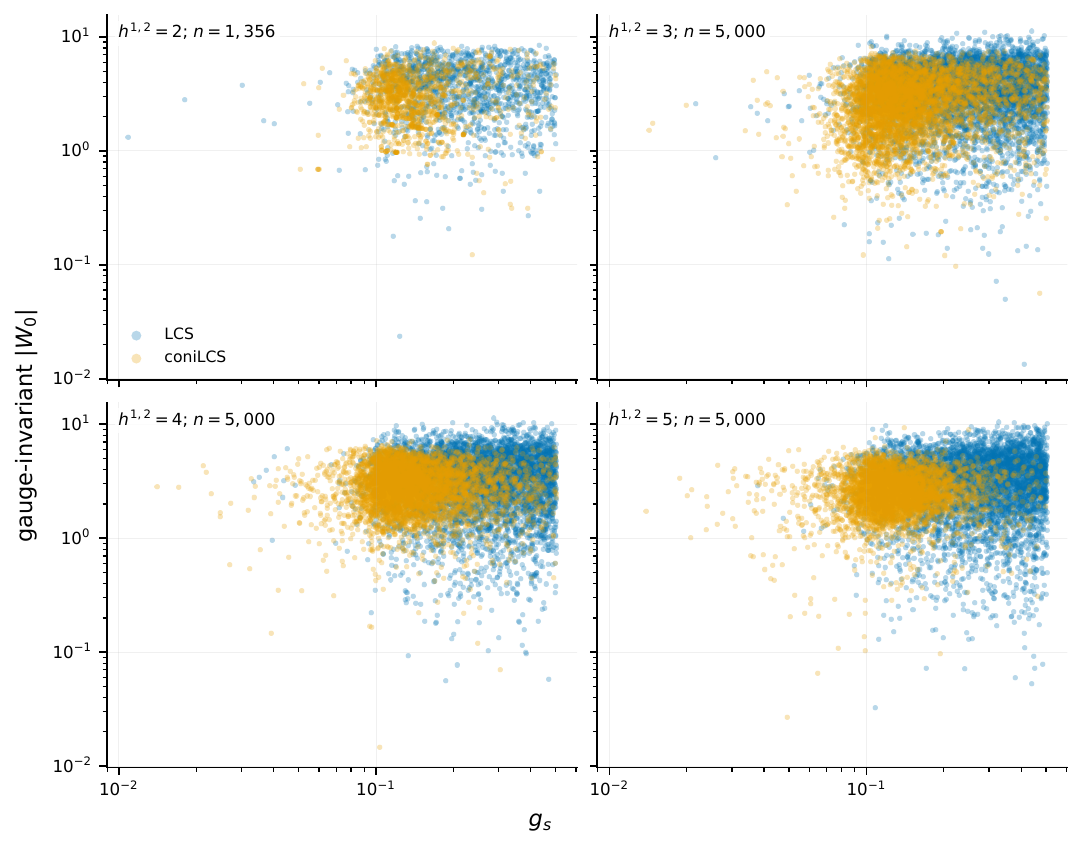}
    \caption{Gauge-invariant superpotential $|W_0|$ against $g_s$
    for LCS (blue) and coni-LCS (orange) solutions. Each panel shows
    $n$ solutions from each catalogue, with $n=1{,}356$ for
    $h^{1,2}=2$ and $n=5{,}000$ for $h^{1,2}=3,4,5$.
    For $h^{1,2}=2$ we show the entire coni-LCS sample. All other
    samples are drawn uniformly without replacement within each
    catalogue and Hodge number. The relative point densities do
    not measure the relative abundance of the two classes of vacua.
    }
    \label{fig:landscape-W0gs}
\end{figure}

The distributions of $g_s$ differ more markedly. In all four
coni-LCS samples the most populated logarithmic bin is centred at
$g_s\simeq0.12$. The LCS distributions peak at larger
couplings. The median $g_s$ ranges from
$0.124$ to $0.137$ in the coni-LCS samples and from $0.214$ to
$0.272$ at LCS.
It is useful to compare the distribution of the string coupling with the continuum prediction reviewed in Sec.~6.4.2 of Ref.~\cite{Denef:2008wq}. In the continuous flux approximation, the vacuum index density is uniform with respect to the Poincar\'e measure on the axio-dilaton moduli space,
\begin{equation}
    \mathrm{d}I_{\mathrm{vac}}
    \propto
    \frac{\mathrm{i}\,\mathrm{d}\tau\wedge\mathrm{d}\bar{\tau}}
         {(\tau-\bar{\tau})^2}.
\end{equation}
After integrating over the axion and using
$g_s=(\mathrm{Im}(\tau))^{-1}$, this implies
\begin{equation}
    \frac{\mathrm{d}N}{\mathrm{d}g_s}
    \simeq \mathrm{const}.
\end{equation}
Thus, the expected distribution is uniform in the \emph{linear} variable
$g_s$, rather than in $\log g_s$.

The histograms in Fig.~\ref{fig:landscape-gs} use logarithmically
spaced bins and display the fraction of vacua in each bin. Consequently, a
distribution that is uniform in $g_s$ does not appear horizontal in this
representation. Instead,
\begin{equation}
    \frac{\mathrm{d}N}{\mathrm{d}\log g_s}
    =
    g_s\frac{\mathrm{d}N}{\mathrm{d}g_s}
    \propto g_s,
\end{equation}
corresponding to a line of unit slope on logarithmic axes. Conversely, a
distribution that is approximately flat per logarithmic bin would imply
$\mathrm{d}N/\mathrm{d}g_s\propto g_s^{-1}$, and should not be interpreted
as a uniform distribution of $g_s$.

Over the representative interval $0.11\lesssim g_s\lesssim0.30$, fits to
the LCS catalogue give logarithmic slopes of approximately
$0.17,\,0.54,\,0.79,$ and $1.05$ for
$h^{2,1}=2,3,4,$ and $5$, respectively. The higher-dimensional
catalogues therefore approach the continuum expectation
$\mathrm{d}N/\mathrm{d}g_s\simeq\mathrm{const.}$, while the
$h^{2,1}=2$ and $3$ samples remain noticeably flatter in logarithmic
bins. The turnover at $g_s\sim 0.1$ is also qualitatively compatible with
the expected breakdown of the continuum approximation at sufficiently weak
coupling, where discreteness and void effects of the flux lattice become important.

We do not interpret the peak in the coni-LCS samples as a universal
property of conifold vacua. The axio-dilaton enters the exponent in
\eqref{eq:zcf_corrected}, which we use to initialise the search.
Both the proposal distribution and the subsequent acceptance
criteria can therefore affect the observed distribution of $g_s$.

Figure~\ref{fig:landscape-W0gs} shows that the shift towards weaker
coupling in the coni-LCS sample persists over a broad range of
$|W_0|$. At fixed $g_s$ both catalogues exhibit a substantial spread
in $|W_0|$. In particular, proximity to the conifold does not by
itself suppress the regular bulk contribution to the superpotential
in \eqref{eq:Wdecomp_main}.

\begin{figure}[t!]
    \centering
    \includegraphics[width=0.9\linewidth]{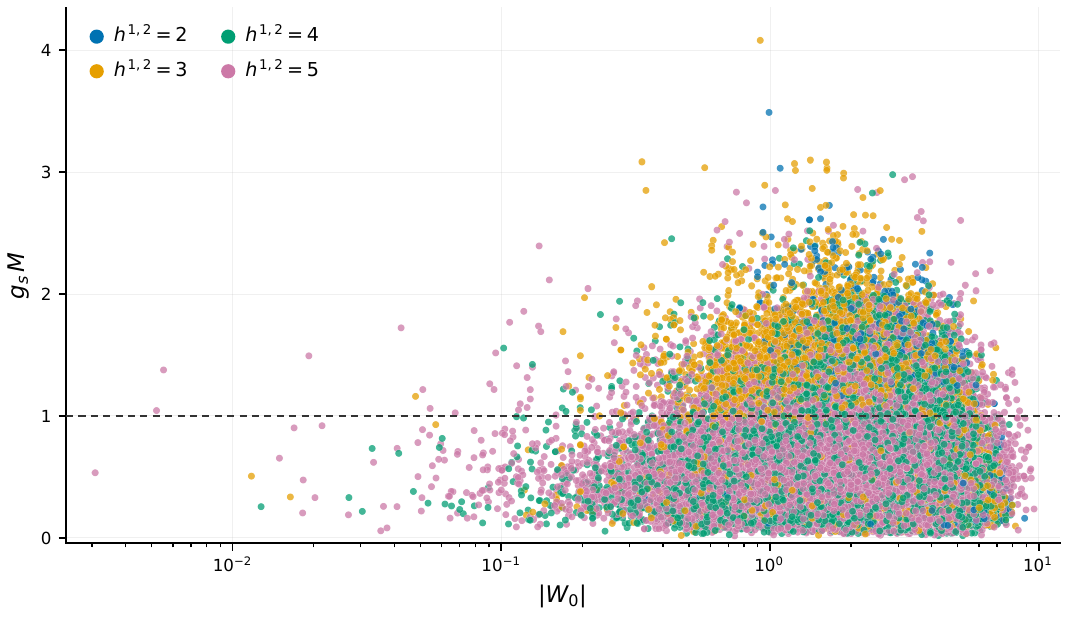}
    \caption{The conifold flux parameter $g_s M$ against the
    gauge-invariant superpotential $|W_0|$ for the $248{,}648$
    coni-LCS solutions with non-zero RR flux $M=M^1$ through the
    vanishing cycle. Colours distinguish $h^{1,2}=2,3,4,5$.
    The $3{,}030$ solutions with $M=0$ are omitted from this plot
    only. The dashed line marks $g_s M=1$ for orientation.}
    \label{fig:conilcs-gsM-W0}
\end{figure}

A small value of $|z_{\mathrm{cf}}|$ does not by itself imply a
weakly curved warped throat. For $H^1=0$, small curvature at the
tip of a Klebanov--Strassler throat requires
$g_s M\gg1$~\cite{Klebanov:2000hb,Giddings:2001yu,Demirtas:2020ffz}.
Of the $243{,}368$ solutions with $H^1=0$ in
Fig.~\ref{fig:conilcs-gsM-W0}, $394$ have $g_s M>2$ and only
$11$ have $g_s M>3$, all at $h^{1,2}=2,3$. The largest value
is $4.08$, falling to $1.73$ among the $91$ solutions in this
sector with $|W_0|<0.1$. For the remaining $5{,}280$ plotted
solutions, $H^1\neq0$ and the coefficient of the logarithm in
\eqref{eq:Dzcf_linear_main} involves $M^1-\tau H^1$. We therefore
do not use $g_s M$ alone as a curvature diagnostic in this
sector.

\subsection{Mass diagnostics and the reduced conifold theory}
\label{sec:catalogue-integrating-out}

\begin{figure}[t!]
    \centering
    \includegraphics[width=0.95\textwidth]{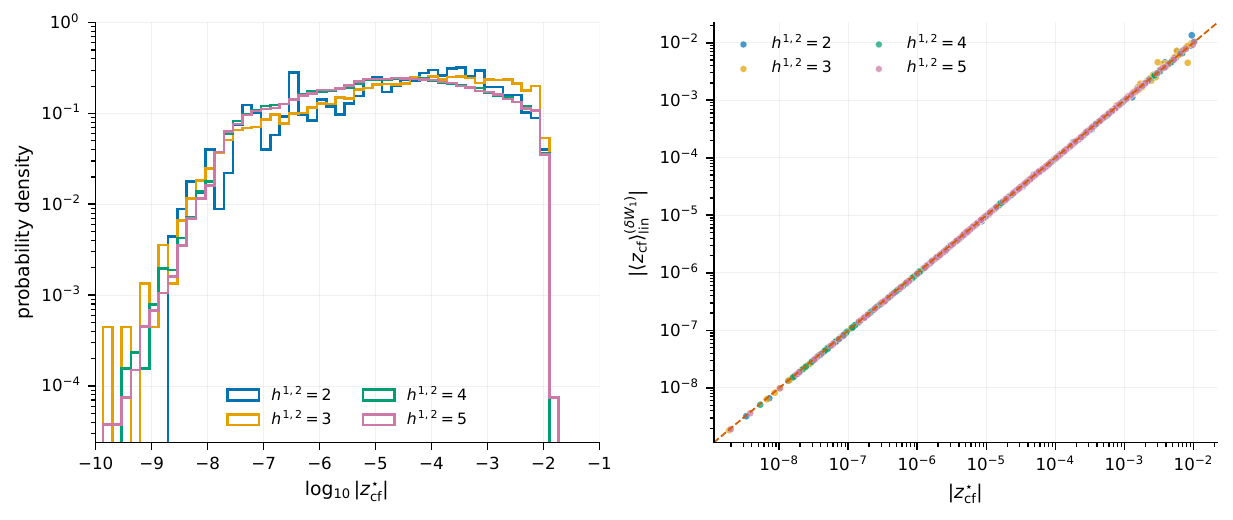}
    \caption{Numerical conifold modulus and the corrected linear profile.
    \emph{Left:} Numerical values of $|z_{\mathrm{cf}}|$ for all coni-LCS vacua of Tab.~\ref{tab:conilcs-catalogue-size}.
    \emph{Right:} Magnitude of the corrected estimate
\eqref{eq:zcf_corrected} against $|z_{\mathrm{cf}}^\star|$
for the $1{,}000$ solutions entering the profile test.
The diagonal denotes equality.
    }
    \label{fig:catalogue-zcf-validation}
\end{figure}

We first test how accurately the analytic profile reproduces the
numerical value $z_{\mathrm{cf}}^\star$ of the conifold modulus.
We then ask whether its dependence on the bulk fields reproduces
the lightest mass in the reduced theory.
The left panel of Fig.~\ref{fig:catalogue-zcf-validation} shows
the distribution of $|z_{\mathrm{cf}}^\star|$ for all solutions in Tab.~\ref{tab:conilcs-catalogue-size}. The smallest and largest values of
$|z_{\mathrm{cf}}^\star|$ are approximately $1.35\times10^{-10}$
and $1.88\times10^{-2}$, respectively.
The distribution reflects the sampling and acceptance criteria of the search.

\begin{figure}[t]
    \centering
    \includegraphics[width=0.95\linewidth]{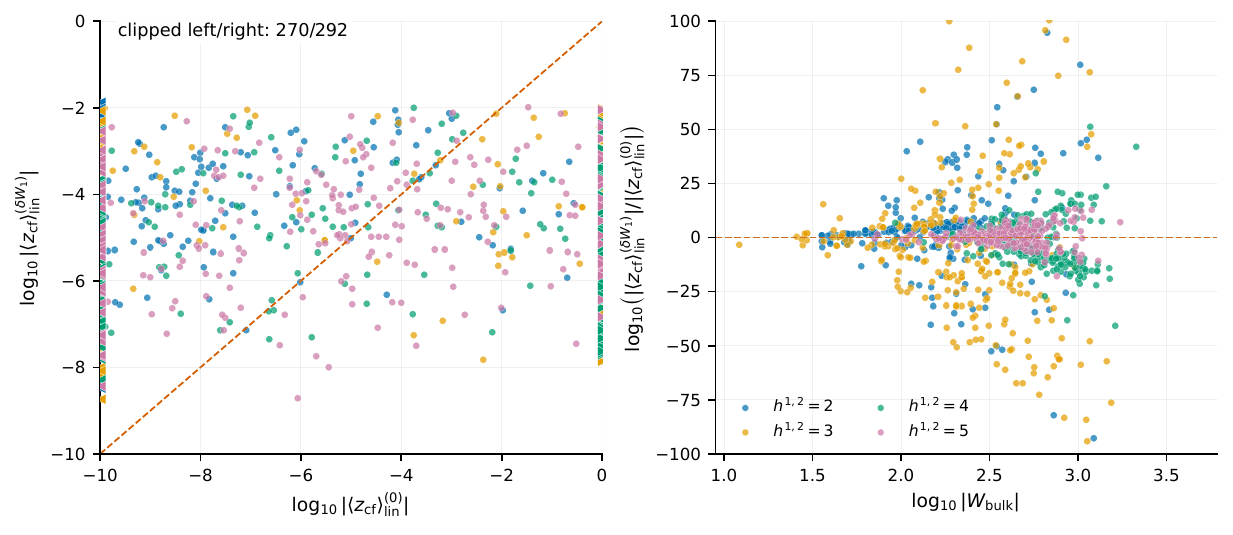}
    \caption{Effect of the K\"ahler-covariant correction on the
    $1{,}000$ profile estimates. Colours denote $h^{1,2}$ in both
    panels. \emph{Left:} Logarithms of the corrected and uncorrected
    magnitudes in \eqref{eq:conilcs-linear-zcf-notation}.
    Triangles at the left and right boundaries denote $270$ and
    $292$ uncorrected values outside the displayed interval,
    respectively. \emph{Right:} Base-ten logarithm of the ratio of
    the corrected to the uncorrected magnitude, evaluated before
    clipping, against $\log_{10}|W_{\mathrm{bulk}}|$. 
    The dashed lines denote equal magnitudes.}
    \label{fig:conilcs-linear-zcf-correction}
\end{figure}

For a more detailed validation, we select a
diagnostic sample of $1{,}040$ with $260$ roots for each value
$h^{1,2}=2,3,4,5$.
The sample is designed to cover a broad range of conifold scales
in four geometries.
We distinguish the uncorrected ($\delta \widetilde{W}_1=0$) and K\"ahler-covariant linearised profiles \eqref{eq:zcf_corrected} by
\begin{equation}
\label{eq:conilcs-linear-zcf-notation}
    \left\langle z_{\mathrm{cf}}\right\rangle_{\mathrm{lin}}^{(0)}
    \qquad\text{and}\qquad
    \left\langle z_{\mathrm{cf}}\right\rangle_{\mathrm{lin}}^{(\delta \widetilde{W}_1)}\, ,
\end{equation}
respectively. 
For the profile test we evaluate both estimates at the numerical
bulk fields and axio-dilaton, using the fluxes of the solution.
Fig.~\ref{fig:catalogue-zcf-validation} compares the magnitudes of the numerical root and the corrected estimate $\langle z_{\mathrm{cf}}\rangle_{\mathrm{lin}}^{(\delta \widetilde{W}_1)}$.
To test the phase as well, we use the complex relative error
\begin{equation}
\label{eq:conilcs-zcf-complex-error}
    \epsilon
    \coloneqq
    \frac{
        \left|
            z_{\mathrm{cf}}^\star
            -
            \left\langle z_{\mathrm{cf}}\right\rangle_{\mathrm{lin}}
        \right|
    }{
        \left|z_{\mathrm{cf}}^\star\right|
    }\, .
\end{equation}
For these $1{,}000$ solutions the corrected profile has a median
complex relative error
\begin{equation}
    \operatorname{median}
    \left(
        \epsilon
    \right)
    =
    2.33\times10^{-3}\, ,
\end{equation}
a $90$th percentile of $2.46\times10^{-2}$, and a maximum error of
$7.08\times10^{-1}$. 
This shows that indeed \eqref{eq:zcf_corrected} is an excellent prior on the actual value of the conifold modulus, especially at small values.
The K\"ahler-covariant term is essential for this agreement. It improves the
complex relative error for every state in the diagnostic sample. Its effect
cannot, however, be treated as a uniformly small perturbation as can be easily inferred from Fig.~\ref{fig:conilcs-linear-zcf-correction}.

On the left of Fig.~\ref{fig:conilcs-linear-zcf-correction}, we compare the values of the two approximations for $z_{\mathrm{cf}}$ in \eqref{eq:conilcs-linear-zcf-notation}.
The plot on the right instead shows the relative size of both as functions of $|W_{\mathrm{bulk}}|$ which enters \eqref{eq:zcf_corrected}.
The large deviations between the two approximations is a direct consequence of the exponential dependence in
\eqref{eq:zcf_corrected}: a finite change in the regular coefficient can
shift the predicted conifold modulus by many orders of magnitude.
The effect is particularly pronounced for the examples with
$h^{1,2}=2,3$. As illustrated in the right panel of
Fig.~\ref{fig:conilcs-linear-zcf-correction}, neglecting
$\delta\widetilde W_1$ can lead to substantial deviations even
when the numerical solution lies well within the coni-LCS
regime.

Agreement between
$z_{\mathrm{cf}}^\star$ and the analytic profile tests the location of the
vacuum, but not the derivatives required by a reduced effective theory.
Physically, integrating out $z_{\mathrm{cf}}$ gives the effective theory relevant below the conifold mass scale, provided that both real components of the conifold modulus are parametrically heavier than the bulk fields in the low-energy theory (see e.g. \cite{Blumenhagen:2016bfp,Crino:2020qwk,CaboBizet:2024itt}).
To integrate out the conifold modulus consistently, its response to variations
of the bulk fields must be included in both the scalar Hessian and the
field space metric. Moreover, a reduced EFT interpretation requires the
conifold fluctuations to be stable and heavier than every mode retained in
the light theory.
Numerically, eliminating the conifold direction before diagonalising the light spectrum becomes necessary when the heavy and light scales are separated by many orders of magnitude. In this regime, the full generalised eigenvalue problem can become poorly conditioned in finite-precision arithmetic, making the smallest eigenvalues sensitive to round-off.
Removing the conifold directions first reduces the range of scales entering the final light-sector calculation.

We describe the real field space using coordinates
\begin{equation}
\label{eq:catalogue-field-space-split}
    x^M
    =
    \bigl(
        x_{\mathrm{cf}}^m,
        y^\mu
    \bigr)\, ,
\end{equation}
where
\begin{equation}
\label{eq:catalogue-conifold-real-fields}
    x_{\mathrm{cf}}^m
    =
    \bigl(
        \mathrm{Re}(z_{\mathrm{cf}}),
        \mathrm{Im}(z_{\mathrm{cf}})
    \bigr)\, ,
    \qquad
    m=1,2\, ,
\end{equation}
contains the two real conifold components, while
\begin{equation}
\label{eq:catalogue-light-real-fields}
    y^\mu
    =
    \bigl(
        \mathrm{Re}(z^\alpha),
        \mathrm{Im}(z^\alpha),
        c_0,
        s
    \bigr)\, ,
    \qquad
    \tau=c_0+\I s\, ,
\end{equation}
collects the bulk complex structure moduli and the axio-dilaton.
For fixed integral fluxes,
\eqref{eq:zcf_corrected} defines the field dependent profile
\begin{equation}
\label{eq:catalogue-zcf-linear-profile}
    \left\langle z_{\mathrm{cf}}\right\rangle_{\mathrm{lin}}
    =
    \left\langle z_{\mathrm{cf}}\right\rangle_{\mathrm{lin}}
    \bigl(
        y^\mu;
        \bm{f},\bm{h}
    \bigr)\, .
\end{equation}
Its real and imaginary parts define
$\langle x_{\mathrm{cf}}^m\rangle_{\mathrm{lin}}(y;\bm{f},\bm{h})$.
Substitution into the full scalar potential gives the analytically reduced potential
\begin{equation}
\label{eq:catalogue-Veff}
    V_{\mathrm{red}}^{\mathrm{lin}}(y)
    =
    V\left(
        \left\langle x_{\mathrm{cf}}^m\right\rangle_{\mathrm{lin}}(y),
        y
    \right)\, .
\end{equation}
The kinetic terms must be reduced at the same time. The reduced metric is the pullback of the full real field space metric along the profile
\eqref{eq:catalogue-zcf-linear-profile}; the explicit computation is given in App.~\ref{app:integrating-out-conifold}.

This field-dependent reduction is particularly well suited to automatic differentiation. In \texttt{jaxvacua}, \texttt{JAX} differentiates through the implemented profile and the full scalar potential, thereby including the first- and second-order chain-rule contributions generated by the dependence of
$\langle z_{\mathrm{cf}}\rangle_{\mathrm{lin}}$ on the bulk fields. The resulting reduced potential, metric, and Hessian can be just-in-time compiled and vectorised over catalogue entries.
This constitutes the
\emph{analytic route} for computing the light moduli spectrum which captures not only the value of the conifold modulus, but also its local response to variations of the bulk fields.
This is a viable route since $z_{\mathrm{cf}}^{*}\approx \langle z_{\mathrm{cf}}\rangle_{\mathrm{lin}}$ in our dataset as we have seen in Fig.~\ref{fig:catalogue-zcf-validation}.

A complementary way to perform this reduction works directly at the level of the full numerical vacuum. Ordering the real covariant Hessian according to the split
\eqref{eq:catalogue-field-space-split}, let
$\mathcal{H}_{mn}$ denote the real
$2\times2$ conifold block. If this block is invertible, eliminating the conifold fluctuations at quadratic order gives
\begin{equation}
\label{eq:catalogue-Schur}
    \mathcal{H}^{\mathrm{Schur}}_{\mu\nu}
    =
    \mathcal{H}_{\mu\nu}
    -
    \mathcal{H}_{\mu m}\,
    \mathcal{H}^{mn}\,
    \mathcal{H}_{n\nu}\, .
\end{equation}
The associated reduced moduli space metric includes the same linear response of the conifold modulus. While this is a well established concept in physics more generally, we provide the detailed derivation of the relevant formulas for our applications in
App.~\ref{app:integrating-out-conifold}.
We refer to this construction as the \emph{Schur route}.
It uses the Hessian and metric at the full numerical solution $z_{\mathrm{cf}}^{*}$,
without assuming an analytic conifold profile \eqref{eq:catalogue-zcf-linear-profile}. The generalised
eigenvalue problem gives the masses of the locally reduced theory.
These approximate the light masses of the full system when the
conifold modes decouple.

\begin{figure}[t]
    \centering
    \includegraphics[width=0.95\linewidth]{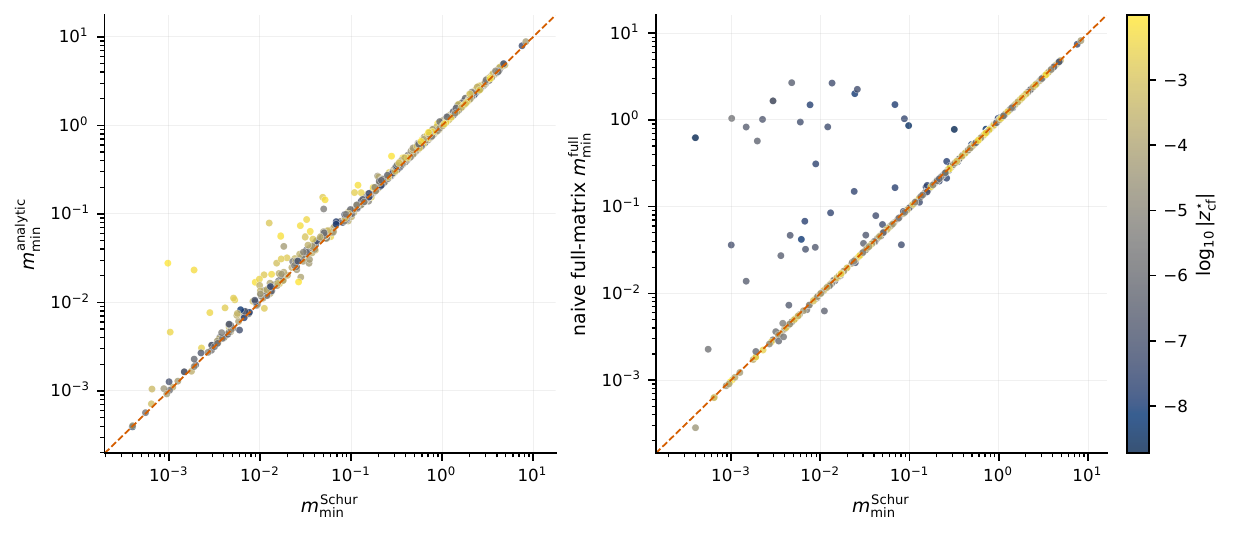}
	\caption{Lightest positive canonically normalised mass for the
    $1{,}027$ solutions passing the mass checks. Both panels show
    the Schur-complement result on the horizontal axis.
    The vertical axis gives the mass obtained by differentiating
    through the corrected analytic profile (\emph{left}) and by
    direct diagonalisation of the full system (\emph{right}).
    Dashed lines denote equality. The common colour scale gives
    $\log_{10}|z_{\mathrm{cf}}^\star|$.
    }\label{fig:conilcs-mass-comparison} 
\end{figure}

\begin{figure}[t]
    \centering
    \includegraphics[width=0.95\linewidth]{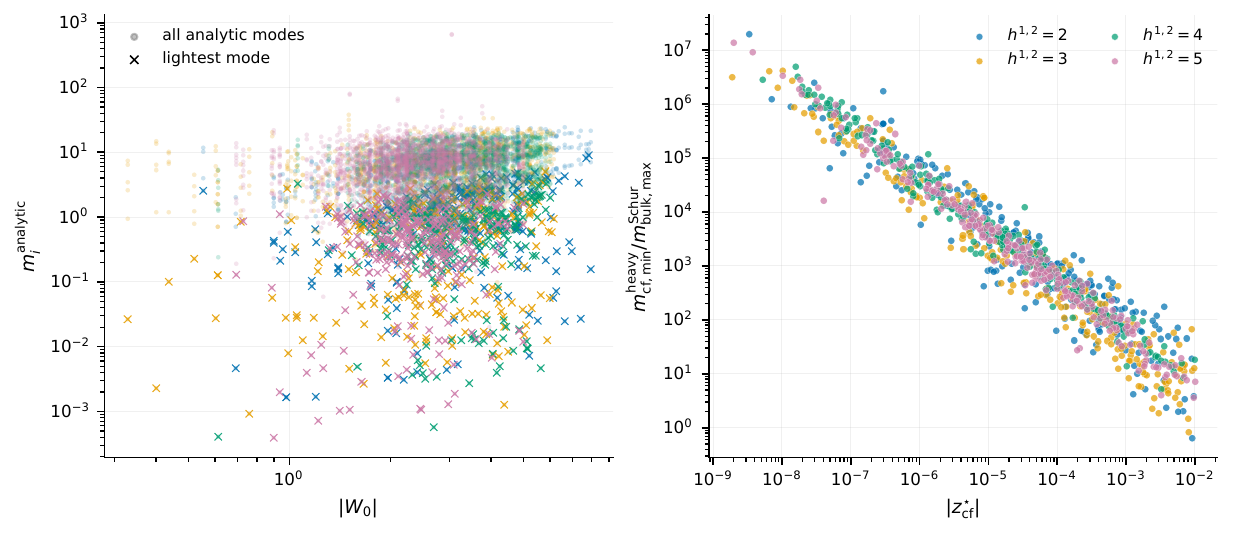}
	\caption{Reduced mass spectrum and separation of scales for
    the same $1{,}027$ solutions as in
    Fig.~\ref{fig:conilcs-mass-comparison}. Colours denote $h^{1,2}$.
    \emph{Left:} Positive canonically normalised masses obtained
    from the corrected analytic profile against $|W_0|$.
    Crosses mark the lightest mode of each solution.
    \emph{Right:} Ratio of the lighter conifold mass to the heaviest
    mass in the Schur-reduced theory, plotted against
    $|z_{\mathrm{cf}}^\star|$.}\label{fig:conilcs-conifold-bulk-hierarchy}
\end{figure}

The mass analysis starts from the same balanced parent sample as the profile
test.
For each route, $m_{\min}$ denotes the lightest positive canonically
normalised mass. 
Figure~\ref{fig:conilcs-mass-comparison} compares the lightest positive scalar mass obtained from the corrected analytic reduction with the Schur-complement result and with the corresponding mass selected from the complete Hessian.
The left panel shows that the corrected analytic and Schur reductions agree closely for most states. 
The relative difference
$|m_{\min}^{\mathrm{analytic}}/
m_{\min}^{\mathrm{Schur}}-1|$
has a median of $3.00\%$ and a $90$th percentile of $16.9\%$.
This comparison tests to what extent the linearised profile captures not only the value of $z_{\mathrm{cf}}$, but also its local field dependence.
The remaining differences show that an accurate estimate of the conifold modulus does not in itself guarantee an equally accurate light mass.
The right panel of Fig.~\ref{fig:conilcs-mass-comparison} shows that the lightest mass computed from the full Hessian likewise agrees with the Schur analysis for the majority of the sample.
The largest discrepancies occur mainly at small
$|z_{\mathrm{cf}}^\star|$, where the hierarchy in
Fig.~\ref{fig:conilcs-conifold-bulk-hierarchy} can make direct
diagonalisation sensitive to finite precision.

The left panel of Fig.~\ref{fig:conilcs-conifold-bulk-hierarchy} displays the complete positive spectrum obtained from the corrected analytic profile. The spread of masses at fixed $|W_0|$ shows that the superpotential alone does not determine the scalar spectrum; the crosses identify the lightest mode used in the comparison above.
To test whether the conifold modulus is parametrically heavier than the bulk fields, we use the ratio
$m_{\mathrm{cf},\min}^{\mathrm{heavy}}/
m_{\mathrm{bulk},\max}^{\mathrm{Schur}}$ shown in the right panel. Its median value is $1.59\times10^3$, with a $90$th percentile of $2.51\times10^5$. The hierarchy increases as $|z_{\mathrm{cf}}|$ decreases, although the visible scatter confirms that the conifold expectation value alone does not fix the mass separation. States with a hierarchy of order unity, which occur near the upper edge of the sampled coni-LCS regime, do not admit a parametrically controlled integrate-out on the basis of this diagnostic.

The two diagnostics address different questions.
Figure~\ref{fig:conilcs-mass-comparison} tests the sensitivity of
the lightest positive mass to the treatment of the conifold field.
The right panel of Fig.~\ref{fig:conilcs-conifold-bulk-hierarchy}
tests whether both conifold modes are heavy compared with all
other modes. Agreement of the two reduced masses does not
by itself establish this hierarchy.

\section{Monodromy staircases near conifold loci}
\label{sec:monodromy-staircases}

A conifold locus is a finite-distance component of the discriminant locus in complex structure moduli space. A three-cycle collapses there, and the period of the holomorphic three-form over a dual cycle develops a logarithm. The resulting Picard--Lefschetz monodromy is an exact integral symplectic transformation. When fluxes are present, this transformation gives the scalar potential a non-trivial sheet structure. Specifically, it renders the flux-induced scalar potential multi-valued on complex structure moduli space. Equivalently, the potential is single-valued only on the appropriate monodromy cover of moduli space. Different sheets of this cover can contain distinct local minima, and a sequence of minima on adjacent sheets is commonly referred to as a \emph{monodromy staircase}~\cite{Danielsson:2006xw,Johnson:2008kc,Ahlqvist:2010ki}.

This structure is crucial for two related reasons. First, it organises apparently separate flux sectors into arithmetic orbits. A vacuum on one sheet supplies a targeted proposal for neighbouring flux sectors, avoiding a blind resampling of the entire flux lattice. Secondly, it gives a controlled setting in which to study how local minima are connected on the covering space of moduli space. This information is relevant for example to quantify the topology of the string landscape as well as vacuum transitions.

The central conceptual distinction is the following. A simultaneous symplectic transformation of periods and flux components is a passive change of basis and describes the same physical vacuum. A monodromy staircase instead follows the analytic continuation of the periods while the physical flux background is held fixed. When all sheets are represented using one principal period branch, this continuation appears as an inverse monodromy action on the integral flux vectors. The resulting sectors are generally physically distinct unless an additional duality identifies the complete compactification data.

\subsection{Conifold monodromy and branches of the flux potential}
\label{sec:staircase-branches}

Let $T\in\mathrm{Sp}(2h^{2,1}+2,\mathbb{Z})$ denote a monodromy matrix acting on the period vector as
\begin{equation}
    \bm{\Pi}
    \longrightarrow
    T\bm{\Pi}\, .
\end{equation}
There are two conceptually different ways in which this transformation can enter.
First, one may perform a passive change of symplectic frame. In the conventions of \S\ref{sec:background},
the simultaneous transformation
\begin{equation}
\label{eq:passive_symplectic_transformation}
    \bm{\Pi}
    \longrightarrow
    T\bm{\Pi}\, ,
    \qquad
    \bm{f}
    \longrightarrow
    T\bm{f}\, ,
    \qquad
    \bm{h}
    \longrightarrow
    T\bm{h}
\end{equation}
leaves the superpotential \eqref{eq:WGVW}, the scalar potential \eqref{eq:scalarpotential}, and the flux tadpole \eqref{eq:D3tadpole} invariant. Equation~\eqref{eq:passive_symplectic_transformation} therefore describes the same physical flux background in a different integral symplectic basis.

The staircase construction instead keeps the flux background fixed while analytically continuing the periods around a non-contractible loop. If $\bm{\Pi}^{(0)}$ denotes the period vector on a chosen principal branch, then the periods on the $n$-th sheet are
\begin{equation}
\label{eq:period_branch_n}
    \bm{\Pi}^{(n)}
    =
    T^n\bm{\Pi}^{(0)}\, ,
    \qquad
    n\in\mathbb{Z}\, .
\end{equation}
For fixed flux vectors $(\bm{f}_0,\bm{h}_0)$, the superpotential on this sheet is
\begin{equation}
\label{eq:W_branch_n}
    W^{(n)} = \sqrt{\tfrac{2}{\pi}}(\bm{f}_0-\tau\bm{h}_0)^{\mathsf T}\cdot \Sigma \cdot T^n\bm{\Pi}^{(0)}\, .
\end{equation}
Using the fact that $T$ is symplectic $T^{\mathsf T}\cdot\Sigma\cdot T=\Sigma$,
one may equivalently express \eqref{eq:W_branch_n} using the principal period branch and the flux vectors
\begin{equation}
\label{eq:flux_orbit_general}
    \bm{f}_n
    =
    T^{-n}\bm{f}_0\, ,
    \qquad
    \bm{h}_n
    =
    T^{-n}\bm{h}_0\, ,
\end{equation}
as follows
\begin{equation}\label{eq:W_branch_n_rew}
    W^{(n)} = \sqrt{\tfrac{2}{\pi}} (\bm{f}_n-\tau\bm{h}_n)^{\mathsf T}\cdot \Sigma\cdot\bm{\Pi}^{(0)}\, .
\end{equation}
Equations~\eqref{eq:flux_orbit_general} and \eqref{eq:W_branch_n_rew} are the form that is most useful computationally. The multi-valued period problem is replaced by a sequence of ordinary vacuum problems on one chosen branch. The members of this sequence are generally different flux backgrounds and hence different physical vacua.
They are only identified if an additional duality or automorphism relates the complete compactification data. Periodic sequences arising from the combined action of monodromies and $\mathrm{SL}(2,\mathbb{Z})$ provide an example of such an identification~\cite{Danielsson:2006xw}
which we will also encounter in \S\ref{sec:staircase-catalogue-application} below.

We now specialise to the conifold degeneration introduced in \S\ref{sec:coniLCS}. Let $\tilde{q}_a^{\mathrm{cf}}$ denote the conifold charge vector, so that $z_{\mathrm{cf}}  = \tilde{q}_a^{\mathrm{cf}}\, z^a$ is the period of the holomorphic three-form over the vanishing cycle. In the period ordering \eqref{eq:PeriodVecGen} define the primitive Picard--Lefschetz operator $N_{\mathrm{cf}} = (T_{\mathrm{cf}}-\mathds{1})/n_{\mathrm{cf}}$ with $T_{\mathrm{cf}}$ defined in \eqref{eq:T_coni}. Since $N_{\mathrm{cf}}^2=0$, repeated monodromies are particularly simple:
\begin{equation}
\label{eq:Tcf_power}
    T_{\mathrm{cf}}^n
    =
    \mathds{1}
    +
    n\,n_{\mathrm{cf}}N_{\mathrm{cf}}\, .
\end{equation}
Writing the flux vectors as in \eqref{eq:fluxdef},
the fluxes of the $n$-th sheet are therefore
\begin{align}\label{eq:conifold_flux_orbit_components}
    P_{a,n}
    &=
    P_{a,0}
    -
    n\,n_{\mathrm{cf}}\,
    \tilde{q}_a^{\mathrm{cf}}\,\tilde{q}_b^{\mathrm{cf}}\,M_{0}^b\, ,
    &
    K_{a,n}
    &=
    K_{a,0}
    -
    n\,n_{\mathrm{cf}}\,
    \tilde{q}_a^{\mathrm{cf}}\,\tilde{q}_b^{\mathrm{cf}}\,H_{0}^b\, ,
\end{align}
with all other components unchanged.
As one can easily verify, every point on the algebraic flux orbit has the same D$3$-brane flux charge.
The tadpole condition therefore does not distinguish different sheets of the orbit.

It is important, however, not to infer an infinite family of physically inequivalent vacua from the existence of the algebraic orbit. The flux vectors in \eqref{eq:conifold_flux_orbit_components} are defined for every integer $n$, but the corresponding scalar potential need not admit an ISD solution on every sheet. For the one-parameter Calabi--Yau models analysed in \cite{Braun:2011av}, infinite ISD sequences accumulating at the conifold were excluded, together with analogous sequences at the LCS and decoupling limits considered there. Earlier work found periodic monodromy sequences on the mirror quintic that become finite after quotienting by the axionic $\mathrm{SL}(2,\mathbb{Z})$ identification~\cite{Danielsson:2006xw}, while infinite series of continuously connected minima were constructed only after embedding the mirror quintic locus into a larger two-parameter moduli space through a geometric transition~\cite{Chialva:2007sv}. The latter construction does not, by itself, establish an infinite family of inequivalent ISD vacua in a fixed compactification.
More generally, \cite{Bakker:2023xkt} proves that, applied to flux compactifications with a fixed tadpole bound, the self-dual vacuum locus has only finitely many connected components, and hence only finitely many vacua when the solutions are isolated.\footnote{In particular, infinite tails of pairwise distinct tadpole-bounded self-dual vacua escaping towards a boundary of moduli space are excluded, see also \cite{Grimm:2020cda,Grimm:2021vpn,Grimm:2023lrf} for the physical interpretation and asymptotic refinements of these finiteness results.}
Thus, an infinite monodromy orbit is an arithmetic statement about the flux lattice, whereas the existence, distinctness, and length of a staircase must be established by solving the vacuum equations and quotienting by the relevant duality identifications.

For a fixed seed vacuum on sheet $n=0$, the algebraic monodromy orbit supplies a candidate flux vector for every $n\in\mathbb{Z}$. We call a consecutive set of sheets a \emph{monodromy staircase} only if each sheet contains a local minimum satisfying either of the two conditions
\begin{equation}\label{eq:staircase_vacuum_conditions}
   \partial_I V^{(n)} \left( z_n^a,\tau_n \right) = 0  \; , \qquad D_IW^{(n)} \left( z_n^a,\tau_n \right) = 0\, .
\end{equation}
This definition distinguishes the monodromy orbit from the staircase of vacua. A sheet can fail to contain a minimum. A branch can also lead out of the coni-LCS regime, reach strong coupling, or encounter a degenerate Kähler metric. In such cases the staircase terminates within the effective description being used. Isolated gaps can occur as well: the absence of a minimum on one sheet does not logically exclude the reappearance of a minimum on a more distant sheet.

Two solutions on adjacent sheets are connected by a continuous path on the monodromy cover of moduli space. This establishes an adjacency relation between their scalar potentials, but it does not determine a vacuum-decay rate.
In the one-parameter examples of~\cite{Ahlqvist:2010ki}, the tunnelling trajectories passed close to the conifold, where warping was essential. A separate issue arises when the Kähler sector is allowed to respond: the energy stored in a flux-changing domain wall can destabilise the compactification volume~\cite{Johnson:2008vn,Aguirre:2009tp}. The implications of this instability for bubble nucleation in de~Sitter space have recently been revisited in a Hamiltonian treatment~\cite{Coudarchet:2026evb,Coudarchet:2026irf}. Here we establish the adjacency of flux-sector minima, but do not compute decay rates between them.

\subsection{A global benchmark: the mirror quintic staircase}
\label{sec:mirror quintic-staircase}

The mirror quintic provides a stringent global benchmark for the monodromy construction. Its exact periods and integral monodromies are known, and an explicit sequence of flux minima was studied in \cite{Danielsson:2006xw}. This example is not itself a coni-LCS vacuum of the type introduced in \S\ref{sec:background}: its minima wind around the LCS point and need not lie close to the conifold. We retain it here because it provides an independent end-to-end validation of the monodromy conventions with a genuinely multi-sheeted potential, visible branch structure, and nontrivial continuation of minima.

The one-parameter mirror quintic family is obtained by taking a crepant resolution of the Greene--Plesser quotient $X_\psi/G$, where $G\simeq(\mathbb{Z}/5\mathbb{Z})^3$ and
\begin{equation}
    X_\psi:
    \quad
    x_0^5+x_1^5+x_2^5+x_3^5+x_4^5
    -5\psi\,x_0x_1x_2x_3x_4
    =0
    \quad\subset\quad
    \mathbb{P}^4\, .
    \label{eq:mirror quintic-defining-family}
\end{equation}
Here $\psi$ parametrises the Dwork family with identification
$\psi\sim\mathrm{e}^{2\pi\I/5}\psi$ which motivates the invariant algebraic
coordinate \cite{Candelas:1990rm,Denef:2001xn}
\begin{equation}\label{eq:mirror quintic-benchmark-coordinate}
    u=\psi^{-5}\, ,
\end{equation}
for which the LCS and conifold points are located at $u=0$ and $u=1$,
respectively.\footnote{Here $u$ is the coordinate denoted $z$ in
\cite{Denef:2001xn,Danielsson:2006xw}; the LCS limit is
$\psi\to\infty$, whereas the conifold discriminant $\psi^5=1$ maps to
$u=1$.}
The relevant part of the orbit remains inside $|u|<0.4$ and
encircles the LCS point.  Thus the conifold at $u=1$ generates the sheet
monodromy, whereas the projected minima trace a path around a different
singular point.

Let us begin by suitably adapting the conventions of
\cite{Danielsson:2006xw} to those implemented in
\cite{Schachner:2026jaxvacua}, see also
\cite{Denef:2001xn,Chialva:2007sv}.
We derive the complete basis map in App.~\ref{app:mirror quintic-basis},
and simply note that in the conventions of \cite{Danielsson:2006xw} the relevant fluxes are given by\footnote{The main text of
\cite{Danielsson:2006xw} quotes the RR flux
$\bm{F}_{\mathrm D,0}=(2,9,7,-1)$, whereas the labels embedded in the original figures use $\bm{F}_{\mathrm D,0}=(2,9,-7,1)$. We use the latter
choice, which is the one encoded in the numerical source figures.}
\begin{equation}
\label{eq:mirror quintic-benchmark-original-fluxes}
    \bm{F}_{\mathrm D,0}
    =
    \bigl(2,9,-7,1\bigr)^{\mathsf T}\, ,
    \qquad
    \bm{H}_{\mathrm D,0}
    =
    \bigl(1,0,8,0\bigr)^{\mathsf T}\, .
\end{equation}
In the \jaxvacua{} frame, the source fluxes become
\begin{equation}
\label{eq:mirror quintic-benchmark-aligned-fluxes}
    \bm{f}_{\mathrm{cf},0}
    =
    (-79,2,-9,-1)^{\mathsf T}
    \, ,
    \qquad
    \bm{h}_{\mathrm{cf},0}
    =
    (8,1,0,0)^{\mathsf T}
    \, ,
    \qquad
    N_{\mathrm{flux}}(\bm{f}_{\mathrm{cf},0},\bm{h}_{\mathrm{cf},0})  = 73\, .
\end{equation}
On a fixed principal period branch, the $n$-th inverse-conifold sheet is
represented by the fluxes
\begin{equation}
\label{eq:mirror quintic-benchmark-flux-orbit}
    \overline{\bm{F}}_{\mathrm D,n}
    =
	\left [ \left(T_{\mathrm C}^{\mathrm D}\right)^{-n}\right ]^{\mathsf T}
    \bm{F}_{\mathrm D,0}
    =
    \bigl(2-n,9,-7,1\bigr)^{\mathsf T}\, ,
    \qquad
    \overline{\bm{H}}_{\mathrm D,n}=\bm{H}_{\mathrm D,0}\, ,
\end{equation}
which transforms into
\begin{equation}
\label{eq:mirror quintic-benchmark-flux-orbit-jaxvacua}
    \overline{\bm{f}}_{\mathrm{cf},n}
    =(-79,2-n,-9,-1)^{\mathsf T}
    \qquad
    \overline{\bm{h}}_{\mathrm{cf},n}
    =\bm{h}_{\mathrm{cf},0}
    \, ,
\end{equation}
as follows from \eqref{eq:conifold_flux_orbit_components} with
$n\mapsto -n$, since here we count inverse conifold windings.
The sheet label $n$ and the period-chart label must be kept distinct. The
barred vectors in
\eqref{eq:mirror quintic-benchmark-flux-orbit} and
\eqref{eq:mirror quintic-benchmark-flux-orbit-jaxvacua}
represent the inverse-conifold orbit on one reference period chart. The
numerical period evaluator is instead defined piecewise across the
positive-real LCS cut. If a solution is evaluated in the LCS chart labelled
by $m\in\mathbb{Z}$, the vectors in \eqref{eq:mirror quintic-benchmark-flux-orbit} must be transformed as
\begin{equation}
\label{eq:mirror quintic-benchmark-chart-fluxes-D}
    \bm{F}_{\mathrm D,n,m}
    =
    \left [\left(T_{\mathrm{LCS}}^{\mathrm D}\right)^m\right ]^{\mathsf T}
    \overline{\bm{F}}_{\mathrm D,n}
    \, ,
    \qquad
    \bm{H}_{\mathrm D,n,m}
    =
    \left [\left(T_{\mathrm{LCS}}^{\mathrm D}\right)^m\right ]^{\mathsf T}
    \overline{\bm{H}}_{\mathrm D,n}\, ,
\end{equation}
in terms of the LCS monodromy matrix $T_{\mathrm{LCS}}^{\mathrm D}$ defined in \eqref{eq:quintic-original-monodromies}.
Let $S_{\mathrm{cf}}$ denote the basis map derived in
App.~\ref{app:mirror quintic-basis}. In the frame defined in \S\ref{sec:background}, the corresponding period monodromy is
\begin{equation}
\label{eq:mirror quintic-benchmark-LCS-monodromy-conifold-frame}
    T_{\mathrm{LCS}}
    =
    S_{\mathrm{cf}}
    T_{\mathrm{LCS}}^{\mathrm D}
    S_{\mathrm{cf}}^{-1}
    =
    \begin{pmatrix}
        1&0&-5&0\\
        0&1&0&0\\
        0&1&1&0\\
        1&-5&-5&1
    \end{pmatrix}\, .
\end{equation}
Writing $\bm{\Pi}_{\mathrm{cf}}^{(0)}$ for the periods on the reference chart, the
corresponding chart representatives are therefore
\begin{equation}
\label{eq:mirror quintic-benchmark-chart-fluxes-jaxvacua}
\begin{aligned}
    \bm{\Pi}_{\mathrm{cf}}^{(m)}
    &=
    \left(T_{\mathrm{LCS}}\right)^{-m}
    \bm{\Pi}_{\mathrm{cf}}^{(0)}\, ,
    \\
    \bm{f}_{\mathrm{cf},n,m}
    &=
    \left(T_{\mathrm{LCS}}\right)^{-m}
    \overline{\bm{f}}_{\mathrm{cf},n}\, ,
    \qquad
    \bm{h}_{\mathrm{cf},n,m}
    =
    \left(T_{\mathrm{LCS}}\right)^{-m}
    \overline{\bm{h}}_{\mathrm{cf},n}\, .
\end{aligned}
\end{equation}
The factors involving $T_{\mathrm{LCS}}$ act as transition functions between
local period charts on a fixed conifold sheet.

\begin{table}[t!]
\begin{center}
\begin{tabular}{c c c c c c}
\toprule
$n$ & $m$ & $u_n$ & $\tau_n$ & $\widehat V_n/8$ & class\\
\midrule
$15$ & $2$
& $0.088690+0.030485\I$
& $-7.776965+4.152413\I$
& $1.2\times10^{-29}$ & SUSY\\
$16$ & $2$
& $0.083363+0.048263\I$
& $-7.787986+4.210817\I$
& $0.1239435$ & non-SUSY\\
\bottomrule
\vspace*{-1.cm}
\end{tabular}
\end{center}
\caption{Previously unresolved minima in the mirror quintic staircase.
The two stationary points recovered on inverse-conifold sheets $n=15$ and $n=16$ both lie in the second LCS period chart, $m=2$, and were not obtained in \cite{Danielsson:2006xw}. The solution on sheet $n=15$ is $F$-flat, whereas the solution on sheet $n=16$ is a stable non-supersymmetric minimum with non-vanishing $F$-terms. Together with the seventeen minima identified previously, they complete a consecutive nineteen-sheet staircase for $0\leq n\leq18$.}\label{tab:newsol1516} 
\end{table}

For a given chart representative we write the full scalar potential as
\begin{equation}
\label{eq:mirror quintic-benchmark-sheet-potential}
    V_n(u,\tau)
    =
    V\!\left(
        u,\tau;
        \bm{f}_{\mathrm{cf},n},
        \bm{h}_{\mathrm{cf},n}
    \right)\, .
\end{equation}
In this expression the chart index $m$ is implicit.
The two-dimensional potential shown below is obtained by eliminating the
axio-dilaton on its physical local branch,
\begin{equation}
\label{eq:mirror quintic-reduced-sheet-potential}
    \widehat V_n(u)
    =V_n\!\left(u,\widehat\tau_n(u)\right)\, ,
    \qquad
    \left.\partial_\tau V_n\right|_{\widehat\tau_n(u)}=0\, ,
    \qquad
    \mathrm{Im}\widehat\tau_n(u)>0\, .
\end{equation}
This reduction is used only for visualisation.  Every reported vacuum is
obtained by solving the full stationarity equations for
$(\mathrm{Re}(u),\mathrm{Im}(u),
\mathrm{Re}(\tau),\mathrm{Im}(\tau))$.
The first two roots are
\begin{equation}
\label{eq:mirror quintic-benchmark-reference-minima}
    u_0=-0.328843-0.156725\I\, ,
    \qquad
    u_1=-0.146582+0.143127\I\, ,
\end{equation}
in agreement with the source markers
$-0.31-0.17\I$ and $-0.15+0.15\I$ at the resolution of the original
$0.04$ grid in \cite{Danielsson:2006xw}.  Repeating this comparison for the complete source plot
reproduces all seventeen displayed extrema and their classification: twelve
are supersymmetric and five are stable non-supersymmetric minima.

\begin{figure}[t]
    \centering
    \includegraphics[width=0.99\linewidth]{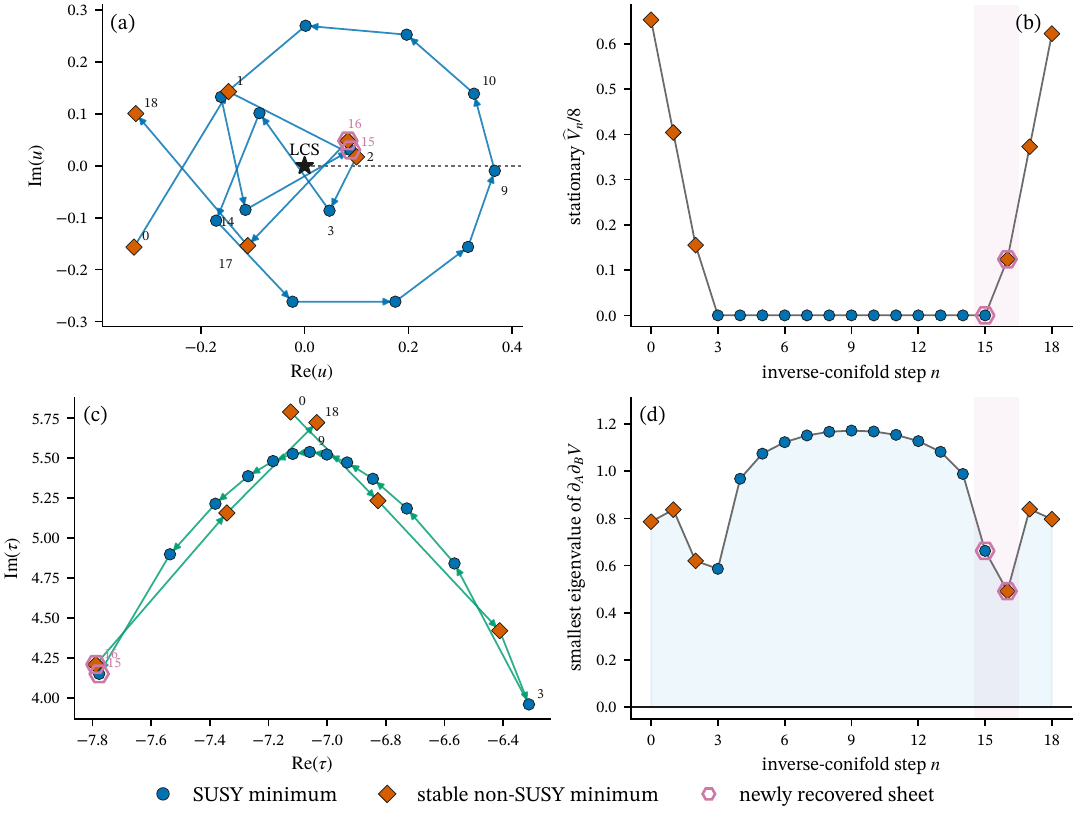}
    \caption{
        The completed mirror quintic staircase of \cite{Danielsson:2006xw}.
        Panel (a) shows the 
        projection to the algebraic $u$-plane, with arrows pointing toward
        increasing inverse-conifold step $n$.  The dashed ray is the LCS
        chart cut; the conifold at $u=1$ lies outside the displayed range.
        Panel (b) gives the value of the potential \eqref{eq:mirror quintic-reduced-sheet-potential}.  Panel (c) shows
        the simultaneously re-minimised axio-dilaton, demonstrating its
        back-reaction along the sequence.  Panel (d) gives the smallest
        eigenvalue of the full Hessian.  Circles and diamonds
        denote supersymmetric and stable non-supersymmetric minima,
        respectively.  
    }
    \label{fig:mirror quintic-staircase-diagnostics}
\end{figure}

While \cite{Danielsson:2006xw} reported no visible minimum in the sectors $n=15,16$,
we find that there exist roots in Tab.~\ref{tab:newsol1516} in another LCS chart with $m=2$ in \eqref{eq:mirror quintic-benchmark-chart-fluxes-jaxvacua}.
Both are strict local minima already on the nearest points of the historical
grid.  Their omission was therefore caused by incomplete chart coverage,
not by insufficient grid resolution.
Together with the source roots, these two solutions give a consecutive
nineteen-vertex staircase on sheets $0\leq n\leq18$, containing thirteen
supersymmetric and six stable non-supersymmetric minima. Figure
\ref{fig:mirror quintic-staircase-diagnostics} shows the orbit in both the
$u$- and $\tau$-planes, the stationary potential, and the smallest eigenvalue
of the full Hessian.

\begin{figure}[t!]
    \centering
    \includegraphics[width=0.99\linewidth]{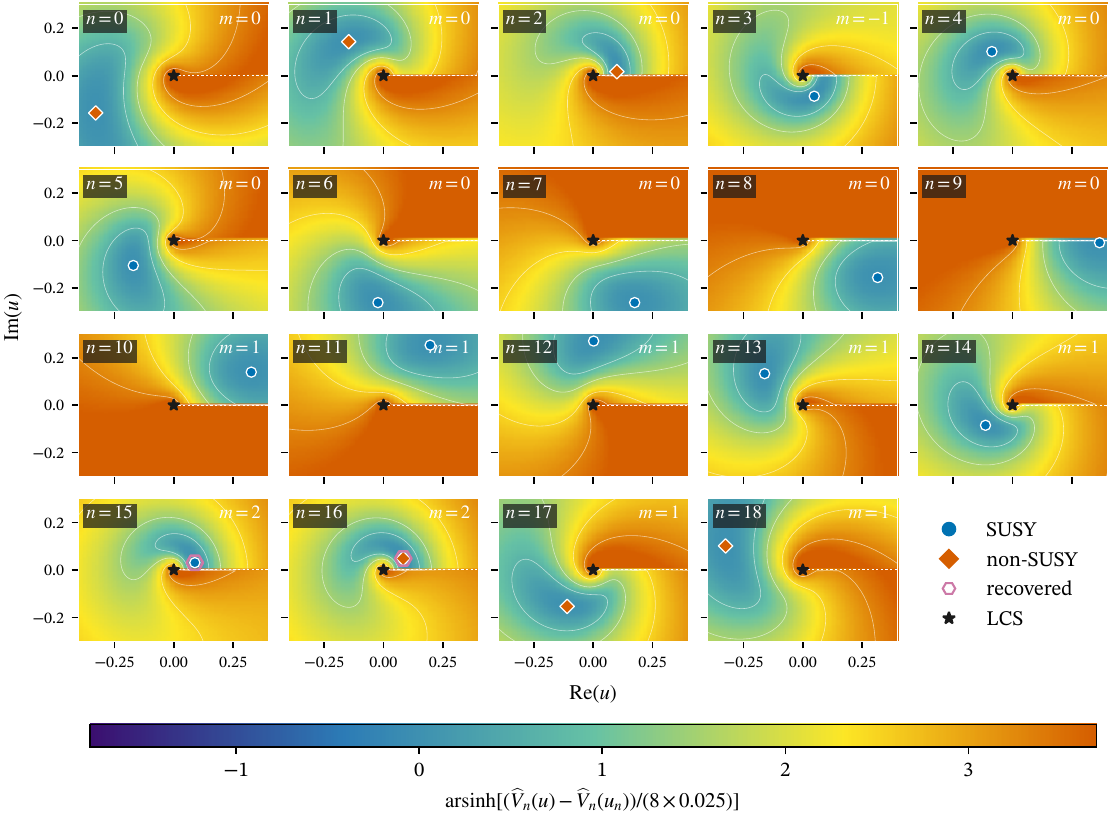}
    \caption{
        Reduced mirror quintic potential on every certified sheet.  Each
        panel is evaluated with the exact integer flux representative for
        the indicated conifold sheet $n$ and LCS chart $m$.  The black star
        marks the LCS point, and the dashed ray marks the period-chart cut.
        The coloured marker is the independently refined minimum. Contours use common
        levels across all panels.
    }
    \label{fig:mirror quintic-adjacent-sheets}
\end{figure}

The sheet structure is visible directly in the potentials.  Figure
\ref{fig:mirror quintic-adjacent-sheets} evaluates
\eqref{eq:mirror quintic-reduced-sheet-potential} afresh on each of the
nineteen certified chart representatives.
The same normalisation and colour scale are used in every panel.  Hence the
atlas is a visualisation of the computed flux potential.

The mirror quintic example therefore serves as a benchmark rather than as evidence for an infinite staircase. The original study identified a finite sequence of minima in the one-parameter model and did not find a vacuum on every investigated flux sector. Subsequent work analysed the classical field dynamics and tunnelling between monodromy-connected vacua~\cite{Johnson:2008kc,Ahlqvist:2010ki}.\footnote{Successive tunnelling transitions between flux vacua have been proposed as a mechanism for chain inflation~\cite{Chialva:2008zw}. This is distinct from spiral inflation, where the fields roll along a turning trajectory near a monodromy locus~\cite{Yang:2012bs}.}
Infinite sequences were constructed in a different setting by embedding the one-dimensional mirror quintic complex structure moduli space into the two-parameter moduli space of a related Calabi--Yau and using a geometric transition~\cite{Chialva:2007sv}. This construction should be distinguished from an infinite sequence confined to the original one-parameter compactification.

\subsection{Monodromy-connected vacua in the coni-LCS models}
\label{sec:staircase-catalogue-application}

The mirror quintic example illustrates how staircases of vacua arise in flux compactifications.
Starting from one minimum, a conifold monodromy moves to a neighbouring sheet of the potential in which a new minimum can exist.
The coni-LCS models exhibit the same structure, but now the additional bulk complex structure moduli will generically backreact under a given transformation \eqref{eq:flux_orbit_general}.
The catalogue of \S\ref{sec:coniLCS-catalogue} contains independently sampled vacua. It therefore provides suitable starting points $(\bm{f}_0,\bm{h}_0)$
to apply the conifold monodromy transformations resulting in algebraic orbit
\begin{equation}
\label{eq:conilcs-staircase-affine-orbit}
    \bm{f}_n
    =
    T_{\mathrm{cf}}^{-n}\bm{f}_0\, ,
    \qquad
    \bm{h}_n
    =
    T_{\mathrm{cf}}^{-n}\bm{h}_0\, ,
    \qquad
    \Gamma_n
    \equiv
    \bigl(
        \bm{f}_n,
        \bm{h}_n
    \bigr)
    =
    \Gamma_0+n\,\Delta\Gamma\, ,
    \qquad
    n\in\mathbb Z\, ,
\end{equation}
where $\Delta\Gamma$ can be obtained from \eqref{eq:conifold_flux_orbit_components}.
That is, for a single seed vacuum, every neighbouring flux is fixed in advance by \eqref{eq:conilcs-staircase-affine-orbit}.
This expression supplies only a sequence of candidate flux choices. A neighbouring vacuum exists only if the complete stationary equations admit a physical solution for the transformed fluxes $(\bm{f}_n, \bm{h}_n)$. We therefore re-solve all complex structure moduli and the axio-dilaton on every integer sheet.

In practice, it is convenient to interpolate between two neighbouring integral flux vectors. Introducing a real parameter $s$ solely for this purpose, we define
\begin{equation}
\label{eq:conilcs-critical-set}
    \mathcal C
    =
    \left\{
        (s,\varphi)
        \ \middle|\
        \partial_A
        V\bigl(
            \Gamma_0+s\Delta\Gamma,
            \varphi
        \bigr)
        =
        0
    \right\}\, ,
\end{equation}
where
$\varphi^A=(\mathrm{Re}(z^a),\mathrm{Im}(z^a),
\mathrm{Re}(\tau),\mathrm{Im}(\tau))$ denotes the real field components.
The interpolating points with non-integer $s$ are not quantised flux backgrounds.
Instead they merely provide a homotopy that allows the critical point to be followed from one physical sheet to the next. Whenever the real Hessian
$H_{AB}=\partial_A\partial_BV$ is invertible, the tangent to the branch is
\begin{equation}
\label{eq:conilcs-critical-branch-tangent}
    \frac{\mathrm{d}\varphi^A}{\mathrm{d}s}
    =
    -
    \bigl(
        H^{-1}
    \bigr)^{AB}
    \partial_s\partial_BV\, .
\end{equation}
At each step, we re-solve the complete vacuum equations,
using the preceding minimum as an initial guess and,
where necessary, interpolating between neighbouring flux
choices. We thus establish the existence of minima on
consecutive monodromy sheets, without requiring that every
pair of neighbouring minima belong to the same continuously
tracked component of $\mathcal C$.\footnote{When complex-structure moduli and quantised fluxes are treated on equal footing, the Type IIB flux landscape acquires a non-trivial geometric structure in the combined ``moduli-flux space''. This viewpoint, explored in forthcoming work \cite{Hebecker:2026FtermGeom}, allows flux vacua to be studied as distinguished loci in a single enlarged space rather than only after fixing either the geometry or the flux data.}

In this way, we identify $89$ chains containing $1{,}451$ certified minima across several orientifolds. The results separate into three complementary classes:
\begin{enumerate}
\item  \emph{Finite arithmetic cycles} arise for the special flux choices satisfying \eqref{eq:conilcs-arithmetic-support}. Their dominant motion is a rational translation of the axions
$\theta^I=(\operatorname{Re}\tau,\operatorname{Re}z^a)$, and the orbit closes after finitely many conifold steps. More precisely, conifold monodromy generates the sequence, while the combined action of LCS monodromies and $\mathrm{SL}(2,\mathbb{Z})$ transformations eventually returns the fields and fluxes to the original representative. We identify $64$ such cycles comprising $560$ $F$-flat vacua. 
Figure~\ref{fig:conilcs-arithmetic-cycle-atlas} shows six
representative cycles comprising $57$ sites.
\item \emph{Single-phase non-arithmetic chains} are obtained without imposing the flux choice \eqref{eq:conilcs-arithmetic-support}. In contrast to the arithmetic cycles, the saxions and the dilaton respond appreciably to each conifold monodromy step, and the chains do not close into a periodic loop. All vacua in these components remain within a single LCS phase. They provide a multi-parameter analogue of the mirror quintic staircase: conifold monodromy relates neighbouring flux sectors, while the complete field configuration re-stabilises non-trivially on each sheet. We identify $10$ such chains containing $458$ certified minima, with the longest chain comprising $104$ vacua; an example is shown in Fig.~\ref{fig:atlasA}.
\item \emph{Phase-spanning non-arithmetic chains} exhibit the same multi-field backreaction, but the continued branch leaves its original K\"ahler cone chamber and enters an adjacent mirror phase across a flop wall. The periods and flux components are then transported using a verified integral symplectic transition map between the LCS descriptions associated with the two neighbouring triangulations. These adjacent phases are already represented among the catalogue models of \S\ref{sec:coniLCS-catalogue}. We identify $15$ phase-spanning chains containing $433$ distinct $F$-flat minima, with up to $41$ sites; the longest chain is presented in Fig.~\ref{fig:conilcs-41-site-atlas}.
\end{enumerate}
Together, these ensembles distinguish finite monodromy orbits that close only after the relevant duality and axionic identifications from genuinely backreacting open branches, and show that the latter can persist across adjacent mirror phases.
We begin with the finite arithmetic cycles, for which the closure mechanism can be understood analytically and therefore provides a useful control on the more general backreacting chains discussed afterwards.

\subsubsection*{Finite arithmetic cycles}

The arithmetic structure of these cycles can be understood
analytically at polynomial order in the LCS expansion.\footnote{
Related families of solutions were recently studied in
\cite{Compagnin:2026pwm} in the construction of fully stabilised
candidate de Sitter vacua. These rely, however, on the coni-PFVs
reviewed in \S\ref{sec:coniPFV}, with the conditions in
\eqref{eq:PFV_flat_direction} partially modified to accommodate
rational shifts $c^{\alpha}$ of the PFV locus,
$z^{\alpha}=p^{\alpha}\tau+c^{\alpha}$.}
Specifically, the relevant flux vectors obey\footnote{Flux choices of this type were referred to as the IIB1 flux conditions in~\cite{Marchesano:2021gyv}.}
\begin{equation}
\label{eq:conilcs-arithmetic-support}
    M^0=0\, ,
    \qquad
    H^I=0\, .
\end{equation}
On the branch $\operatorname{Im}(W_{\mathrm{poly}})=0$, the real
parts of the polynomial $F$-term equations then determine the
axions through the rational linear system\footnote{Interestingly, rational vacuum expectation values for the axions $\operatorname{Re}(z^a)$ and $\operatorname{Re}(\tau)$
were already observed numerically in \cite{Chauhan:2025rdj}
for a subset of LCS flux vacua with
$\operatorname{Im}(W_0)\simeq 0$, see also \cite{Coudarchet:2022fcl}.}
\begin{equation}
\label{eq:conilcs-arithmetic-linear-system}
    A\,\theta
    =
    b\, ,
    \qquad
    b = \begin{pmatrix}
        -K_{0} \\
       -P_{a}+\widetilde{a}_{ab}M^{b}
    \end{pmatrix}
    \, ,
    \qquad
    A
    =
    \begin{pmatrix}
        0 & K_b\\
        -K_a & \widetilde\kappa_{abc}M^c
    \end{pmatrix}\, ,
\end{equation}
in terms of $\theta^{I} =( \mathrm{Re}(\tau), \mathrm{Re}(z^a))$.\footnote{For the cycles considered below, the matrix $A$ has full rank. }
As we explain in more detail below, a conifold monodromy step shifts the integral flux data and consequently translates the axionic solution by a fixed rational vector. After finitely many steps, this displacement can become an integral shift of the complex structure axions. The corresponding LCS monodromies and $\mathrm{SL}(2,\mathbb Z)$ transformation then return the fields and fluxes to the same canonical representative.

Let us highlight that these arithmetic cycles are the multi-parameter analogue of the periodic series described in \S4.2 of \cite{Danielsson:2006xw}. In the one-parameter example considered there, conifold monodromy shifts one RR flux component and induces a rational translation of
$\mathrm{Re}(\tau)$, while leaving $\mathrm{Im}(\tau)$ unchanged. Because
$\mathrm{Re}(\tau)$ is periodic under the generator
$\tau\mapsto\tau+1$ of $\mathrm{SL}(2,\mathbb Z)$, the sequence closes after finitely many steps when the accumulated rational translation becomes integral.

\begin{table}[t!]
\begin{center}
\begin{tabular}{crrrrrrrr}
\toprule
$p$ & $2$ & $3$ & $5$ & $7$ & $9$ & $11$ & $18$ & $21$\\
\midrule
\#chains & $2$ & $2$ & $2$ & $40$ & $8$ & $1$ & $4$ & $5$\\
&&&&&&&&\\[-1.2em]
vacua  & $4$ & $6$ & $10$ & $280$ & $72$ & $11$ & $72$ & $105$\\
\bottomrule
\end{tabular}
\end{center}
\vspace*{-0.5cm}
\caption{Summary of arithmetic chains found overall.}\label{tab:arithmetic_sols} 
\end{table}

For the flux choices considered here, conifold monodromy leaves the
matrix $A$ in \eqref{eq:conilcs-arithmetic-linear-system} unchanged.
Denoting by $b_n$ the vector $b$ evaluated on the fluxes of
the $n$-th sheet, and by $\theta_n$ the corresponding axionic
solution, we have $A\,\theta_n=b_n$, with $n=0$ labelling
the seed vacuum.
Since $P_a$ enters $b$ with a minus sign,
Eq.~\eqref{eq:conifold_flux_orbit_components} implies
\begin{equation}
    b_n-b_0=n\mu\,e_{\mathrm{cf}}\, ,
    \qquad
    \mu\equiv n_{\mathrm{cf}}\tilde q_b^{\mathrm{cf}}M^b\, ,
    \qquad
    e_{\mathrm{cf}}\equiv
    \begin{pmatrix}
        0\\
        \tilde q_a^{\mathrm{cf}}
    \end{pmatrix}\, .
\end{equation}
At polynomial order, the resulting displacement of the axions is
therefore
\begin{equation}
\label{eq:conilcs-arithmetic-translation}
    \theta_n-\theta_0=n\,\delta\theta\, ,
    \qquad
    \delta\theta\equiv\theta_1-\theta_0
    =\mu A^{-1}e_{\mathrm{cf}}\, .
\end{equation}
Since $A$ is integral and non-singular, the elementary
displacement $\delta\theta$ is rational. The period of the
polynomial axion orbit is thus the smallest positive integer
$p$ satisfying
\begin{equation}
    p\,\delta\theta\in\mathbb Z^{h^{1,2}+1}\, .
\end{equation}
The accumulated integral shifts of the complex structure axions
and $\operatorname{Re}(\tau)$ can be removed by LCS monodromies
and an $\mathrm{SL}(2,\mathbb Z)$ transformation, respectively.
To establish closure of the complete orbit, we additionally
verify that the corresponding transformations return both the
fields and the integral fluxes to their original
representative.\footnote{A related but distinct winding mechanism
was studied in~\cite{Hebecker:2017lxm,Hebecker:2018fln}, where
three-form flux leaves a continuous flat direction that winds
through a multi-axion field space. The cycles found here instead
consist of discrete minima on successive conifold sheets.}

\begin{figure}[t!]
\centering
\includegraphics[width=0.99\linewidth]{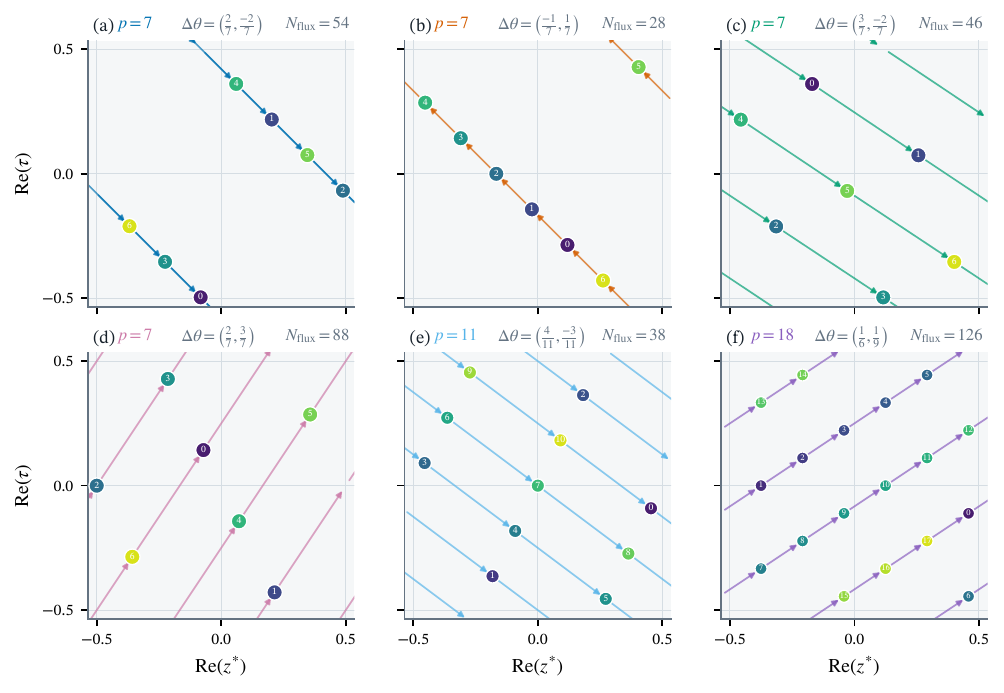}
\caption{Visualisation of the arithmetic cycles in the axion field space.
The six panels show representative chains with periods
$p=7,11,18$. Each panel displays $( \mathrm{Re}(z^{*}), \mathrm{Re}(\tau) )$
where $z^{*}$ is the modulus whose bulk axion has the largest displacement in the corresponding orbit.
Each node marks a minimum on the corresponding sheet.
}
\label{fig:conilcs-arithmetic-cycle-atlas}
\end{figure}

Combining the continuation procedure described at the beginning of this section with the restricted flux choice \eqref{eq:conilcs-arithmetic-support}, we obtain $64$ distinct finite arithmetic cycles comprising $560$ canonical $F$-flat vacua across ten conifold limits. The complete inventory is summarised in Tab.~\ref{tab:arithmetic_sols}.\footnote{For all $64$ cycles,
the period $p$ predicted by the polynomial axion system agrees
with the period obtained by solving the $F$-term equations
including the conifold logarithm and the regular worldsheet
instanton corrections. The individual axionic displacements,
however, need not coincide with their polynomial approximation
\eqref{eq:conilcs-arithmetic-translation}.}
The complete set of solutions and the corresponding numerical data are provided in the accompanying public notebook \cite{jaxvacuagit}.

Figure~\ref{fig:conilcs-arithmetic-cycle-atlas} shows the projection of all vacua in these six cycles onto the two-dimensional axion plane spanned by $\operatorname{Re}(\tau)$ and the bulk axion with the largest wrapped displacement in the corresponding orbit.
At polynomial order both quantities advance by rational increments under successive conifold steps.
Since a conifold step can shift one or more bulk axions, closure of the complete orbit generally requires LCS monodromies to return the complex structure axions to their fundamental domains, together with an $\mathrm{SL}(2,\mathbb Z)$ transformation that removes the accumulated integral shift of $\operatorname{Re}(\tau)$. The resulting polygons are therefore finite orbits on the combined axion torus. Their predominantly axionic motion distinguishes them from the backreacting chains considered next, in which the saxions, and the dilaton vary appreciably along the continued branch.

\subsubsection*{Backreacting and phase-spanning staircases}

The finite arithmetic cycles provide an important control, but their nearly rigid axionic motion is not representative of every monodromy component. Once the restricted flux choice \eqref{eq:conilcs-arithmetic-support} is relaxed, one application of the conifold monodromy generator, corresponding to $n\to n+1$ along the integral flux orbit, can induce a substantial readjustment of the moduli. We refer to the resulting components as \emph{backreacting staircases}. Some remain within a single large-volume phase of the mirror, whereas others leave the K\"ahler chamber containing the seed vacuum and continue into an adjacent phase.

\begin{table}[t]
 \centering
 \setlength{\tabcolsep}{10pt}
 \begin{tabular}{ccccc}
  \toprule
 $h^{1,2}$ & sheets $n$ & sites & $N_{\rm flux}/Q_{O}$ & $m^2_{\rm min}$ \\
  \midrule
$4$ & $-69,\ldots,34$ & $104$ & $108/120$ & $5.20\times10^{-1}$ \\
$5$ & $-22,\ldots,41$ & $64$  & $195/208$ & $4.41\times10^{-2}$ \\
$5$ & $-30,\ldots,30$ & $61$  & $182/208$ & $6.73\times10^{-1}$ \\
$5$ & $-60,\ldots,0$  & $61$  & $199/208$ &  $2.76\times10^{-1}$ \\
$5$ & $-9,\ldots,41$  & $51$  & $106/208$ &  $6.15\times10^{-1}$ \\
$5$ & $-22,\ldots,9$  & $32$  & $179/220$ & $2.12\times10^{-2}$ \\
$5$ & $-10,\ldots,15$ & $26$  & $182/208$ & $1.49\times10^{-3}$ \\
$5$ & $-21,\ldots,0$  & $22$  & $196/208$ &  $2.49\times10^{-5}$ \\
$4$ & $-13,\ldots,5$  & $19$  & $90/120$  &  $5.52\times10^{-1}$ \\
$5$ & $-15,\ldots,2$  & $18$  & $148/208$ &  $3.34\times10^{-1}$ \\
  \bottomrule
 \end{tabular}
 \caption{Summary of single-phase non-arithmetic chains obtained in the search.
 }
 \label{tab:conilcs-lcs-winding-inventory}
\end{table}

\begin{figure}[t!]
    \centering
    \includegraphics[width=0.99\linewidth]{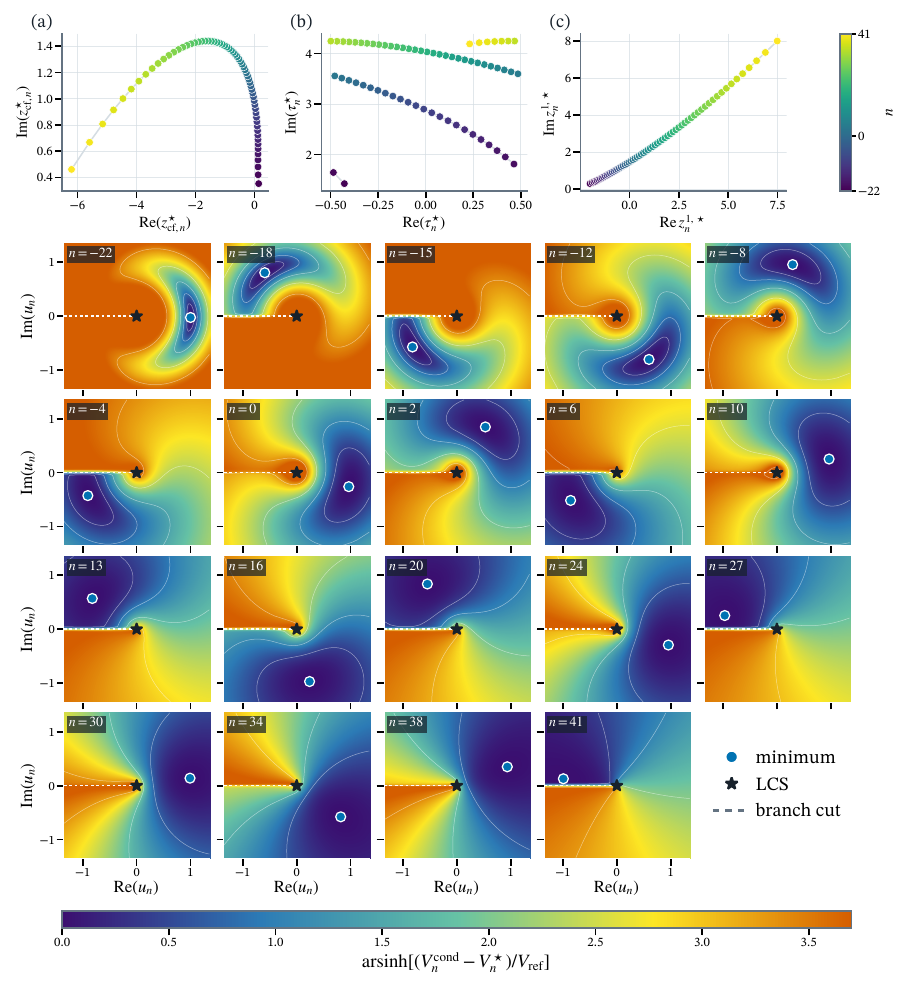}
    \caption{Representative single-phase non-arithmetic staircase.
The figure shows the $64$ certified minima on the sheets
$n=-22,\ldots,41$. Each site is obtained by re-solving the complete vacuum equations after the corresponding conifold-monodromy step, while all solutions remain within the same LCS phase.
The upper panels trace the full chain. The lower panels show
conditional potentials on selected sheets, with the colour
range adjusted separately on each sheet.
}\label{fig:atlasB}
\end{figure}

Table~\ref{tab:conilcs-lcs-winding-inventory} summarises the
ten non-arithmetic chains, comprising $458$ minima.
We display the $64$-site chain in Fig.~\ref{fig:atlasB}; three further examples containing $104$, $61$, and $61$ minima are presented in App.~\ref{app:mono}, see Figs.~\ref{fig:atlasA}, \ref{fig:atlasC}, and \ref{fig:atlasD}.
In these chains, successive conifold monodromy steps induce substantial motion in at least one bulk LCS coordinate, including its saxionic component, and the continued roots repeatedly cross the corresponding logarithmic branch cut. Nevertheless, the solutions remain within a single K\"ahler-cone chamber and are related by changes of period chart rather than by transitions to a different mirror phase. They are therefore the closest multi-parameter analogues of the mirror quintic staircase of \S\ref{sec:mirror quintic-staircase}: neighbouring sheets contain distinct, fully re-stabilised minima rather than translated representatives of an approximately rigid axionic orbit.

To display this motion while retaining adequate radial resolution around each minimum, we use the exponentiated LCS coordinate
$q^a=\exp(2\pi\I z^a)$ and define, separately on each sheet,
\begin{equation}
    u_{a,n}
    =
    \frac{q^a}{|q^a_{\star,n}|}\, ,
    \qquad
    q^a_{\star,n}
    =
    \exp\!\left(
        2\pi\I z^{a,\star}_n
    \right)\, .
\end{equation}
The LCS limit $\operatorname{Im}z^a\to\infty$ corresponds to $q^a\to0$ and hence to the puncture $u_{a,n}=0$. Circling this puncture implements the LCS monodromy $z^a\mapsto z^a+1$, while the ray emanating from the origin specifies the branch cut of the logarithm used to recover $z^a$ from $q^a$. Since the sheet-dependent normalisation $|q^a_{\star,n}|$ is real and positive, it preserves the puncture, the angular coordinate, and the direction of the branch cut, while adapting the radial scale to the location of the minimum on each sheet. This allows the local potential profiles to be compared even when $|q^a_{\star,n}|$ varies by many orders of magnitude.

The single-phase chains discussed above can be followed within one LCS chart. For the phase-spanning chains, by contrast, the continued minimum reaches the boundary of that chart and must be described using an adjacent large-volume phase. The mirror hypersurface is then represented in two toric ambient spaces obtained from different fine, regular, star triangulations of the same reflexive polytope. For the phase pairs considered here, the corresponding Calabi--Yau hypersurfaces are birational, and their K\"ahler cones share a codimension-one wall across which an effective rational curve, namely the conifold curve $\tilde{q}_{a}^{\mathrm{cf}}$, is flopped. Each triangulation supplies its own Mori cone, intersection data, and worldsheet-instanton expansion, while the two large-volume descriptions are related by analytic continuation in the extended complexified K\"ahler moduli space~\cite{Witten:1993yc,Aspinwall:1993nu,Morrison:1994fr,Greene:1996cy}.

This phase transition must be distinguished from the active conifold monodromy. A conifold step changes the integral flux sector and moves to a neighbouring sheet of the scalar potential. The flop instead changes the large-volume chart used to evaluate the same continuously tracked branch after it leaves the original K\"ahler-cone chamber. In this respect, the phase transition is analogous to the changes of LCS period chart required in the mirror quintic staircase, but here the two charts also have a direct geometric interpretation as adjacent birational phases.

To compare the two descriptions, we express their coordinates and geometric data in a common integral basis.
The curve class that is effective in the source phase becomes anti-effective after the flop, so its positively oriented generator in the target phase has the opposite sign. Fixing the source orientation, we define the common holomorphic coordinate
\begin{equation}\label{eq:conilcs-local-versus-common-w}
    w \equiv
    \tilde q^{\mathrm{cf}}_a z^a\, .
\end{equation}
Writing $w=b+\I t$, the source chamber has $t>0$, whereas the target chamber has $t<0$.
The classical wall separating the two large-volume chambers is thus
$\operatorname{Im}(w)=0$.
In the transverse $w$-plane the conifold lies at $w=0$ modulo
integral $B$-field shifts. A branch crossing $\operatorname{Im}(w)=0$
at $\operatorname{Re}(w)\notin\mathbb Z$ therefore avoids this
singularity~\cite{Aspinwall:1993nu,Morrison:1994fr}.

The logarithmic branch cuts must likewise be distinguished from the flop wall. The singular term in the phase-local coni-LCS prepotential is
$\ln(-2\pi\I z_{\mathrm{cf}})$. On the principal branch, its cuts are represented in the common $w$-plane by
\begin{equation}
\label{eq:conilcs-w-logarithmic-cuts}
    \begin{split}
        \mathcal C_{\mathrm{s}}:
        &\quad
        \mathrm{Re}(w)
        =
        0\, ,
        \qquad
        \mathrm{Im}(w)
        <
        0\, ,
        \\
        \mathcal C_{\mathrm{t}}:
        &\quad
        \mathrm{Re}(w)
        =
        0\, ,
        \qquad
        \mathrm{Im}(w)
        >
        0\, .
    \end{split}
\end{equation}
These vertical rays specify the branches of the logarithm in each phase, whereas the flop wall
$\operatorname{Im}(w)=0$ is the real axis.

\begin{table}[t!]
\centering
 \setlength{\tabcolsep}{10pt}
 \begin{tabular}{ccccc}
    \toprule
    $h^{1,2}$
    &
    sheets $n$
    &
    sites
    &
    $N_{\mathrm{flux}}/Q_O$
    &
    $m_{\mathrm{min}}^2$
    \\
    \midrule
    4 & $-31,\ldots,9$  & 41 & $109/120$ & $4.78\times10^{-1}$ \\
    5 & $-29,\ldots,8$  & 38 & $197/208$ & $6.60\times10^{-3}$ \\
    5 & $-23,\ldots,13$ & 37 & $195/208$ & $2.56\times10^{-2}$ \\
    5 & $-25,\ldots,10$ & 36 & $196/208$ & $1.18\times10^{-2}$ \\
    5 & $-26,\ldots,7$  & 34 & $196/208$ & $2.05\times10^{-2}$ \\
    5 & $-24,\ldots,6$  & 31 & $196/208$ & $1.68\times10^{-2}$ \\
    5 & $-21,\ldots,8$  & 30 & $194/208$ & $1.70\times10^{-2}$ \\
    3 & $-15,\ldots,14$ & 30 & $81/104$  & $3.17\times10^{-2}$ \\
    4 & $-2,\ldots,24$  & 27 & $86/120$  & $1.14$ \\
    5 & $-21,\ldots,5$  & 27 & $195/208$ & $1.74\times10^{-2}$ \\
    4 & $-9,\ldots,16$  & 26 & $99/120$  & $5.31$ \\
    5 & $-11,\ldots,11$ & 23 & $127/208$ & $3.32$ \\
    5 & $-12,\ldots,6$  & 19 & $162/208$ & $3.34\times10^{-1}$ \\
    3 & $-4,\ldots,13$  & 18 & $132/132$ & $1.71$ \\
    3 & $-13,\ldots,2$  & 16 & $73/104$  & $1.45\times10^{-2}$ \\
    \bottomrule
\end{tabular}
    \caption{Phase-spanning $F$-flat staircases. The last column gives the smallest canonically normalised mass-squared eigenvalue along the complete chain. Every listed vertex passes the phase-map, physical-domain, truncation, residual, and minimum tests.}
    \label{tab:conilcs-long-cross-phase-inventory}
\end{table}

After imposing the common certification criteria, we retain
$15$ phase-spanning chains containing
$433$ distinct $F$-flat minima in four orientifolds with
$h^{1,2}=3,4,5$. Every chain contains more than ten consecutive integer sheets, and the longest contains $41$.
The complete inventory is given in
Table~\ref{tab:conilcs-long-cross-phase-inventory}.

Each vertex is solved independently at truncation degrees
$D=6,8,10$. A degree-$D$ solution is first evaluated without changing the root at degree $D+2$ and is then warm-started and re-solved at fixed integral flux. The retained root must lie strictly inside the relevant phase cone, have a positive K\"ahler metric, obey the tadpole bound, and be a local minimum of the no-scale complex-structure--axio-dilaton potential. After the joint axion, modular, and flux canonicalisation, all
$433$ representatives remain distinct.

The longest phase-spanning chain occurs on a threefold $X$ with
$(h^{1,1},h^{1,2})=(114,4)$.
It covers $-31\leq n\leq9$ with solutions across two phases and has the conserved tadpole
$N_{\mathrm{flux}}=109<120$.\footnote{Since monodromy transformations leave $N_{\mathrm{flux}}$ invariant, all $41$ sites leave the same residual D3-charge, $Q_O-N_{\mathrm{flux}}=120-109=11$.
In the absence of anti-D3-branes, a completion with a D7-brane bundle
of charge $Q_B$ and mobile D3-branes would therefore require
$Q_B+2N_{\mathrm{D3}}=11$. We have not established the existence of
a compatible bundle on this orientifold, see however \cite{Compagnin:2026pwm} for recent related discussions.}
Let us describe this example now in more detail.
The change of phase can be described directly from the toric data of the
mirror threefold $\widetilde X$.
It is obtained from an FRST of the four-dimensional reflexive polytope $\Delta^\circ\subset N_{\mathbb R}$, where $N\simeq\mathbb Z^4$ and
$N_{\mathbb R}=N\otimes_{\mathbb Z}\mathbb R$, with the eight vertices
\begin{equation}
    \begin{pmatrix}
         1&-3&0&-2&0&0&-2&-1\\
         0&-2&0& 0&0&1&-1&-1\\
         0& \hphantom{-}1&0&-1&1&0&  \hphantom{-}0&  \hphantom{-}1\\
         0&-1&1& 0&0&0&  \hphantom{-}0&  \hphantom{-}0
    \end{pmatrix}\, .
    \label{eq:flagship-polytope-vertices}
\end{equation}
Let $D_i=\{\widetilde x_i=0\}\cap\widetilde X$ denote the toric divisors.
The common rays provide the identification of divisor lattices across the
flop.  In this identification, the integral basis $\widetilde{\omega}_a\in H^2(\widetilde X,\mathbb{Z})$ used for both phases is
\begin{equation}
    \widetilde\omega_1=[D_4],\qquad
    \widetilde\omega_2=[D_5],\qquad
    \widetilde\omega_3=[D_6],\qquad
    \widetilde\omega_4=[D_8]\, .
    \label{eq:flagship-divisor-basis}
\end{equation}
Let $\widetilde X^{(\mathrm{s})}$ denote the source phase containing the seed vacuum with fluxes $(\bm{f}_0,\bm{h}_0)$, and let $\widetilde X^{(\mathrm{t})}$ denote the adjacent birational phase whose large-volume chart describes the continued vacuum branch after it crosses the flop wall.
Writing the corresponding complexified coordinates as
$z^a=b^a+\I t^a$, the interiors of the two mirror K\"ahler cones are
\begin{equation}
\begin{aligned}
    \mathcal K_{\widetilde{X}^{(s)}}:&\quad
    &-t^4&>0\, ,\quad &-t^2+t^3+t^4&>0\, , \quad
    & t^2-t^4&>0\, , \quad& t^1+t^4&>0\, ,\\
    \mathcal K_{\widetilde{X}^{(t)}}:&\quad
    &t^4&>0\, , \quad &-t^2+t^3+t^4&>0\, ,\quad & t^1&>0\, ,\quad 
    & t^2-2t^4&>0\, .
\end{aligned}
\label{eq:flagship-phase-cones}
\end{equation}
Their common codimension-one wall has relative interior
\begin{equation}\label{eq:flagship-flop-wall}
    t^4=0\, ,\quad t^1>0\, ,\quad t^2>0\, ,\quad t^3-t^2>0\, .
\end{equation}
The positively oriented effective curve reverses across this wall.
The conifold curve $\tilde{\mathbf{q}}^{\mathrm{cf}}\in \mathcal{M}_{\widetilde{X}^{(s)}}\cap H_2(\widetilde X^{(s)},\mathbb Z)$ is given by
\begin{equation}\label{eq:flagship-conifold-curves}
    \tilde{\mathbf{q}}^{\mathrm{cf}}=(0,0,0,-1)^{\mathsf T}\, .
\end{equation}
Thus, after fixing the source orientation,
the coordinate $w$ in \eqref{eq:conilcs-local-versus-common-w} is given by $w=-z^{4}$.
Equation~\eqref{eq:flagship-flop-wall} is consequently
$\operatorname{Im}(w)=0$, with the source and target interiors lying at
$\operatorname{Im}(w)>0$ and $\operatorname{Im}(w)<0$, respectively.

Under this common toric divisor identification, only components involving
the flopping direction differ between the two phases.  Define
\begin{equation}
    \widetilde\kappa^{(\sigma)}_{abc}
    =\int_{\widetilde X^{(\sigma)}}
      \widetilde\omega_a\wedge\widetilde\omega_b\wedge
      \widetilde\omega_c,
    \qquad
    \widetilde c^{(\sigma)}_a
    =\int_{\widetilde X^{(\sigma)}}
      c_2\!\left(\widetilde X^{(\sigma)}\right)
      \wedge\widetilde\omega_a\, .
\end{equation}
For the components common to both phases, write
$\widetilde\kappa_{abc}
=\widetilde\kappa^{(\mathrm s)}_{abc}
=\widetilde\kappa^{(\mathrm t)}_{abc}$.  Their nonzero independent values are
\begin{equation}
\begin{gathered}
    \widetilde\kappa_{113}=2 \, ,\qquad
    \widetilde\kappa_{133}=4 \, ,\qquad
    \widetilde\kappa_{223}=-2 \, ,\qquad
    \widetilde\kappa_{224}=2 \, ,\\
    \widetilde\kappa_{233}=4 \, ,\qquad
    \widetilde\kappa_{244}=-4 \, ,
\end{gathered}
\qquad
    \widetilde\kappa^{(\mathrm s)}_{444}=6 \, ,\qquad
    \widetilde\kappa^{(\mathrm t)}_{444}=8\, .
    \label{eq:flagship-intersection-data}
\end{equation}
All components not related by permutation symmetry to those displayed in
Eq.~\eqref{eq:flagship-intersection-data} vanish.  The second-Chern vectors
are
\begin{equation}
    \widetilde{\mathbf c}^{(\mathrm s)}=(36,12,48,0)^{\mathsf T}\, ,
    \qquad
    \widetilde{\mathbf c}^{(\mathrm t)}=(36,12,48,-4)^{\mathsf T} \, .
    \label{eq:flagship-c2-data}
\end{equation}
One verifies that this is consistent with the standard flop formula \cite{Aspinwall:1993nu,1997alg.geom..7008W}
\begin{equation}
    \widetilde\kappa^{(\mathrm t)}_{abc}
    -\widetilde\kappa^{(\mathrm s)}_{abc}
    =-n_{\mathrm{cf}}\,
      \widetilde q^{\,\mathrm{cf}}_{a}
      \widetilde q^{\,\mathrm{cf}}_{b}
      \widetilde q^{\,\mathrm{cf}}_{c}\, ,
    \qquad
    \widetilde c^{(\mathrm t)}_a-\widetilde c^{(\mathrm s)}_a
    =2n_{\mathrm{cf}}\,
      \widetilde q^{\,\mathrm{cf}}_{a}\, .
    \label{eq:flagship-topological-jump}
\end{equation}

\begin{figure}[t!]
    \centering
    \includegraphics[width=\linewidth]{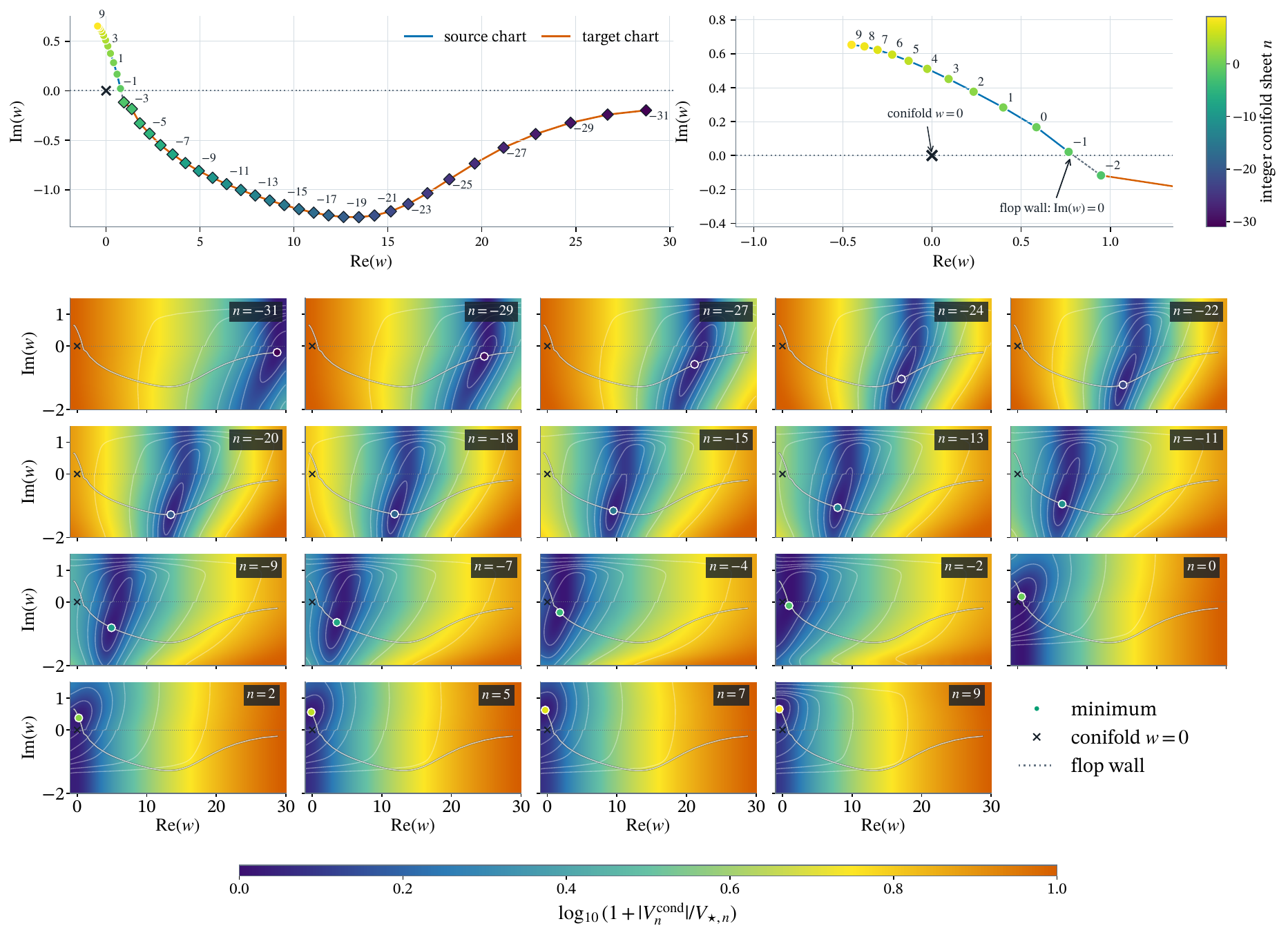}
    \caption{A phase-spanning staircase with $41$ minima on
sheets $-31\leq n\leq9$. The upper panels connect successive
minima in the $w$-plane and show a magnification of the wall
crossing. The lower panels show conditional potentials on
selected sheets, with independently rescaled colours.
Outside the physical domain of each phase, the background
colours are extrapolated from boundary values and do not
represent the physical potential. The cross marks the
conifold at $w=0$ and the dotted line the flop wall
$\operatorname{Im}(w)=0$.}
    \label{fig:conilcs-41-site-atlas}
\end{figure}

We seed the continuation with the $n=0$ minimum in the source phase
$\widetilde X^{(\mathrm s)}$.  In the common unaligned integral symplectic
frame, with the two blocks ordered as
$\bm{f}=(P_I, M^I)$ and $\bm{h}=(K_I, H^I)$, the seed fluxes are
\begin{equation}
\begin{aligned}
    \bm{f}_0
    &=
    (&-46&,&-97&,&-66&,&-33&,&-13
    &,&
    0&,&-2&,&1&,&1&,&1&)\, ,\\
    \bm{h}_0
    &=
    (&3&,&6&,&6&,&-4&,&-2&
    ,&
    0&,&-1&,&0&,&0&,&0&)\, ,
\end{aligned}
\label{eq:flagship-seed-fluxes}
\end{equation}
obeying $N_{\mathrm{flux}}=109\leq 120$.
The complete affine flux orbit $(\bm{f}_n,\bm{h}_n)$ follows from this single choice via \eqref{eq:conilcs-staircase-affine-orbit}.
As illustrated in Fig.~\ref{fig:conilcs-41-site-atlas}, starting from the $n=0$ minimum $(z^{a}_{0},\tau_{0})$, we continue directly to
$n=9$ and backwards to $n=-1$ in the source phase.
The $n=-1$ solution is then transported through the flop transition to the phase $\widetilde{X}^{(t)}$, from which the $n=-2$ minimum and the remaining sites down to $n=-31$ are obtained. 
The certified branch crosses the flop wall between $n=-2$ and $n=-1$ where the solutions in $w$ are given by
\begin{equation}\label{eq:flagship-phase-transition-points}
    w_{n=-2}=0.947557-0.117042\,\I \, ,  \qquad w_{n=-1}=0.766175+0.021575\,\I\, .
\end{equation}
The opposite signs of $\operatorname{Im}(w)$ place the two minima in adjacent phases.

Although Eq.~\eqref{eq:conilcs-staircase-affine-orbit} changes only one
flux component in this frame, the corresponding vacuum sequence is not an
arithmetic axion orbit: in particular, the seed fluxes
\eqref{eq:flagship-seed-fluxes} do not satisfy the condition
\eqref{eq:conilcs-arithmetic-support}.
At every step, the complete complex structure
moduli and the axio-dilaton solve the full $F$-term conditions \eqref{eq:fflat} in their respective phase $\widetilde{X}^{(\sigma)}$.
The elementary flux lattice transformation
\eqref{eq:conilcs-staircase-affine-orbit}, together with this full
re-stabilisation, therefore produces the strongly backreacting,
phase-spanning chain displayed in Fig.~\ref{fig:conilcs-41-site-atlas}.
The figure shows all $41$ minima in the common coordinate
$w$.
For each sheet shown in the lower panels, we vary $w$ while
holding the remaining complex structure moduli and the
axio-dilaton fixed at their values at the minimum on that sheet.
The dotted line $\operatorname{Im}(w)=0$ is the flop wall joining the two LCS patches, whereas the black cross denotes the conifold point $w=0$.
This example is therefore not a sequence of polar windings
around $w=0$, but a connected branch of distinct minima that persists across
a change of geometric phase.

\section{Conclusions}\label{sec:outlook}

In this paper, we have developed a systematic construction of $F$-flat vacua in coni-LCS regimes in Type~IIB flux compactifications, combining analytic control near conifold loci with large-scale numerical vacuum searches. The central advance is to turn the local conifold expansion into a scalable method for general quantised fluxes.
The universal logarithmic period determines the leading conifold dependence, while the remaining complex structure directions stay in a controlled LCS regime, where mirror symmetry provides an explicit description in terms of the bulk geometric data.
We find $251{,}678$ flux-sector vacua across $1{,}536$ coni-LCS
limits in $719$ triangulation phases. The K\"ahler-covariant
correction is important even close to the conifold. In the
examples tested, the corrected profile also reproduces the
lightest mass obtained by a Schur-complement reduction for most
solutions. Interpreting this reduction as a low-energy theory
requires a separate check of the mass hierarchy.

The explicit construction of monodromy staircases reveals
how the moduli readjust across consecutive flux sectors,
information that is not directly accessible from an
independently sampled catalogue.
On the mirror quintic
we recover the two missing minima of \cite{Danielsson:2006xw},
completing a sequence of nineteen consecutive sheets. In the
multi-parameter models we find both finite cycles, which close
under combined monodromy and $\mathrm{SL}(2,\mathbb{Z})$ transformations of the fields and fluxes, and
chains along which the saxions readjust. Some of the latter
continue across a flop wall into a neighbouring mirror phase.

The current construction treats one conifold class at a time. More general degenerations can involve several independent vanishing cycles in the same compactification.
Extending our construction to such degenerations would
allow several conifold regions and their associated
hierarchies to be studied simultaneously, including the
conditions under which the corresponding moduli can be
integrated out.
The modular structure of the period interface of \texttt{jaxvacua} is designed to accommodate this generalisation once the relevant period data and projection maps are supplied.
This direction is closely related to the programme of asymptotic Hodge theory, which provides systematic approximations to the Hodge star and the flux vacuum equations near general boundaries of moduli space, including mixed coni-LCS limits~\cite{Grimm:2021ckh}, and has led to powerful results on moduli stabilisation and the finiteness of flux vacua~\cite{Grimm:2020cda,Grimm:2021vpn,Grimm:2023lrf}. The construction developed here is complementary: it retains the geometry-dependent regular and instanton contributions and tests the resulting approximation against complete numerical solutions across a large ensemble.

These developments form part of the wider \texttt{stringjax} programme~\cite{Schachner:2026jaxvacua,Schachner:2026stringforge}. Within this ecosystem, \texttt{jaxvacua} provides the period, effective-theory, and vacuum-construction machinery. Together with the versioned geometric and vacuum data supplied through \texttt{stringforge}, this turns the coni-LCS construction into a reproducible computational pipeline rather than a collection of model-specific calculations. The broader lesson is that analytic information near special loci in moduli space can be used to simplify difficult numerical problems without removing them from the complete effective theory. An analytic approximation can provide a seed, be tested against the full equations, and then be propagated to masses and other observables through automatic differentiation. The same strategy can therefore be applied to other singular or asymptotic limits once the relevant period data are available.
The catalogue and the broader \texttt{stringforge} data layer also provide the structured, interoperable datasets needed to develop domain-specific foundation models for string compactifications. Such models could be pre-trained across geometries and flux choices, and subsequently adapted to downstream tasks such as surrogate modelling and targeted searches for vacua with prescribed properties~\cite{Krippendorf:2026bjz}.

The same organisation is intended to support subsequent stages of the compactification. 
For suitable fluxes and bulk geometry, a small
conifold deformation can generate a warped
hierarchy~\cite{Klebanov:2000hb,Giddings:2001yu}. Such throats
have been used in candidate de Sitter constructions based on
coni-PFVs~\cite{Demirtas:2020ffz,McAllister:2024lnt,McAllister:2025qwq,Compagnin:2026pwm}.
Our construction does not require a perturbatively flat
direction. As Fig.~\ref{fig:conilcs-gsM-W0} illustrates, a small
conifold deformation alone does not establish control of a
warped throat. Whether a given solution admits a controlled
throat and a consistent uplift after K\"ahler moduli
stabilisation remains an open question.

\subsection*{Acknowledgments}
We would like to thank Xenia de la Ossa, Liam McAllister, and Jakob Moritz for discussions on related topics.
The research of AS is supported by NSF grant PHY-2014071. 
The author also acknowledges the Aspen Center for Physics, which is supported by National Science Foundation grant PHY- 2210452, for providing a stimulating environment where parts of this work have been completed.

\subsection*{AI disclosure}
The authors used Codex, GPT-6.2 and GPT-6.3 and Claude Opus 5.5 in parts of this work to assist with code development, manuscript editing, and figure preparation.
All code and text have been subsequently edited and verified by the authors who take full responsibility for the published results.

\begin{appendix}
\addtocontents{toc}{\protect\setcounter{tocdepth}{1}}

\section{Details on the coni-LCS expansion}
\label{app:coniLCS-details}

This appendix collects the component derivations underlying the coni-LCS analysis of \S\ref{sec:coniLCS} and \S\ref{sec:coniLCS_flux}. Starting from the analytically continued prepotential, we expand its regular part about $z_{\mathrm{cf}}=0$ and derive the corresponding components of the period vector. We then insert these periods into the GVW superpotential and make explicit its decomposition into a regular bulk contribution and a conifold contribution containing the universal logarithm. Finally, we derive the leading K\"ahler-covariant conifold $F$-term equation, including the finite contribution proportional to $(\partial_{z_{\mathrm{cf}}}K)\,W_{\mathrm{bulk}}$, and obtain the local linearised profile $\langle z_{\mathrm{cf}}\rangle_{\mathrm{lin}}(z^\alpha,\tau;\bm{f},\bm{h})$.
These results provide the analytic foundation for the \texttt{coniLCS} implementation in \texttt{jaxvacua} described in \cite{Schachner:2026jaxvacua}, as well as for the analytic and numerical comparisons performed in \S\ref{sec:coniLCS-catalogue}.

\subsection{Analytic continuation of the prepotential}
\label{app:coniLCS-prepotential}

We first derive the local prepotential near the conifold locus. The starting point is the LCS prepotential \eqref{eq:lcs_prepotential}, written as the sum of a cubic polynomial and worldsheet instanton corrections.
On the mirror $\widetilde X$, the singular term arises from
worldsheet instantons in the shrinking curve class in
$H_2(\widetilde X,\mathbb Z)$. On $X$ the corresponding period
is associated with a vanishing three-cycle in $H_3(X,\mathbb Z)$.
Analytically continuing this term to $z_{\mathrm{cf}}=0$ isolates a universal logarithm, while all remaining terms are regular and can be expanded in powers of $z_{\mathrm{cf}}$.
That is, the prepotential near a conifold point takes the form~\cite{Demirtas:2020ffz}
\begin{equation}
	F_{\mathrm{coni-LCS}}(z^{a}) = F_{\text{poly}}(z^{a})+F_{\text{inst}}^{\mathrm{reg}}(z^{a})-\dfrac{n_{\text{cf}}}{(2\pi \I)^{3}}\, \text{Li}_{3}\left (\mathrm{e}^{2\pi \I\, \tilde{q}_a^{\text{cf}}\, z^a}\right )
\end{equation}
where \cite{Hosono:1993qy,Hosono:1994av, Hosono:1994ax}
\begin{align}
    \label{eq:prepotential-coniLCS}
    F_{\text{poly}}(z^{a}) &=-\frac{1}{6}\widetilde{\kappa}_{abc}\, z^a\,z^b\,z^c+\frac{1}{2}\widetilde{a}_{ab}\,z^a\,z^b+\widetilde{b}_a\,z^a +\tilde{\xi} \, ,\\[0.3em]
    \label{eq:InstCorrections-coniLCS}
    F_{\text{inst}}^{\mathrm{reg}}(z^{a})&=-\dfrac{1}{(2\pi \I)^{3}}\sum_{\tilde{\mathbf{q}} \in \cM_{\widetilde{X}}\, ,\, \tilde{\mathbf{q}}\neq \tilde{\mathbf{q}}^{\text{cf}}}\, \mathscr{N}_{\tilde{\mathbf{q}}}\, \text{Li}_{3}\left (\mathrm{e}^{2\pi \I\, \tilde{q}_a\, z^a}\right )\, ,
\end{align}
Here $\widetilde\kappa_{abc}$ are the triple intersection numbers of $\widetilde X$, the coefficients $\widetilde{a}_{ab}$, $\widetilde{b}_a$, and $\tilde\xi$ are determined by the geometry, and $\mathscr N_{\tilde{\mathbf q}}$ are the genus-zero Gopakumar-Vafa (GV) invariants.
The trilogarithm singled out in $F_{\mathrm{coni-LCS}}$ gives rise to the universal logarithm.

In the following we work in the conifold basis \eqref{eq:conifold_basis} in which the conifold and bulk moduli split as
\begin{equation}
    z_{\mathrm{cf}} = z^1\, ,
    \qquad
    z^\alpha \, ,\qquad \alpha=2,\ldots,h^{1,2} \, .
\end{equation}
In this basis, the full prepotential admits the expansion
\begin{equation}\label{eq:FnDef}
    F_{\mathrm{coni-LCS}}(z_{\text{cf}}, z^\alpha) = F_{\text{log}}(z_{\text{cf}}, z^\alpha) + \sum_{n=0}^{\infty}\, \frac{F^{(n)}(z^\alpha)}{n!}\, z_{\text{cf}}^n\, ,
\end{equation}
where $F_{\log}$ contains the non-analytic logarithmic piece to be determined below (see Eq.~\eqref{eq:logPiece}).
Here $F^{(n)}(z^\alpha)$ denotes the $n$-th derivative of
the regular part with respect to $z_{\mathrm{cf}}$, evaluated
at $z_{\mathrm{cf}}=0$.
In this notation, the \emph{bulk LCS prepotential} $F_{\text{LCS}}(z^\alpha)$ is identified with $F^{(0)}$ in \eqref{eq:FnDef} up to a constant, that is,
\begin{equation}
    F^{(0)}(z^\alpha) = F_{\text{LCS}}(z^{\alpha})-\dfrac{n_{\rm cf}\zeta(3)}{(2\pi \I)^3}\; ,\quad F_{\text{LCS}}(z^{\alpha})=\left ( F_{\text{poly}}(z^{a})+F_{\text{inst}}^{\mathrm{reg}}(z^{a})\right )\bigl |_{z_{\text{cf}}=0}\, .
\end{equation}

To extract $F_{\log}$, we use the standard expansion of the trilogarithm near $z_{\mathrm{cf}}=0$.
Specifically, we have that for $s\in\mathbb{N}$, $s>1$,
\begin{equation}
	\text{Li}_s(\mathrm{e}^{-2\pi t}) = \dfrac{(-2\pi t)^{s-1}}{(s-1)!}\left[H_{s-1}-\ln(2\pi t )\right]+\sum _{k=0,k\neq s-1}^{\infty }\, \frac{\zeta (s-k)}{k!}  (-2\pi t)^{k}\, ,
\end{equation}
in terms of the $n$-th harmonic number $H_{n}$ which is valid for $0<t<1$.
In particular for $s=3$, this suggests
\begin{align}
	\text{Li}_3(\mathrm{e}^{2\pi \mathrm{i}z_{\text{cf}}}) &= \dfrac{(2\pi \mathrm{i}z_{\text{cf}})^{2}}{2} \left[H_{2}-\ln(-2\pi \mathrm{i}z_{\text{cf}} )\right]+\sum _{k=0,k\neq 2}^{\infty }\, \frac{\zeta (3-k)}{k!}  (2\pi \mathrm{i}z_{\text{cf}})^{k}\, .
\end{align}
Alternatively, defining $\hat{\zeta}(x)$ such that $\hat{\zeta}(n)=\zeta(n)$ for $n\neq 1$, and $\hat{\zeta}(1)=H_{2}=3/2$, this can also be written as
\begin{equation}
	\mathrm{Li}_3(\mathrm{e}^{2\pi \mathrm{i}z_{\mathrm{cf}}}) = - \dfrac{(2\pi \mathrm{i}z_{\mathrm{cf}})^{2}}{2}\ln(-2\pi \mathrm{i}z_{\mathrm{cf}} )+\sum _{k=0}^{\infty }\,\dfrac{\hat{\zeta} (3-k)}{k!} (2\pi \mathrm{i}z_{\mathrm{cf}})^{k}\, .
\end{equation}
matching the notation in \cite{Demirtas:2020ffz}.
We can then write
\begin{align}
    F_{\mathrm{coni-LCS}}(z^{a}) &= F_{\mathrm{reg}}(z_{\mathrm{cf}},z^\alpha) +n_{\mathrm{cf}}\dfrac{z_{\mathrm{cf}}^{2}}{4\pi \I} \ln(-2\pi \mathrm{i}z_{\mathrm{cf}} )
\end{align}
where
\begin{equation}
	F_{\mathrm{reg}}(z_{\mathrm{cf}},z^\alpha) = F_{\text{poly}}(z^{a})+F^{\mathrm{reg}}_{\text{inst}}(z^{a})-\dfrac{n_{\text{cf}}}{(2\pi \I)^{3}} \sum _{k=0}^{\infty }\,\dfrac{\hat{\zeta} (3-k)}{k!} (2\pi \mathrm{i}z_{\text{cf}})^{k}\, .
\end{equation}
Coming back to \eqref{eq:FnDef}, we can identify
\begin{equation}\label{eq:logPiece}
    F_{\text{log}}(z_{\text{cf}}, z^\alpha) = n_{\text{cf}}\dfrac{z_{\text{cf}}^{2}}{4\pi \I} \ln(-2\pi \mathrm{i}z_{\text{cf}} ) \, ,
\end{equation}
as well as the Taylor coefficients as ($n>0$)
\begin{equation}\label{eq:FnExplicit} 
    F^{(n)}(z^\alpha) = (\partial_{z_{\text{cf}}}^n F_{\mathrm{poly}})\bigl |_{z_{\text{cf}}=0} - n_{\text{cf}}\dfrac{\hat{\zeta}(3-n)}{(2\pi\mathrm{i})^{3-n}}+F^{(n)}_{\mathrm{inst}}(z^\alpha) \, ,
\end{equation}
where
\begin{align}\label{eq:FnInstExplicit} 
F^{(n)}_{\mathrm{inst}}(z^\alpha) &= (\partial_{z_{\text{cf}}}^n F_{\mathrm{inst}}^{\mathrm{reg}})\bigl |_{z_{\text{cf}}=0}\nonumber\\[0.2em]
&=  - \dfrac{1}{(2\pi\mathrm{i})^{3-n}}\, \sum_{\tilde{\mathbf{q}} \in \cM_{\widetilde{X}}\, ,\, \tilde{\mathbf{q}}\neq \tilde{\mathbf{q}}^{\text{cf}}}\, \mathscr{N}_{\tilde{\mathbf{q}}}\, (\tilde{q}_1)^n\, \text{Li}_{3-n}\left (\mathrm{e}^{2\pi \I\, \tilde{q}_a\, z^a}\right )\bigl |_{z_{\text{cf}}=0}\, .
\end{align}

To summarise, the conifold expansion isolates the universal non-analytic behaviour of the prepotential into a single logarithmic term governed solely by the conifold modulus $z_{\mathrm{cf}}$ and the integer $n_{\mathrm{cf}}$, while all remaining dependence is encoded in the regular coefficients $F^{(n)}(z^\alpha)$. This separation is particularly useful for computations: the singular structure is explicit and model-independent, whereas the bulk moduli enter through holomorphic data that remains finite at the conifold locus. In practice, this provides a convenient local description of the periods and their derivatives near the conifold point, and thus a natural starting point for analysing flux vacua in regimes where one modulus approaches a conifold singularity while the remaining moduli stay in the LCS region.

\subsection{The period vector in coni-LCS limits}
\label{app:coniLCS-periods}

With the conifold expansion of the prepotential in hand, the corresponding period vector and hence the local form of the GVW superpotential follow directly. In particular, the previous subsection makes the separation between bulk and conifold dependence explicit. We now move on and consider the associated period vector \eqref{eq:PiConiLCSConv}.
The purpose of this subsection is to write each component of $\bm{\Pi}$ in a form adapted to the expansion around $z_{\mathrm{cf}}=0$. We first compute the derivatives of the prepotential with respect to $z_{\mathrm{cf}}$ and the bulk moduli $z^\alpha$, and then determine the remaining components. This gives an explicit expansion of the period vector in which the logarithmic conifold dependence is isolated in $\partial_{z_{\mathrm{cf}}}F$, while the remaining components are expressed in terms of the regular coefficients $F^{(n)}(z^\alpha)$ and their bulk derivatives.

Differentiating \eqref{eq:FnDef} with respect to the conifold modulus gives
\begin{equation}\label{eq:FcfPer} 
    \partial_{z_{\text{cf}}} F_{\mathrm{coni-LCS}}(z^{a}) = n_{\text{cf}}\,\dfrac{z_{\text{cf}}}{2\pi\mathrm{i}}\, \biggl [\ln(-2\pi\mathrm{i}z_{\text{cf}})+\dfrac{1}{2}\biggl ]+F^{(1)}(z^\alpha)
    +\sum_{n=1}^{\infty}\, \dfrac{F^{(n+1)}(z^\alpha)}{n!}\, z_{\text{cf}}^{n}\, .
\end{equation}
Similarly, differentiating with respect to $z^\alpha$ gives
\begin{equation}
    \partial_{z^\alpha} F_{\mathrm{coni-LCS}}(z^{a}) =\p_{z^\alpha}F_{\text{LCS}}(z^{\alpha})+ \sum_{n=1}^{\infty}\, \dfrac{\partial_{z^\alpha} F^{(n)}(z^\alpha)}{n!}\, z_{\text{cf}}^n\, .
\end{equation}
Here we defined for $n>0$,
\begin{equation}
   \partial_{z^\alpha}  F^{(n)}(z^\alpha) = \partial_{z^\alpha} (\partial_{z_{\text{cf}}}^n F_{\mathrm{poly}})\bigl |_{z_{\text{cf}}=0} - \dfrac{1}{(2\pi\mathrm{i})^{2-n}}\, \sum_{\tilde{\mathbf q}\neq \tilde{\mathbf q}^{\mathrm{cf}}}
    \mathscr N_{\tilde{\mathbf q}}\,
    (\tilde q_1)^n \tilde q_\alpha\,
    \Li_{2-n}\!\left(\mathrm{e}^{2\pi \I \tilde q_a z^a}\right)\bigl |_{z_{\text{cf}}=0}\, .
\end{equation}
For later use, the first regular coefficient is
\begin{align}\label{eq:F1explicit}
    F^{(1)}(z^\alpha) &=   -\frac{1}{2}\widetilde{\kappa}_{1\alpha\beta} z^\alpha z^\beta+\widetilde{a}_{1\alpha}z^\alpha+\widetilde{b}_{1}-\dfrac{ n_{\text{cf}}\, \pi^2}{6(2\pi\mathrm{i})^{2}} + F_{\mathrm{inst}}^{(1)}(z^\alpha)\, ,
\end{align}
where we used $\zeta(2)=\pi^2/6$ and where $F_{\mathrm{inst}}^{(1)}(z^\alpha)$ is given by (recall \eqref{eq:FnInstExplicit})
\begin{equation}\label{eq:F1explicitInst}
 F_{\mathrm{inst}}^{(1)}(z^\alpha) = - \dfrac{1}{(2\pi\mathrm{i})^{2}}\, \sum_{\tilde{\mathbf q}\neq \tilde{\mathbf q}^{\mathrm{cf}}}
    \mathscr N_{\tilde{\mathbf q}}\,
    \tilde q_1\,
    \Li_2\!\left(\mathrm{e}^{2\pi \I \tilde q_a z^a}\right) \bigl |_{z_{\text{cf}}=0}
\end{equation}
Its bulk derivative is
\begin{align}\label{eq:derF1}
    \p_{z^\alpha}F^{(1)}(z^\alpha) 
    &=   -\widetilde{\kappa}_{1\alpha\beta} z^\beta+\widetilde{a}_{1\alpha}  + \partial_{z^\alpha} F^{(1)}_{\mathrm{inst}}(z^\alpha)\, ,
\end{align}
where 
\begin{equation}\label{eq:derF1instExp} 
 \partial_{z^\alpha} F^{(1)}_{\mathrm{inst}}(z^\alpha) = - \dfrac{1}{2\pi\mathrm{i}}\, \sum_{\tilde{\mathbf q}\neq \tilde{\mathbf q}^{\mathrm{cf}}}\, 
    \mathscr N_{\tilde{\mathbf q}}\,
    \tilde q_1 \tilde q_\alpha\,
    \Li_1\!\left(\mathrm{e}^{2\pi \I \tilde q_a z^a}\right)
     \bigl |_{z_{\text{cf}}=0}\, .
\end{equation}
It is also useful to note the combination
\begin{align}\label{eq:derF1comb}
    F^{(1)}(z^\alpha)-z^\alpha \partial_{z^\alpha} F^{(1)}(z^\alpha) &=\frac{1}{2}\widetilde{\kappa}_{1\alpha\beta} z^\alpha z^\beta+\widetilde{b}_{1}- \dfrac{\pi^2 \, n_{\text{cf}}}{6(2\pi\mathrm{i})^{2}}\nonumber\\[0.2em]
    &\quad + F_{\mathrm{inst}}^{(1)}(z^\alpha)-z^\alpha \partial_{z^\alpha} F^{(1)}_{\mathrm{inst}}(z^\alpha)
\end{align}
where $F_{\mathrm{inst}}^{(1)}(z^\alpha)$ is given in \eqref{eq:F1explicitInst} and $z^\alpha \partial_{z^\alpha} F^{(1)}_{\mathrm{inst}}(z^\alpha)$ is obtained from \eqref{eq:derF1instExp}.
Finally, the homogeneous dual period
\begin{equation}
    \mathcal{F}_0 = 2F-z^a\p_a F = 2F-z_{\text{cf}}\p_{z_{\text{cf}}}F-z^\alpha\p_{z^\alpha}F
\end{equation}
takes the form
\begin{align}\label{eq:DefF0CompConiLCS} 
    \mathcal{F}_0 &= 2F_{\text{LCS}}(z^{\alpha})-z^\alpha\p_{z^\alpha}F_{\text{LCS}}(z^{\alpha}) -2n_{\text{cf}}\, \dfrac{\hat{\zeta}(3)}{(2\pi \I)^{3}} \nonumber\\[0.3em]
    &\quad -n_{\text{cf}}\,\dfrac{z_{\text{cf}}^2}{4\pi\mathrm{i}} +\sum_{n=1}^{\infty}\, \dfrac{(2-n)F^{(n)}(z^\alpha)-z^\alpha \partial_{z^\alpha} F^{(n)}(z^\alpha)}{n!}\, z_{\text{cf}}^n\, .
\end{align}
Using the explicit forms $F_{\text{LCS}}$ and $F^{(1)}$ from \eqref{eq:prepotential-coniLCS}--\eqref{eq:InstCorrections-coniLCS},
the remaining bulk contributions take the form
\begin{align}\label{eq:LCSFconi}
    \p_{z^\alpha}F_{\text{LCS}}
    = -\tfrac{1}{2}\widetilde{\kappa}_{\alpha\beta\gamma}\,z^\beta z^\gamma+\widetilde{a}_{\alpha\beta}\,z^\beta+\widetilde{b}_\alpha
    -\dfrac{1}{(2\pi\mathrm{i})^{2}}\, \sum_{\tilde{\mathbf q}\neq \tilde{\mathbf q}^{\mathrm{cf}}}
    \mathscr N_{\tilde{\mathbf q}}\,\tilde{q}_\alpha\,
    \Li_2\!\left(\mathrm{e}^{2\pi \I \tilde q_a z^a}\right) \bigl |_{z_{\text{cf}}=0}\, ,
\end{align}
together with
\begin{align}\label{eq:LCSFconi2}
2F_{\text{LCS}}-z^\alpha\p_{z^\alpha}F_{\text{LCS}}
    &= \tfrac{1}{6}\widetilde{\kappa}_{\alpha\beta\gamma}\,z^\alpha z^\beta z^\gamma
    +\widetilde{b}_\alpha\,z^\alpha+2\tilde{\xi} \\[0.2em]
    &\quad
    -\dfrac{1}{(2\pi\I)^3}\sum_{\tilde{\mathbf q}\neq \tilde{\mathbf q}^{\mathrm{cf}}}
    \mathscr N_{\tilde{\mathbf q}}\,
    \biggl[2\Li_3\left(\mathrm{e}^{2\pi \I \tilde q_a z^a}\right)-2\pi\I\,\tilde{q}_\alpha z^\alpha\,\Li_2\left(\mathrm{e}^{2\pi \I \tilde q_a z^a}\right)\biggr]\biggr |_{z_{\text{cf}}=0}\, .\nonumber
\end{align}

The expressions above give the period vector in a form suited for the conifold expansion. We now contract this period vector with the integral three-form fluxes and organise the resulting GVW superpotential according to its behaviour as $z_{\mathrm{cf}}\to 0$. This separates a bulk contribution, which remains finite at the conifold locus, from a conifold contribution containing the logarithmic dependence on the vanishing period.

\subsection{Bulk and conifold contributions to the superpotential}
\label{app:coniLCS-superpotential}

Using the conventions of \S\ref{sec:coniLCS_flux} and the expansion of the periods derived above, it is convenient to decompose $W$ into a part independent of $z_{\mathrm{cf}}$ and a part that vanishes at the conifold locus,
\begin{equation}\label{eq:Wdecomp}
    W = -\sqrt{\tfrac{2}{\pi}}\left (W_{\mathrm{bulk}}(z^{\alpha},\tau) + W_{\mathrm{coni}}(z_{\rm cf},z^{\alpha},\tau)\right )\, .
\end{equation}
The bulk piece is
\begin{align}\label{eq:Wbulk}
    W_{\text{bulk}} &= (M^0-\tau H^0)\biggl (2F_{\text{LCS}}(z^{\alpha})-z^\alpha\p_{z^\alpha}F_{\text{LCS}}(z^{\alpha}) -2n_{\text{cf}}\, \dfrac{\hat{\zeta}(3)}{(2\pi \I)^{3}} \biggl )+ (M^1-\tau H^1) F^{(1)}(z^\alpha)  \nonumber\\[0.3em]
    &\quad +(M^\alpha-\tau H^\alpha)\p_{z^\alpha}F_{\text{LCS}}(z^\alpha) -(P_0-\tau K_0)-(P_\alpha-\tau K_\alpha)z^\alpha\, .
\end{align}
Here the coefficients $F^{(n)}(z^\alpha)$ are the regular Taylor coefficients introduced in the previous subsection, cf.\eqref{eq:FnDef}.

Substituting \eqref{eq:LCSFconi} and \eqref{eq:LCSFconi2} into \eqref{eq:Wbulk}, the bulk superpotential is of the form
\begin{align}\label{eq:WbulkExplicit}
    W_{\text{bulk}} = W_{\text{bulk}}^{\mathrm{poly}} + W_{\text{bulk}}^{\mathrm{inst}}
\end{align}
where we distinguish the polynomial contributions
\begin{align}\label{eq:WbulkPoly} 
\begin{split}
W_{\text{bulk}}^{\mathrm{poly}}  &= -(P_0-\tau K_0)-(P_\alpha-\tau K_\alpha)\,z^\alpha
    \\[0.3em]
    &\quad +(M^0-\tau H^0)\biggl[
        \tfrac{1}{6}\widetilde{\kappa}_{\alpha\beta\gamma}\,z^\alpha z^\beta z^\gamma
        +\widetilde{b}_\alpha\,z^\alpha+2\tilde{\xi}
        -\tfrac{2n_{\mathrm{cf}}\hat{\zeta}(3)}{(2\pi\I)^3}  \biggr]
    \\[0.3em]
    &\quad +(M^1-\tau H^1)\biggl[
        -\tfrac{1}{2}\widetilde{\kappa}_{1\alpha\beta}\,z^\alpha z^\beta+\widetilde{a}_{1\alpha}\,z^\alpha+\widetilde{b}_1
        +\tfrac{n_{\mathrm{cf}}}{24}  \biggr]  \\[0.3em]
    &\quad +(M^\alpha-\tau H^\alpha)\biggl[
        -\tfrac{1}{2}\widetilde{\kappa}_{\alpha\beta\gamma}\,z^\beta z^\gamma+\widetilde{a}_{\alpha\beta}\,z^\beta+\widetilde{b}_\alpha \biggr]\, ,
        \end{split}
\end{align}
where we used 
\begin{equation}
-\dfrac{n_{\mathrm{cf}}\hat{\zeta}(2)}{(2\pi\I)^2} =\dfrac{n_{\mathrm{cf}}}{24}\, ,
\end{equation}
as well as the instanton contributions
\begin{align}
\begin{split}
W_{\text{bulk}}^{\mathrm{inst}}  &= 
        -\dfrac{M^0-\tau H^0}{(2\pi\I)^3}\sum_{\tilde{\mathbf q}\neq \tilde{\mathbf q}^{\mathrm{cf}}}
        \mathscr N_{\tilde{\mathbf q}}\,
        \biggl(2\Li_3\!\left(\mathrm{e}^{2\pi \I \tilde q_a z^a}\right)-2\pi\I\,\tilde{q}_\alpha z^\alpha\,\Li_2\!\left(\mathrm{e}^{2\pi \I \tilde q_a z^a}\right)\biggr)\biggr |_{z_{\text{cf}}=0}
    \\[0.3em]
    &\quad -\dfrac{M^1-\tau H^1}{(2\pi\mathrm{i})^{2}}\, \sum_{\tilde{\mathbf q}\neq \tilde{\mathbf q}^{\mathrm{cf}}}
        \mathscr N_{\tilde{\mathbf q}}\,\tilde{q}_1\,
        \Li_2\!\left(\mathrm{e}^{2\pi \I \tilde q_a z^a}\right) \bigl |_{z_{\text{cf}}=0}
     \\[0.3em]
    &\quad -\dfrac{M^\alpha-\tau H^\alpha}{(2\pi\mathrm{i})^{2}}\, \sum_{\tilde{\mathbf q}\neq \tilde{\mathbf q}^{\mathrm{cf}}}
        \mathscr N_{\tilde{\mathbf q}}\,\tilde{q}_\alpha\,
        \Li_2\!\left(\mathrm{e}^{2\pi \I \tilde q_a z^a}\right) \bigl |_{z_{\text{cf}}=0}
    \, .
\end{split}
\end{align}

The second term in \eqref{eq:Wdecomp} defines the conifold contribution,
\begin{align}\label{eq:WconiComp} 
    W_{\text{coni}} &= (M^0-\tau H^0)\biggl \{-n_{\text{cf}}\,\dfrac{z_{\text{cf}}^2}{4\pi\mathrm{i}} +\sum_{n=1}^{\infty}\, \dfrac{(2-n)F^{(n)}(z^\alpha)-z^\alpha \partial_{z^\alpha} F^{(n)}(z^\alpha)}{n!}\, z_{\text{cf}}^n\biggl \}\nonumber\\[0.3em]
    &\quad + (M^1-\tau H^1)\biggl \{n_{\text{cf}}\,\dfrac{z_{\text{cf}}}{2\pi\mathrm{i}}\, \biggl [\ln(-2\pi\mathrm{i}z_{\text{cf}})+\dfrac{1}{2}\biggl ]+\sum_{n=1}^{\infty}\, \dfrac{F^{(n+1)}(z^\alpha)}{n!}\, z_{\text{cf}}^{n}\biggl \}\nonumber\\[0.3em]
    &\quad +\sum_{n=1}^{\infty}\, \dfrac{(M^\alpha-\tau H^\alpha)\partial_{z^\alpha} F^{(n)}(z^\alpha)}{n!}\, z_{\text{cf}}^n -(P_1-\tau K_1)z_{\mathrm{cf}}\, .
\end{align}
It is useful to rewrite $W_{\mathrm{coni}}$ in the form
\begin{align}\label{eq:WconiExp} 
    W_{\text{coni}} = (M^1-\tau H^1) \, n_{\text{cf}}\,\dfrac{z_{\text{cf}}}{2\pi\mathrm{i}} \ln(-2\pi\mathrm{i}z_{\text{cf}})+ \sum_{n=1}^\infty\, W_n(z^\alpha,\tau)\, z_{\text{cf}}^n
\end{align}
since this makes the expansion around $z_{\mathrm{cf}}=0$ manifest and is well suited to analytic control near the conifold locus. In particular, the logarithmic term is isolated explicitly, while the coefficients $W_n(z^\alpha,\tau)$ collect the regular dependence on the bulk moduli and flux data order by order in $z_{\mathrm{cf}}$. This organisation will be useful below when deriving approximate vacuum conditions and understanding the parametric behaviour of solutions. For numerical work, however, we will typically use the full superpotential appropriate to the setup under consideration rather than its truncated conifold expansion, since different constructions admit different computational implementations and the optimal choice depends on the available geometric and instanton data.

To linear order in $z_{\mathrm{cf}}$, the regular coefficient $W_{1}(z^{\alpha})$ in \eqref{eq:WconiExp} is
\begin{align}
    W_{1}(z^{\alpha}) &= (M^0-\tau H^0)\biggl \{F^{(1)}(z^\alpha)-z^\alpha \partial_{z^\alpha} F^{(1)}(z^\alpha)\biggl \}  + (M^1-\tau H^1)\biggl \{\dfrac{n_{\text{cf}}}{4\pi\mathrm{i}}+F^{(2)}(z^\alpha)\biggl \}\nonumber\\[0.5em]
    &\quad +(M^\alpha-\tau H^\alpha)\partial_{z^\alpha} F^{(1)}(z^\alpha) -(P_1-\tau K_1)
\end{align}
Note that to this order in the approximation, we have (using \eqref{eq:WconiExp})
\begin{align} 
    \p_{z_{\text{cf}}}W_\text{coni} = (M^1-\tau H^1) \,\dfrac{n_{\text{cf}}}{2\pi\mathrm{i}} \biggl [\ln(-2\pi\mathrm{i}z_{\text{cf}})+1\biggl ]+ W_1+\mathcal{O}(z_{\text{cf}})
\end{align}
The constant shift inside the bracket can be absorbed into the regular coefficient $W_{1}(z^{\alpha})$. Using
\begin{equation}
    F^{(2)}(z^\alpha) = (\partial_{z_{\text{cf}}}^2 F_{\mathrm{poly}})\bigl |_{z_{\text{cf}}=0} - n_{\text{cf}}\dfrac{\hat{\zeta}(1)}{2\pi\mathrm{i}}\,- \dfrac{1}{2\pi\mathrm{i}}\, \sum_{\tilde{\mathbf q}\neq \tilde{\mathbf q}^{\mathrm{cf}}}
    \mathscr N_{\tilde{\mathbf q}}\,
    (\tilde q_1)^2\, \Li_1\!\left(\mathrm{e}^{2\pi \I \tilde q_a z^a}\right)\bigl |_{z_{\text{cf}}=0}
\end{equation}
together with $\hat\zeta(1)=3/2$, one finds
\begin{equation}
    \dfrac{n_{\text{cf}}}{4\pi\mathrm{i}}+F^{(2)}(z^\alpha) = -\dfrac{n_{\text{cf}}}{2\pi\mathrm{i}}+(\partial_{z_{\text{cf}}}^2 F_{\mathrm{poly}})\bigl |_{z_{\text{cf}}=0} - \dfrac{1}{2\pi\mathrm{i}}\, \sum_{\tilde{\mathbf q}\neq \tilde{\mathbf q}^{\mathrm{cf}}}
    \mathscr N_{\tilde{\mathbf q}}\,
    (\tilde q_1)^2\, \Li_1\!\left(\mathrm{e}^{2\pi \I \tilde q_a z^a}\right)\bigl |_{z_{\text{cf}}=0}
\end{equation}
It is therefore natural to redefine
\begin{align}
    \p_{z_{\text{cf}}}W_\text{coni} = (M^1-\tau H^1) \,\dfrac{n_{\text{cf}}}{2\pi\mathrm{i}} \ln(-2\pi\mathrm{i}z_{\text{cf}})+ \widetilde{W}_1+\mathcal{O}(z_{\text{cf}})\, ,
\end{align}
where
\begin{align}
    \widetilde{W}_{1} &= (M^0-\tau H^0)\biggl \{F^{(1)}(z^\alpha)-z^\alpha \partial_{z^\alpha} F^{(1)}(z^\alpha)\biggl \}\nonumber\\
    &\quad + (M^1-\tau H^1)\biggl \{(\partial_{z_{\text{cf}}}^2 F_{\mathrm{poly}})\bigl |_{z_{\text{cf}}=0} - \dfrac{1}{2\pi\mathrm{i}}\, \sum_{\tilde{\mathbf q}\neq \tilde{\mathbf q}^{\mathrm{cf}}}
        \mathscr N_{\tilde{\mathbf q}}\,
        (\tilde q_1)^2\, \Li_1\!\left(\mathrm{e}^{2\pi \I \tilde q_a z^a}\right)\bigl |_{z_{\text{cf}}=0}\biggl \}\nonumber\\
    &\quad +(M^\alpha-\tau H^\alpha)\partial_{z^\alpha} F^{(1)}(z^\alpha) -(P_1-\tau K_1)\, .
\end{align}
Substituting the explicit expressions for $\partial_{z^\alpha}F^{(1)}$ and
$F^{(1)}-z^\alpha \partial_{z^\alpha}F^{(1)}$ in \eqref{eq:derF1} and \eqref{eq:derF1comb} into the preceding expression for $\widetilde W_1$, we obtain
\begin{align}\label{eq:Wtilde1Explicit}
    \widetilde{W}_{1} &= -(P_1-\tau K_1)+(M^0-\tau H^0)\biggl \{\frac{1}{2}\widetilde{\kappa}_{1\alpha\beta} z^\alpha z^\beta+\widetilde{b}_{1}- \dfrac{\pi^2 \, n_{\text{cf}}}{6(2\pi\mathrm{i})^{2}}\,\nonumber\\
    &\quad - \dfrac{1}{(2\pi\mathrm{i})^{2}}\, \sum_{\tilde{\mathbf q}\neq \tilde{\mathbf q}^{\mathrm{cf}}}
        \mathscr N_{\tilde{\mathbf q}}\,
        \tilde q_1
        \biggl [
            \Li_2\!\left(\mathrm{e}^{2\pi \I \tilde q_a z^a}\right)
            -(2\pi \I\, z^\alpha \tilde q_\alpha)\,
            \Li_1\!\left(\mathrm{e}^{2\pi \I \tilde q_a z^a}\right)
        \biggr ]\biggl |_{z_{\text{cf}}=0}\biggl \} \nonumber\\
    &\quad + (M^1-\tau H^1)\biggl \{(\partial_{z_{\text{cf}}}^2 F_{\mathrm{poly}})\bigl |_{z_{\text{cf}}=0} - \dfrac{1}{2\pi\mathrm{i}}\, \sum_{\tilde{\mathbf q}\neq \tilde{\mathbf q}^{\mathrm{cf}}}
        \mathscr N_{\tilde{\mathbf q}}\,
        (\tilde q_1)^2\, \Li_1\!\left(\mathrm{e}^{2\pi \I \tilde q_a z^a}\right)\bigl |_{z_{\text{cf}}=0}\biggl \}\nonumber\\
    &\quad +(M^\alpha-\tau H^\alpha)\biggl \{-\widetilde{\kappa}_{1\alpha\beta} z^\beta+\widetilde{a}_{1\alpha}- \dfrac{1}{2\pi\mathrm{i}}\, \sum_{\tilde{\mathbf q}\neq \tilde{\mathbf q}^{\mathrm{cf}}}
        \mathscr N_{\tilde{\mathbf q}}\,
        \tilde q_\alpha \tilde q_1\, \Li_1\!\left(\mathrm{e}^{2\pi \I \tilde q_a z^a}\right)\bigl |_{z_{\text{cf}}=0}\biggl \}\, .
\end{align}
The expression \eqref{eq:Wtilde1Explicit} collects all dependence on the bulk moduli, the axio-dilaton, and the flux quanta into a single $\mathcal{O}(1)$ coefficient that enters the conifold $F$-term condition linearly as shown below. The next step is to solve this condition for $z_{\mathrm{cf}}$ and to assess the accuracy of the resulting approximation.

To obtain the profile \eqref{eq:zcf_corrected}, we must also
evaluate the K\"ahler connection in the conifold $F$-term.
Indeed, although \eqref{eq:Wtilde1Explicit} isolates the entire regular dependence of the superpotential into the coefficient $\widetilde W_1$, the vacuum equation involves the full covariant derivative
\begin{equation}
    D_{z_{\mathrm{cf}}}W
    =
    \partial_{z_{\mathrm{cf}}}W
    +
    (\partial_{z_{\mathrm{cf}}}K)\,W\, .
\end{equation}
Whether the approximate solution for $z_{\mathrm{cf}}$ obtained from $D_{z_{\mathrm{cf}}}W\approx \partial_{z_{\mathrm{cf}}}W=0$ is parametrically reliable therefore depends on the behaviour of $\partial_{z_{\mathrm{cf}}}K$ near the conifold locus. We now analyse this quantity in detail and extract its expansion around $z_{\mathrm{cf}}=0$, which will allow us to assess the accuracy of the approximation used in the main text.

\subsection{The Kähler derivative at the conifold}\label{app:dKcf}

The conifold vacuum equation involves the covariant derivative $D_{z_{\mathrm{cf}}}W$. We therefore evaluate the limiting behaviour of $\partial_{z_{\mathrm{cf}}}K$ directly from the period vector \eqref{eq:PiConiLCSConv}.
We record the explicit form of the Kähler-potential derivative $\partial_{z_{\mathrm{cf}}} K$ and its expansion near $z_{\mathrm{cf}}=0$.
The holomorphic derivative of the Kähler potential \eqref{eq:TreeLevKP} with respect to $z_{\mathrm{cf}}$ gives
\begin{equation}\label{eq:dKcf_general}
    \partial_{z_{\mathrm{cf}}} K =
    -\,\frac{\bigl\langle \partial_{z_{\mathrm{cf}}}\bm{\Pi},\; \bar{\bm{\Pi}}\bigr\rangle}
           {\bigl\langle \bm{\Pi},\; \bar{\bm{\Pi}}\bigr\rangle}\, ,
\end{equation}
where $\langle A,B\rangle = A^{\mathsf T}\Sigma\, B$ denotes the symplectic pairing. Writing out the period vector as in \eqref{eq:PiConiLCSConv}, we find for the denominator
\begin{equation}\label{eq:dKcf_den}
    \bigl\langle \bm{\Pi},\;\bar{\bm{\Pi}}\bigr\rangle
    =
    \mathcal{F}_{0} - \bar{\mathcal{F}}_{0}
    + \bar{z}_{\mathrm{cf}}\,\partial_{z_{\mathrm{cf}}}F - z_{\mathrm{cf}}\,\overline{\partial_{z_{\mathrm{cf}}}F}
    + \bar{z}^{\alpha}\,\partial_{z^{\alpha}}F - z^{\alpha}\,\overline{\partial_{z^{\alpha}}F}\, .
\end{equation}
We can then also compute
\begin{equation}
    \partial_{z_{\mathrm{cf}}}\bm{\Pi} = \bigl(\partial_{z_{\mathrm{cf}}}\mathcal{F}_{0},\;\partial_{z_{\mathrm{cf}}}^{2}F,\;\partial_{z^{\alpha}z_{\mathrm{cf}}}^{2}F,\;0,\;1,\;0\bigr)^{\mathsf T}\, ,
\end{equation}
and so the numerator evaluates to
\begin{equation}\label{eq:dKcf_num}
    \bigl\langle \partial_{z_{\mathrm{cf}}}\bm{\Pi},\;\bar{\bm{\Pi}}\bigr\rangle
    =
    \partial_{z_{\mathrm{cf}}}\mathcal{F}_{0}
    + \bar{z}_{\mathrm{cf}}\,\partial_{z_{\mathrm{cf}}}^{2}F
    + \bar{z}^{\alpha}\,\partial_{z^{\alpha}z_{\mathrm{cf}}}^{2}F
    - \overline{\partial_{z_{\mathrm{cf}}}F}\, .
\end{equation}

As $z_{\mathrm{cf}}\to0$, the relevant limits and leading asymptotics are
\begin{alignat}{2}
    \partial_{z_{\mathrm{cf}}}F\big|_{z_{\mathrm{cf}}=0} &= F^{(1)}(z^{\alpha})\, , &\qquad
    \partial_{z_{\mathrm{cf}}}^{2}F &=
\tfrac{n_{\mathrm{cf}}}{2\pi\I}\ln(-2\pi\I\,z_{\mathrm{cf}})
+\mathcal{O}(1)\, , \nonumber\\
    \partial_{z^{\alpha}z_{\mathrm{cf}}}^{2}F\big|_{z_{\mathrm{cf}}=0} &= \partial_{z^{\alpha}}F^{(1)}\, , &\qquad
    \partial_{z_{\mathrm{cf}}}\mathcal{F}_{0}\big|_{z_{\mathrm{cf}}=0} &= F^{(1)}-z^{\alpha}\,\partial_{z^{\alpha}}F^{(1)}\, . \label{eq:entries_at_0}
\end{alignat}
The potentially dangerous term $\bar{z}_{\mathrm{cf}}\,\partial_{z_{\mathrm{cf}}}^{2}F$ in the numerator \eqref{eq:dKcf_num} vanishes at the conifold locus because the prefactor $\bar{z}_{\mathrm{cf}} \to 0$ kills the logarithmic divergence ($\bar{z}_{\mathrm{cf}}\ln z_{\mathrm{cf}}\to 0$). Therefore the numerator is finite
\begin{equation}\label{eq:dKcf_num0}
    \bigl\langle \partial_{z_{\mathrm{cf}}}\bm{\Pi},\;\bar{\bm{\Pi}}\bigr\rangle\Big|_{z_{\mathrm{cf}}=0}
    =
    F^{(1)} - z^{\alpha}\,\partial_{z^{\alpha}}F^{(1)}
    + \bar{z}^{\alpha}\,\partial_{z^{\alpha}}F^{(1)}
    - \overline{F^{(1)}}\, .
\end{equation}
The denominator $\langle \bm{\Pi},\bar{\bm{\Pi}}\rangle|_{z_{\mathrm{cf}}=0}$ is determined entirely by the bulk data:
\begin{equation}\label{eq:dKcf_den0}
    \bigl\langle \bm{\Pi},\;\bar{\bm{\Pi}}\bigr\rangle\Big|_{z_{\mathrm{cf}}=0}
    =
    \bigl(\mathcal{F}_{0}-\bar{\mathcal{F}}_{0}\bigr)\big|_{z_{\mathrm{cf}}=0}
    + \bar{z}^{\alpha}\,\partial_{z^{\alpha}}F_{\mathrm{LCS}}
    - z^{\alpha}\,\overline{\partial_{z^{\alpha}}F_{\mathrm{LCS}}}\, ,
\end{equation}
where due to \eqref{eq:DefF0CompConiLCS}
\begin{equation}
\mathcal{F}_{0}|_{z_{\mathrm{cf}}=0} = 2F_{\mathrm{LCS}}-z^{\alpha}\partial_{z^{\alpha}}F_{\mathrm{LCS}} - \dfrac{2n_{\mathrm{cf}}\hat{\zeta}(3)}{(2\pi\I)^{3}}\, .
\end{equation}
Both \eqref{eq:dKcf_num0} and \eqref{eq:dKcf_den0} are manifestly finite and generically nonzero. Hence
\begin{equation}\label{eq:dKcf_LO}
    \partial_{z_{\mathrm{cf}}} K\big|_{z_{\mathrm{cf}}=0}
    =
    -\,\frac{F^{(1)} - \overline{F^{(1)}}
             - z^{\alpha}\,\partial_{z^{\alpha}}F^{(1)}
             + \bar{z}^{\alpha}\,\partial_{z^{\alpha}}F^{(1)}}
            {\bigl\langle \bm{\Pi},\;\bar{\bm{\Pi}}\bigr\rangle\big|_{0}}
    =\mathcal{O}(1)\, .
\end{equation}

\subsection{Details of the conifold reduction}
\label{app:integrating-out-conifold}

This appendix makes precise the two reductions used in
\S\ref{sec:catalogue-integrating-out}. The first substitutes the analytic coni-LCS profile for the conifold modulus into the full effective theory and derives the reduced EFT for the light directions.
The second eliminates the two real conifold fluctuations directly at a numerical stationary point through a Schur complement. These procedures agree at quadratic order when the substituted profile solves the exact heavy-field equations at the same stationary point which, as we argue in \S\ref{sec:catalogue-integrating-out}, is typically an excellent approximation for our solutions.

Throughout, we use the real coordinates introduced in
\eqref{eq:catalogue-field-space-split},
\begin{equation}
\label{eq:app-heavy-light-coordinates}
    x^M
    =
    \bigl(
        x_{\mathrm{cf}}^m,
        y^\mu
    \bigr)\, ,
\end{equation}
where $m,n=1,2$ label the real and imaginary parts of
$z_{\mathrm{cf}}$, while $\mu,\nu$ label the remaining bulk complex structure moduli and the axio-dilaton.

\paragraph{Reduction along a field-dependent profile.}

Consider a local conifold profile
\begin{equation}
\label{eq:app-heavy-profile}
    x_{\mathrm{cf}}^m
    =
    \widehat{x}_{\mathrm{cf}}^{\,m}
    \bigl(
        y;
        \bm{f},\bm{h}
    \bigr)\, .
\end{equation}
For the analytic route, this profile is given by the real and imaginary parts of
$\langle z_{\mathrm{cf}}\rangle_{\mathrm{lin}}$ in
\eqref{eq:catalogue-zcf-linear-profile}, that is,
\begin{equation}
\label{eq:app-linear-profile}
    \widehat{x}_{\mathrm{cf}}^{\,m}
    \bigl(
        y;
        \bm{f},\bm{h}
    \bigr)
    =
    \left\langle
        x_{\mathrm{cf}}^m
    \right\rangle_{\mathrm{lin}}
    \bigl(
        y;
        \bm{f},\bm{h}
    \bigr)\, .
\end{equation}
The profile defines an embedding of the reduced field space into the full one,
\begin{equation}
\label{eq:app-reduced-field-embedding}
    \widehat{x}^{\,M}(y)
    =
    \bigl(
        \widehat{x}_{\mathrm{cf}}^{\,m}(y),
        y^\mu
    \bigr)\, ,
\end{equation}
with tangent map
\begin{equation}
\label{eq:app-embedding-matrix}
    \mathcal{E}^{M}{}_{\mu}
    \coloneqq
    \frac{
        \partial\widehat{x}^{\,M}(y)
    }{
        \partial y^\mu
    }
    =
    \begin{pmatrix}
        \partial_\mu
        \widehat{x}_{\mathrm{cf}}^{\,m}
        \\[0.3em]
        \delta^\nu{}_\mu
    \end{pmatrix}\, .
\end{equation}
Let $\mathcal{G}_{MN}$ denote the real field space metric of the full EFT. The metric inherited by the fields $y^{\mu}$ is its pullback,
\begin{equation}
\label{eq:app-reduced-metric-pullback}
    \mathcal{G}^{\mathrm{red}}_{\mu\nu}
    =
    \mathcal{E}_{\mu}{}^{M}\,
    \mathcal{G}_{MN}\,
    \mathcal{E}^{N}{}_{\nu}\, ,
\end{equation}
where the full metric is evaluated on
\eqref{eq:app-heavy-profile}.
When expanded, the terms other than $\mathcal{G}_{\mu\nu}$ describe the displacement of the conifold modulus induced by variations of the retained fields. The reduced metric is therefore not, in general, the light block
$\mathcal{G}_{\mu\nu}$ of the full metric.

For the linearised profile, the reduced scalar potential is
\begin{equation}
\label{eq:app-Vred-linear}
    V_{\mathrm{red}}^{\mathrm{lin}}(y)
    =
    V\left(
        \left\langle
            x_{\mathrm{cf}}^m
        \right\rangle_{\mathrm{lin}}(y),
        y
    \right)\, .
\end{equation}
At a stationary point of the full potential, the Hessian along the embedded field space is
\begin{equation}
\label{eq:app-profile-Hessian}
    \mathcal{H}^{\mathrm{lin}}_{\mu\nu}
    =
    \mathcal{E}^{M}{}_{\mu}\,
    \mathcal{H}_{MN}\,
    \mathcal{E}^{N}{}_{\nu}\, ,
\end{equation}
where
$\mathcal{H}_{MN}=\nabla_M\partial_N V$ is the real covariant Hessian.
Away from a stationary point, differentiating
\eqref{eq:app-Vred-linear} also produces a term proportional to
$\partial_MV$ and to the second derivative of the embedding. The automatic-differentiation route retains this term automatically.

This is particularly useful in the coni-LCS limit. The profile
$\langle z_{\mathrm{cf}}\rangle_{\mathrm{lin}}$ in \eqref{eq:zcf_corrected} is an exponential function of the bulk moduli and the fluxes. Differentiating the substituted potential by hand would therefore require a lengthy set of mixed chain-rule terms. In \texttt{jaxvacua}, the reduced potential, metric, and Hessian are obtained by automatic differentiation of the implemented composite functions~\cite{Schachner:2026jaxvacua}. The derivative kernels are compatible with just-in-time compilation, and the same functions can be evaluated for different catalogue entries without rederiving model-specific formulae.

\paragraph{Schur complement at a numerical vacuum.}
The field-dependent reduction described above starts from a specified analytic profile for the conifold modulus which can be hard coded. We now construct a well-known complementary reduction directly from the complete numerical vacuum. Its purpose is to determine, without using the analytic expression \eqref{eq:zcf_corrected}, how the two real conifold components respond to infinitesimal fluctuations of the light fields. Eliminating this response gives the exact light-sector curvature of the scalar potential at quadratic order and provides the reference against which the analytic reduction from above is compared.

Let
\begin{equation}
\label{eq:app-vacuum-point}
    x_0^M
    =
    \bigl(
        x_{\mathrm{cf},0}^m,
        y_0^\mu
    \bigr)
\end{equation}
be a stationary point of the full scalar potential. The real covariant Hessian evaluated at this point is
\begin{equation}
\label{eq:app-real-covariant-Hessian}
    \mathcal{H}_{MN}
    =
    \left.
        \nabla_M\partial_N V
    \right|_{x=x_0} \, ,\qquad \mathcal{H}
    =
    \begin{pmatrix}
        \mathcal{H}_{mn}
        &
        \mathcal{H}_{m\nu}
        \\[0.3em]
        \mathcal{H}_{\mu n}
        &
        \mathcal{H}_{\mu\nu}
    \end{pmatrix}\, .
\end{equation}
Since $\partial_MV=0$ at the stationary point, the connection term in
$\nabla_M\partial_NV$ vanishes. The covariant Hessian therefore agrees at
$x_0$ with the ordinary matrix of second derivatives in the chosen real coordinates.
The quadratic change of the scalar potential for fluctuations $(\delta x_{\mathrm{cf}},\delta y)$ around $x_{0}$ is
\begin{equation}
\label{eq:app-quadratic-potential}
    \delta V
    =
    \frac{1}{2}
    \begin{pmatrix}
        \delta x_{\mathrm{cf}}\\
        \delta y
    \end{pmatrix}^{\mathsf T}
    \begin{pmatrix}
        \mathcal{H}_{mn}
        &
        \mathcal{H}_{m\nu}
        \\[0.3em]
        \mathcal{H}_{\mu n}
        &
        \mathcal{H}_{\mu\nu}
    \end{pmatrix}
    \begin{pmatrix}
        \delta x_{\mathrm{cf}}\\
        \delta y
    \end{pmatrix}\, .
\end{equation}
To integrate out the conifold fluctuations at this order, we extremise
\eqref{eq:app-quadratic-potential} with respect to
$\delta x_{\mathrm{cf}}^m$ while keeping the fluctuations
$\delta y^\mu$ fixed. This gives the linearised heavy-field equation
\begin{equation}
\label{eq:app-linearised-heavy-equation}
    \mathcal{H}_{mn}\,
    \delta x_{\mathrm{cf}}^n
    +
    \mathcal{H}_{m\nu}\,
    \delta y^\nu
    =
    0\, .
\end{equation}
Assuming that $\mathcal{H}_{mn}$ is invertible,\footnote{If $\mathcal{H}_{mn}$ is singular, the conifold equations do not determine a unique local response and this reduction is not defined. } the induced conifold displacement is
\begin{equation}
\label{eq:app-heavy-response}
    \delta x_{\mathrm{cf}}^m
    =
    -\mathcal{H}^{mn}\,
    \mathcal{H}_{n\nu}\,
    \delta y^\nu\, .
\end{equation}
Substituting \eqref{eq:app-heavy-response} into
\eqref{eq:app-quadratic-potential} gives
\begin{equation}
\label{eq:app-Schur}
    \mathcal{H}^{\mathrm{Schur}}_{\mu\nu}
    =
    \mathcal{H}_{\mu\nu}
    -
    \mathcal{H}_{\mu m}\,
    \mathcal{H}^{mn}\,
    \mathcal{H}_{n\nu}\, .
\end{equation}
The second term is the back-reaction of the conifold modulus on the bulk fields $y^{\mu}$. Retaining only $\mathcal{H}_{\mu\nu}$ would instead freeze the conifold coordinate and would omit this response. Equation~\eqref{eq:app-Schur} is therefore the exact Hessian of the locally reduced potential at quadratic order around the numerical vacuum. In the implementation, the required linear systems can be solved directly using the real $2\times2$ conifold block $\mathcal{H}_{mn}$.

The Schur-complement Hessian determines the reduced curvature of the potential, but it does not yet determine the physical masses. The kinetic terms must be restricted to the same subspace on which the conifold modulus has been eliminated.
To achieve this,
suppose that \eqref{eq:app-heavy-profile} is an exact local solution of the heavy stationarity equations,
$\partial V/\partial x_{\mathrm{cf}}^m=0$, for fixed fluxes. Differentiating these equations with respect to $y^\mu$ and evaluating the result at the vacuum gives, by the implicit-function theorem,
\begin{equation}
\label{eq:app-profile-derivative}
    \left.
        \frac{
            \partial
            \widehat{x}_{\mathrm{cf}}^{\,m}
        }{
            \partial y^\mu
        }
    \right|_{x=x_0}
    =
    \mathcal{R}^{m}{}_{\mu}
\end{equation}
in terms of
\begin{equation}
\label{eq:app-response-matrix}
    \mathcal{R}^{m}{}_{\mu}
    \coloneqq - \mathcal{H}^{mn}\,  \mathcal{H}_{n\mu}\, .
\end{equation}
Thus the derivative of the exact heavy-field profile is precisely the response already obtained from the quadratic equations.
The vectors
$\bigl(\mathcal{R}^{m}{}_{\mu},\delta^\nu{}_\mu\bigr)$
span the tangent space to the reduced field manifold at the numerical vacuum. Pulling back the full field space metric along these tangent vectors, or equivalently inserting \eqref{eq:app-response-matrix} into
\eqref{eq:app-reduced-metric-pullback}, gives
\begin{align}
\label{eq:app-Schur-metric}
    \mathcal{G}^{\mathrm{Schur}}_{\mu\nu}
    &=
    \mathcal{G}_{\mu\nu}
    +
    \mathcal{G}_{\mu n}\,
    \mathcal{R}^{n}{}_{\nu}
    +
    \mathcal{R}^{m}{}_{\mu}\,
    \mathcal{G}_{m\nu}
    +
    \mathcal{R}^{m}{}_{\mu}\,
    \mathcal{G}_{mn}\,
    \mathcal{R}^{n}{}_{\nu}\, .
\end{align}
The additional terms in
\eqref{eq:app-Schur-metric} account for the kinetic energy associated with the displacement of the conifold modulus when the $y^{\mu}$ vary. Using only the block $\mathcal{G}_{\mu\nu}$ would correspond to the frozen approximation and would not, in general, give the correct canonically normalised light spectrum.
The mass-squared eigenvalues of the reduced theory are obtained from the symmetric generalised eigenvalue problem
\begin{equation}
\label{eq:app-generalised-eigenproblem}
    \mathcal{H}^{\mathrm{Schur}}_{\mu\nu}\,
    v^\nu
    =
    m^2\,
    \mathcal{G}^{\mathrm{Schur}}_{\mu\nu}\,
    v^\nu\, .
\end{equation}
These eigenvalues approximate the light spectrum of the full system when the conifold modes decouple.

For an exact heavy-field profile, the tangent-space Hessian
\eqref{eq:app-profile-Hessian} reduces algebraically to the Schur complement
\eqref{eq:app-Schur}. The profile and Schur constructions are therefore two equivalent descriptions of the same local quadratic reduction when they are based on the same exact solution of the heavy equations.
In the present work, however, the analytic route uses the linearised coni-LCS profile
\eqref{eq:catalogue-zcf-linear-profile}, whereas the Schur route determines the response directly from the full numerical Hessian. Comparing the two spectra consequently tests whether the analytic profile reproduces not only the vacuum value of $z_{\mathrm{cf}}$, but also its local variation with the bulk moduli and the axio-dilaton. Any discrepancy must be interpreted together with the truncation error of the coni-LCS profile and the numerical conditioning of the metric and Hessian.

\paragraph{Implementation in \texttt{jaxvacua} and regime of validity.}
The reduction described above is implemented in \texttt{jaxvacua} through the \texttt{ConifoldFreezer} class~\cite{Schachner:2026jaxvacua}. Given the bulk complex structure moduli, the axio-dilaton, and an integral flux vector, the class evaluates the analytic profile \eqref{eq:catalogue-zcf-linear-profile}, reconstructs the complete field configuration, and exposes the corresponding reduced potential, K\"ahler metric, Hessian, and light-field mass spectrum.
Within this class, the Hessian for the light directions can be computed using different reductions. The option
\texttt{reduction="autodiff"} differentiates the substituted potential
\eqref{eq:app-Vred-linear} through the field-dependent conifold solution. The option
\texttt{reduction="tangent"} instead contracts the full Hessian with the first-order tangent to the same on-shell profile; at a stationary point it agrees with the automatic-differentiation result for that profile, while avoiding a second-order differentiation through the heavy-field solve. The option
\texttt{reduction="schur"} evaluates the quadratic elimination
\eqref{eq:app-Schur}. For a certified numerical vacuum, the full stationary point is supplied explicitly so that the Schur complement is formed at the numerical solution rather than at the approximate analytic reconstruction. Finally,
\texttt{reduction="frozen"} retains only the light block of the Hessian and omits the response of the conifold modulus; it is included as a diagnostic of heavy--light mixing, not as the preferred reduced theory.
The physical light masses are obtained from the generalised eigenvalue problem
\eqref{eq:app-generalised-eigenproblem}, using the reduced Hessian together with the pullback metric.

\section{Mirror quintic conventions}
\label{app:mirror quintic-basis}

This appendix fixes the integral periods, and conventions used for the benchmark in \S\ref{sec:mirror quintic-staircase}. The derivation is included because two independent transcription issues in the historical sources \cite{Denef:2001xn,Danielsson:2006xw,Chialva:2007sv} otherwise lead to a different flux background and prevent reproduction of the series of flux vacua.

Following \cite{Denef:2001xn,Danielsson:2006xw}, we use
\begin{equation}
\label{eq:quintic-algebraic-coordinate}
    u=\psi^{-5}\, ,
\end{equation}
with the LCS point at $u=0$ and the conifold at $u=1$.  Let
$U=(U_0,U_1,U_2,U_3)^{\mathsf T}$ denote the basis of
\cite{Denef:2001xn}.  The integral periods are ordered by their Type~IIA
D-brane charges,
\begin{equation}
\label{eq:quintic-D-brane-period-vector}
    \bm{\Pi}_{\mathrm D}
    =
    \begin{pmatrix}
        \Pi_{\mathrm{D6}}\\
        \Pi_{\mathrm{D4}}\\
        \Pi_{\mathrm{D2}}\\
        \Pi_{\mathrm{D0}}
    \end{pmatrix}\, .
\end{equation}
The intersection form in this ordering is
\begin{equation}
    \label{eq:quintic-D-brane-intersection-form}
    Q_{\mathrm D}
    =
    \begin{pmatrix}
        0&0&0&-1\\
        0&0&1&0\\
        0&-1&0&0\\
        1&0&0&0
    \end{pmatrix}\, .
\end{equation}
The relationship between $U$ and $\bm{\Pi}_{D}$ is established by \cite{Chialva:2007sv} 
\begin{equation}
    \bm{\Pi}_{\mathrm D}=L_3U\, ,
    \qquad
    L_3=
    \begin{pmatrix}
        0&5&0&5\\
        0&3&-5&0\\
        0&-1&0&0\\
        1&0&0&0
    \end{pmatrix} .
    \label{eq:quintic-L1-L3-period-matrices}
\end{equation}

In the intended D-brane frame the LCS and conifold monodromies are
\begin{equation}
\label{eq:quintic-original-monodromies}
    T_{\mathrm{LCS}}^{\mathrm D}
    =
    \begin{pmatrix}
        1&1&3&-5\\
        0&1&-5&-8\\
        0&0&1&1\\
        0&0&0&1
    \end{pmatrix}\, ,
    \qquad
    T_{\mathrm C}^{\mathrm D}
    =
    \begin{pmatrix}
        1&0&0&0\\
        0&1&0&0\\
        0&0&1&0\\
        1&0&0&1
    \end{pmatrix} .
\end{equation}
Both matrices are integral and preserve $Q_{\mathrm D}$.  The conifold
matrix sends
$\Pi_{\mathrm{D0}}\mapsto
\Pi_{\mathrm{D0}}+\Pi_{\mathrm{D6}}$, so
$\Pi_{\mathrm{D6}}$ is the vanishing period.

The standard period ordering used in this paper is
\begin{equation}
\label{eq:quintic-JAXVacua-period-vector}
    \bm{\Pi}_{\mathrm J}
    =
    \begin{pmatrix}
        \mathcal F_0\\ \mathcal F_1\\ X^0\\ X^1
    \end{pmatrix}\, ,
    \qquad
    \Sigma=
    \begin{pmatrix}
        0&0&1&0\\
        0&0&0&1\\
        -1&0&0&0\\
        0&-1&0&0
    \end{pmatrix} .
\end{equation}
Matching the intended LCS asymptotics gives
\begin{equation}
\label{eq:quintic-LCS-basis-map}
    \bm{\Pi}_{\mathrm J}=S_{\mathrm{LCS}}\bm{\Pi}_{\mathrm D}\, ,
    \qquad
    S_{\mathrm{LCS}}
    =
    \begin{pmatrix}
        -1&0&0&0\\
        0&1&8&0\\
        0&0&0&1\\
        0&0&1&0
    \end{pmatrix}\, .
\end{equation}
Equivalently,
$\mathcal F_0=-\Pi_{\mathrm{D6}}$,
$\mathcal F_1=\Pi_{\mathrm{D4}}+8\Pi_{\mathrm{D2}}$,
$X^0=\Pi_{\mathrm{D0}}$, and $X^1=\Pi_{\mathrm{D2}}$. 
The shift by
$8\Pi_{\mathrm{D2}}$ accounts for the quadratic representative of the
prepotential of \S\ref{sec:background}.
Exact arithmetic gives
\begin{equation}
    S_{\mathrm{LCS}} Q_{\mathrm D}S_{\mathrm{LCS}}^{\mathsf T}
    =\Sigma\, .
    \label{eq:quintic-LCS-symplectic-check}
\end{equation}
The corresponding LCS matrix is
\begin{equation}
\label{eq:quintic-LCS-monodromy-JAXVacua}
    T_{\mathrm{LCS}}^{\mathrm J}
    =S_{\mathrm{LCS}}T_{\mathrm{LCS}}^{\mathrm D}
     S_{\mathrm{LCS}}^{-1}
    =
    \begin{pmatrix}
        1&-1&5&5\\
        0&1&0&-5\\
        0&0&1&0\\
        0&0&1&1
    \end{pmatrix} .
\end{equation}

To align the vanishing period with a lower component, we further set
\begin{equation}
\label{eq:quintic-conifold-frame-map}
    \bm{\Pi}_{\mathrm{cf}}=R_{\mathrm{cf}}\bm{\Pi}_{\mathrm J}\, ,
    \qquad
    R_{\mathrm{cf}}
    =
    \begin{pmatrix}
        0&1&0&0\\
        0&0&1&0\\
        0&0&0&1\\
        -1&0&0&0
    \end{pmatrix} .
\end{equation}
Thus
\begin{equation}
\label{eq:quintic-combined-basis-map}
    \bm{\Pi}_{\mathrm{cf}}=S_{\mathrm{cf}}\bm{\Pi}_{\mathrm D}\, ,
    \qquad
    S_{\mathrm{cf}}=R_{\mathrm{cf}}S_{\mathrm{LCS}}
    =
    \begin{pmatrix}
        0&1&8&0\\
        0&0&0&1\\
        0&0&1&0\\
        1&0&0&0
    \end{pmatrix}\, ,
\end{equation}
with
\begin{equation}
    S_{\mathrm{cf}}Q_{\mathrm D}S_{\mathrm{cf}}^{\mathsf T}=\Sigma\, .
    \label{eq:quintic-conifold-frame-symplectic-check}
\end{equation}
In this frame
\begin{equation}
\label{eq:quintic-conifold-monodromy-aligned}
    T_{\mathrm C}^{\mathrm{cf}}
    =S_{\mathrm{cf}}T_{\mathrm C}^{\mathrm D}S_{\mathrm{cf}}^{-1}
    =
    \begin{pmatrix}
        1&0&0&0\\
        0&1&0&1\\
        0&0&1&0\\
        0&0&0&1
    \end{pmatrix}\, ,
\end{equation}
so the vanishing period is
$X_{\mathrm{cf}}^1=\Pi_{\mathrm{D6}}$.  Away from zeros of
$X_{\mathrm{cf}}^0=\Pi_{\mathrm{D2}}$, the local conifold coordinate may be
chosen as
\begin{equation}
\label{eq:quintic-local-conifold-coordinate}
    z_{\mathrm{cf}}
    =\frac{X_{\mathrm{cf}}^1}{X_{\mathrm{cf}}^0}
    =\frac{\Pi_{\mathrm{D6}}}{\Pi_{\mathrm{D2}}}\, .
\end{equation}
It vanishes linearly at $u=1$.  This local coordinate should not be confused
with the global algebraic coordinate $u$.

In the normalisation of \eqref{eq:WGVW}, the flux
contraction of \cite{Danielsson:2006xw} reads
\begin{equation}
	W= \sqrt{\tfrac{2}{\pi}}\,(\bm{F}_{\mathrm D}-\tau \bm{H}_{\mathrm D})^{\mathsf T}\bm{\Pi}_{\mathrm D}\, ,
\end{equation}
with $\bm{\Pi}_{\mathrm D}$ defined in \eqref{eq:quintic-L1-L3-period-matrices},
whereas in our basis
\begin{equation}
	W=\sqrt{\tfrac{2}{\pi}}\,(\bm{f}-\tau\bm{h})^{\mathsf T} \Sigma\bm{\Pi}\, .
\end{equation}
The conifold-frame
map is therefore
\begin{equation}
\label{eq:quintic-flux-map-conifold-frame}
    \bm{f}_{\mathrm{cf}}=A_{\mathrm{cf}}\bm{F}_{\mathrm D}\, ,
    \qquad
    \bm{h}_{\mathrm{cf}}=A_{\mathrm{cf}}\bm{H}_{\mathrm D}\, ,
    \qquad
    A_{\mathrm{cf}}=\Sigma S_{\mathrm{cf}}^{-\mathsf T}\, ,
\end{equation}
where
\begin{equation}
\label{eq:quintic-flux-map-conifold-matrix}
    A_{\mathrm{cf}}
    =
    \begin{pmatrix}
        0&-8&1&0\\
        1&0&0&0\\
        0&-1&0&0\\
        0&0&0&-1
    \end{pmatrix}\, ,
    \qquad
    A_{\mathrm{cf}}^{\mathsf T}
    \Sigma A_{\mathrm{cf}}=Q_{\mathrm D}\, .
\end{equation}
For $\bm{F}_{\mathrm D}=(F_1,F_2,F_3,F_4)^{\mathsf T}$ this gives
\begin{equation}
\label{eq:quintic-flux-map-conifold-components}
    \bm{f}_{\mathrm{cf}}
    =
    \bigl(F_3-8F_2,\,F_1,\,-F_2,\,-F_4\bigr)^{\mathsf T}\, ,
\end{equation}
and likewise for $\bm{H}_{\mathrm D}$.

The fluxes actually
used in the computation of \cite{Danielsson:2006xw} read
\begin{equation}
\label{eq:quintic-original-reference-fluxes}
    \bm{F}_{\mathrm D,0}=(2,9,-7,1)^{\mathsf T}\, ,
    \qquad \bm{H}_{\mathrm D,0}=(1,0,8,0)^{\mathsf T}\, .
\end{equation}
They map to
\begin{equation}
\label{eq:quintic-reference-fluxes-conifold-frame}
    \bm{f}_{\mathrm{cf},0}=(-79,2,-9,-1)^{\mathsf T}
    \, ,
    \qquad
    \bm{h}_{\mathrm{cf},0}=(8,1,0,0)^{\mathsf T}
    \, ,
\end{equation}
and hence $N_{\mathrm{flux}}=73$.
On a reference period chart, inverse conifold monodromy gives
\begin{equation}
\label{eq:quintic-sheet-fluxes}
\overline{\bm{F}}_{\mathrm D,n}
 =\left[(T_{\mathrm C}^{\mathrm D})^{-n}\right]^{\mathsf T}
  \bm{F}_{\mathrm D,0}
 =(2-n,9,-7,1)^{\mathsf T}\, ,
\qquad
\overline{\bm{H}}_{\mathrm D,n}=\bm{H}_{\mathrm D,0}\, .
\end{equation}
In particular,
\begin{equation}
\label{eq:quintic-first-adjacent-flux}
    \overline{\bm{F}}_{\mathrm D,1}=(1,9,-7,1)^{\mathsf T}\, ,
\end{equation}
which is exactly the first inverse-conifold step encoded in the source. 

The Meijer implementation is piecewise across the positive-real LCS cut.
A root evaluated in chart $m$ must instead use
\begin{equation}
    \bm{F}_{\mathrm D,n,m}
    =\left [\left(T_{\mathrm{LCS}}^{\mathrm D}\right)^m\right ]^{\mathsf T}\overline{\bm{F}}_{\mathrm D,n}\, ,
    \qquad
    \bm{H}_{\mathrm D,n,m}
    =\left [\left(T_{\mathrm{LCS}}^{\mathrm D}\right)^m\right ]^{\mathsf T}\overline{\bm{H}}_{\mathrm D,n}\, .
    \label{eq:quintic-sheet-chart-fluxes}
\end{equation}
The certified roots use
\begin{equation}
    m(n)=
    \begin{cases}
        -1, & n=3\, ,\\
        1, & n=10,\ldots,14,17,18\, ,\\
        2, & n=15,16\, ,\\
        0, & \text{otherwise.}
    \end{cases}
    \label{eq:quintic-certified-chart-index}
\end{equation}
The factors of $T_{\mathrm{LCS}}^{\mathrm D}$ in
\eqref{eq:quintic-sheet-chart-fluxes} only glue local expressions for one
sheet.  They must not be counted as additional LCS monodromies of the
physical flux background.  Every operation in
\eqref{eq:quintic-sheet-fluxes} and
\eqref{eq:quintic-sheet-chart-fluxes} is symplectic, so $N_{\mathrm{flux}}=73$
on every certified chart.

\section{Additional monodromy examples}\label{app:mono}

\begin{figure}[t!]
    \centering
    \includegraphics[width=0.99\linewidth]{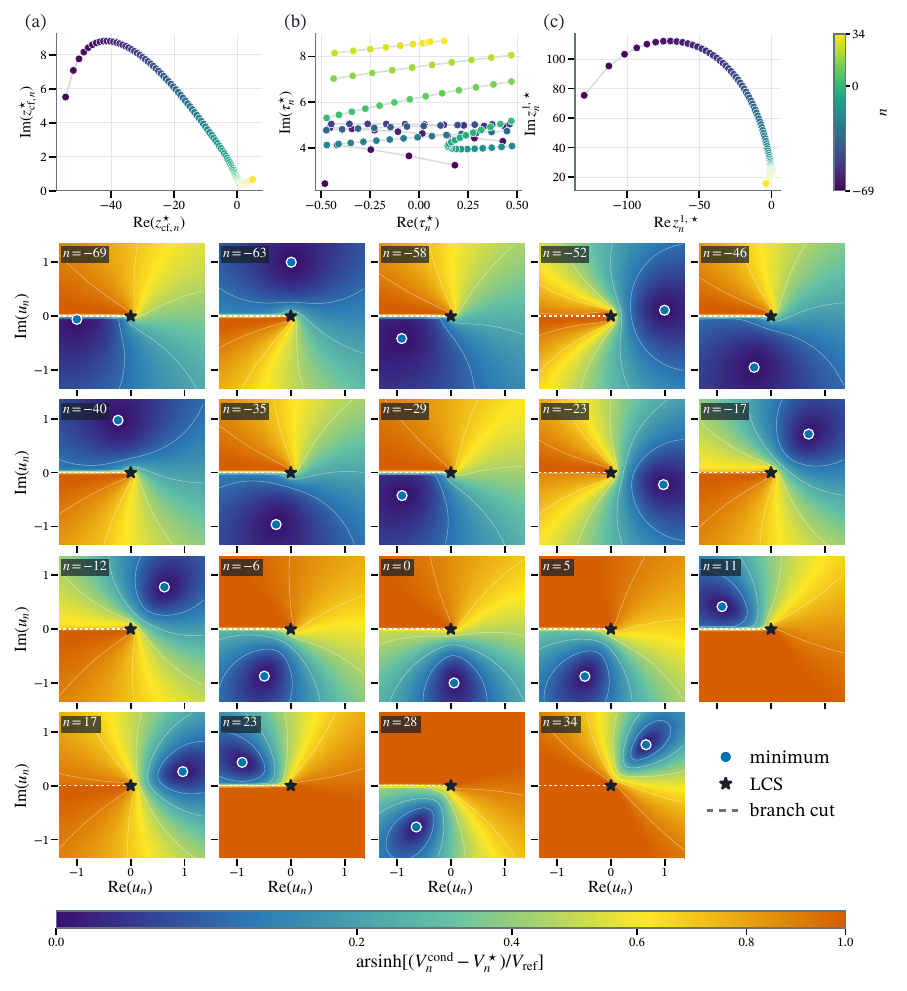}
    \caption{
        A chain of $104$ consecutive minima with $n=-69,\ldots,34$ in the
        model $(h^{1,1},h^{2,1};ks,tri,cf)=(114,4;1092,0,0)$.
        The active bulk coordinate $z^1$ accumulates
        $\Delta\Theta_1=11.00$ turns.  To expose the local structure of the
        wells, the potential contrast in the lower panels is rescaled using
        the robust range of each sheet; the colours therefore should not be
        compared as absolute potential differences between sheets.
    }
    \label{fig:atlasA}
\end{figure}

\begin{figure}[t!]
    \centering
    \includegraphics[width=0.99\linewidth]{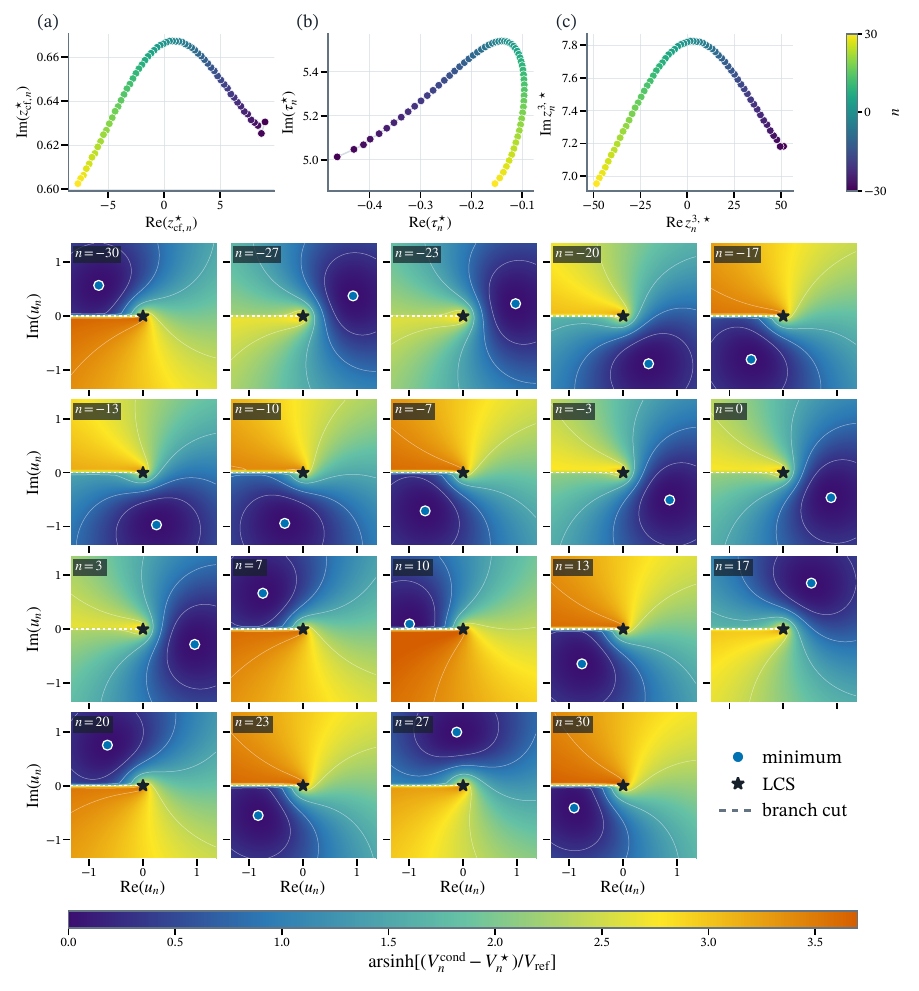}
    \caption{
        A chain of $61$ consecutive minima with $n=-30,\ldots,30$ in the
        model $(h^{1,1},h^{2,1};ks,tri,cf)=(201,5;4979,1,0)$.
        The active bulk coordinate $z^3$ accumulates
        $\Delta\Theta_3=20.16$ turns, giving the largest winding span in the
        audited sample.  The accompanying motion of $z_{\rm cf}$ and $\tau$
        demonstrates the backreaction of the remaining fields along the
        chain.
    }
    \label{fig:atlasC}
\end{figure}

\begin{figure}[t!]
    \centering
    \includegraphics[width=0.99\linewidth]{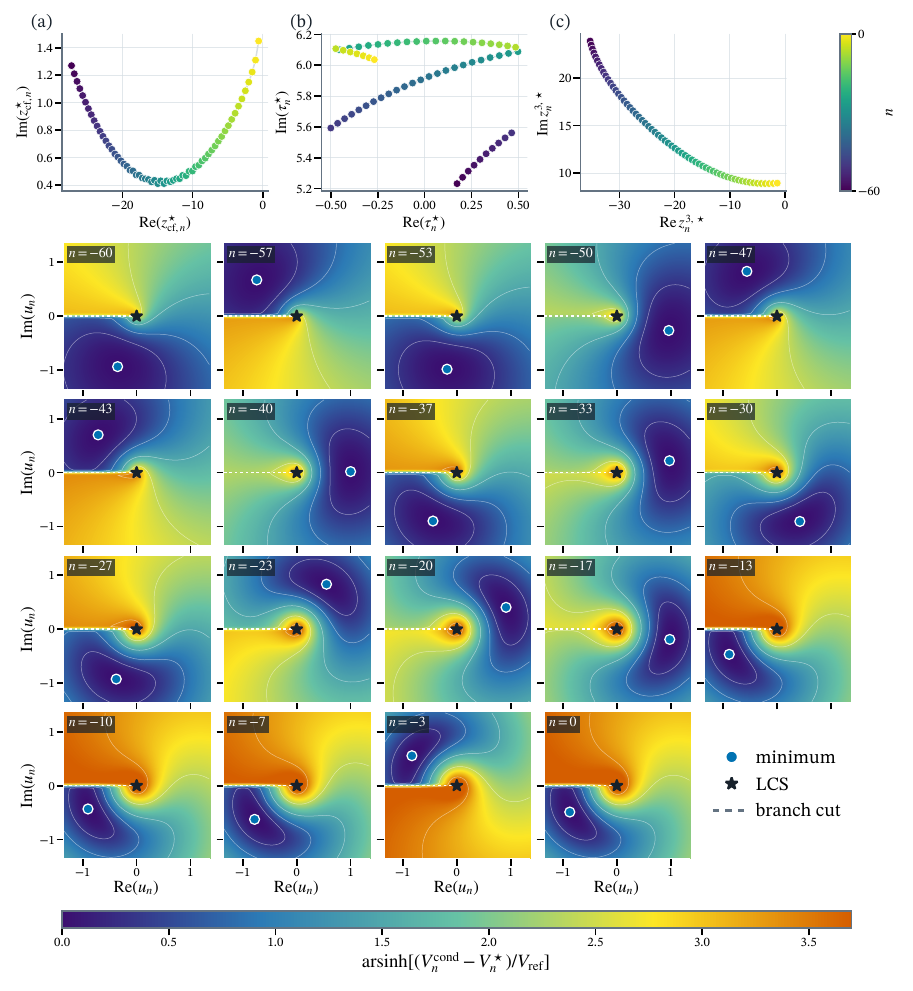}
    \caption{
        An independent chain of $61$ consecutive minima with
        $n=-60,\ldots,0$ in the model
        $(h^{1,1},h^{2,1};ks,tri,cf)=(201,5;4979,1,0)$.
        Here the active bulk coordinate $z^3$ accumulates
        $\Delta\Theta_3=5.32$ turns.  Although this chain belongs to the same
        geometry as Fig.~\ref{fig:atlasC}, it occupies a distinct integral
        flux orbit and contains no repeated fundamental-domain vacua.
    }
    \label{fig:atlasD}
\end{figure}

This appendix presents three additional long, non-arithmetic chains of
supersymmetric minima from Tab.~\ref{tab:conilcs-lcs-winding-inventory}.  In each figure below
Figs.~\ref{fig:atlasA},
\ref{fig:atlasC}, and
\ref{fig:atlasD},
the upper panels show
the evolution of the conifold modulus, the axio-dilaton, and the active bulk
modulus along the complete chain.  The lower panels display representative
conditional-potential slices on selected sheets, including the endpoints and
$n=0$.  The circle marks the minimum, the star denotes the LCS divisor, and the
dashed line indicates the principal-logarithm branch cut.  Each site is
certified at degrees $D=6,8,10$ and remains distinct after the joint
fundamental-domain map of the moduli and fluxes.
The colour range of each potential slice is chosen separately
to resolve the local minimum. Colours on different sheets
therefore do not represent a common potential scale.

\end{appendix}

\bibliographystyle{utphys}
\bibliography{refs}

\providecommand{\href}[2]{#2}\begingroup\raggedright\begin{thebibliography}{10}

\bibitem{Gukov:1999ya}
S.~Gukov, C.~Vafa, and E.~Witten, ``{CFT's from Calabi-Yau four folds},''
  \href{http://dx.doi.org/10.1016/S0550-3213(00)00373-4}{{\em Nucl. Phys. B}
  {\bfseries 584} (2000) 69--108},
  \href{http://arxiv.org/abs/hep-th/9906070}{{\ttfamily arXiv:hep-th/9906070}}.
  [Erratum: Nucl.Phys.B 608, 477--478 (2001)].

\bibitem{Giddings:2001yu}
S.~B. Giddings, S.~Kachru, and J.~Polchinski, ``{Hierarchies from fluxes in
  string compactifications},''
  \href{http://dx.doi.org/10.1103/PhysRevD.66.106006}{{\em Phys. Rev. D}
  {\bfseries 66} (2002) 106006},
  \href{http://arxiv.org/abs/hep-th/0105097}{{\ttfamily arXiv:hep-th/0105097}}.

\bibitem{Douglas:2006es}
M.~R. Douglas and S.~Kachru, ``{Flux compactification},''
  \href{http://dx.doi.org/10.1103/RevModPhys.79.733}{{\em Rev. Mod. Phys.}
  {\bfseries 79} (2007) 733--796},
  \href{http://arxiv.org/abs/hep-th/0610102}{{\ttfamily arXiv:hep-th/0610102}}.

\bibitem{Bousso:2000xa}
R.~Bousso and J.~Polchinski, ``{Quantization of four form fluxes and dynamical
  neutralization of the cosmological constant},''
  \href{http://dx.doi.org/10.1088/1126-6708/2000/06/006}{{\em JHEP} {\bfseries
  06} (2000) 006}, \href{http://arxiv.org/abs/hep-th/0004134}{{\ttfamily
  arXiv:hep-th/0004134}}.

\bibitem{Candelas:1989js}
P.~Candelas and X.~C. de~la Ossa, ``{Comments on Conifolds},''
  \href{http://dx.doi.org/10.1016/0550-3213(90)90577-Z}{{\em Nucl. Phys. B}
  {\bfseries 342} (1990) 246--268}.

\bibitem{Strominger:1995cz}
A.~Strominger, ``{Massless black holes and conifolds in string theory},''
  \href{http://dx.doi.org/10.1016/0550-3213(95)00287-3}{{\em Nucl. Phys. B}
  {\bfseries 451} (1995) 96--108},
  \href{http://arxiv.org/abs/hep-th/9504090}{{\ttfamily arXiv:hep-th/9504090}}.

\bibitem{Klebanov:2000hb}
I.~R. Klebanov and M.~J. Strassler, ``{Supergravity and a confining gauge
  theory: Duality cascades and chi SB resolution of naked singularities},''
  \href{http://dx.doi.org/10.1088/1126-6708/2000/08/052}{{\em JHEP} {\bfseries
  08} (2000) 052}, \href{http://arxiv.org/abs/hep-th/0007191}{{\ttfamily
  arXiv:hep-th/0007191}}.

\bibitem{Randall:1999ee}
L.~Randall and R.~Sundrum, ``{A Large mass hierarchy from a small extra
  dimension},'' \href{http://dx.doi.org/10.1103/PhysRevLett.83.3370}{{\em Phys.
  Rev. Lett.} {\bfseries 83} (1999) 3370--3373},
  \href{http://arxiv.org/abs/hep-ph/9905221}{{\ttfamily arXiv:hep-ph/9905221}}.

\bibitem{Randall:1999vf}
L.~Randall and R.~Sundrum, ``{An Alternative to compactification},''
  \href{http://dx.doi.org/10.1103/PhysRevLett.83.4690}{{\em Phys. Rev. Lett.}
  {\bfseries 83} (1999) 4690--4693},
  \href{http://arxiv.org/abs/hep-th/9906064}{{\ttfamily arXiv:hep-th/9906064}}.

\bibitem{Verlinde:1999fy}
H.~L. Verlinde, ``{Holography and compactification},''
  \href{http://dx.doi.org/10.1016/S0550-3213(00)00224-8}{{\em Nucl. Phys. B}
  {\bfseries 580} (2000) 264--274},
  \href{http://arxiv.org/abs/hep-th/9906182}{{\ttfamily arXiv:hep-th/9906182}}.

\bibitem{Douglas:2003um}
M.~R. Douglas, ``{The Statistics of string / M theory vacua},''
  \href{http://dx.doi.org/10.1088/1126-6708/2003/05/046}{{\em JHEP} {\bfseries
  05} (2003) 046}, \href{http://arxiv.org/abs/hep-th/0303194}{{\ttfamily
  arXiv:hep-th/0303194}}.

\bibitem{Ashok:2003gk}
S.~Ashok and M.~R. Douglas, ``{Counting flux vacua},''
  \href{http://dx.doi.org/10.1088/1126-6708/2004/01/060}{{\em JHEP} {\bfseries
  01} (2004) 060}, \href{http://arxiv.org/abs/hep-th/0307049}{{\ttfamily
  arXiv:hep-th/0307049}}.

\bibitem{Denef:2004ze}
F.~Denef and M.~R. Douglas, ``{Distributions of flux vacua},''
  \href{http://dx.doi.org/10.1088/1126-6708/2004/05/072}{{\em JHEP} {\bfseries
  05} (2004) 072}, \href{http://arxiv.org/abs/hep-th/0404116}{{\ttfamily
  arXiv:hep-th/0404116}}.

\bibitem{Giryavets:2003vd}
A.~Giryavets, S.~Kachru, P.~K. Tripathy, and S.~P. Trivedi, ``{Flux
  compactifications on Calabi-Yau threefolds},''
  \href{http://dx.doi.org/10.1088/1126-6708/2004/04/003}{{\em JHEP} {\bfseries
  04} (2004) 003}, \href{http://arxiv.org/abs/hep-th/0312104}{{\ttfamily
  arXiv:hep-th/0312104}}.

\bibitem{Giryavets:2004zr}
A.~Giryavets, S.~Kachru, and P.~K. Tripathy, ``{On the taxonomy of flux
  vacua},'' \href{http://dx.doi.org/10.1088/1126-6708/2004/08/002}{{\em JHEP}
  {\bfseries 08} (2004) 002},
  \href{http://arxiv.org/abs/hep-th/0404243}{{\ttfamily arXiv:hep-th/0404243}}.

\bibitem{Conlon:2004ds}
J.~P. Conlon and F.~Quevedo, ``{On the explicit construction and statistics of
  Calabi-Yau flux vacua},''
  \href{http://dx.doi.org/10.1088/1126-6708/2004/10/039}{{\em JHEP} {\bfseries
  10} (2004) 039}, \href{http://arxiv.org/abs/hep-th/0409215}{{\ttfamily
  arXiv:hep-th/0409215}}.

\bibitem{DeWolfe:2004ns}
O.~DeWolfe, A.~Giryavets, S.~Kachru, and W.~Taylor, ``{Enumerating flux vacua
  with enhanced symmetries},''
  \href{http://dx.doi.org/10.1088/1126-6708/2005/02/037}{{\em JHEP} {\bfseries
  02} (2005) 037}, \href{http://arxiv.org/abs/hep-th/0411061}{{\ttfamily
  arXiv:hep-th/0411061}}.

\bibitem{Eguchi:2005eh}
T.~Eguchi and Y.~Tachikawa, ``{Distribution of flux vacua around singular
  points in Calabi-Yau moduli space},''
  \href{http://dx.doi.org/10.1088/1126-6708/2006/01/100}{{\em JHEP} {\bfseries
  01} (2006) 100}, \href{http://arxiv.org/abs/hep-th/0510061}{{\ttfamily
  arXiv:hep-th/0510061}}.

\bibitem{Demirtas:2020ffz}
M.~Demirtas, M.~Kim, L.~McAllister, and J.~Moritz, ``{Conifold Vacua with Small
  Flux Superpotential},'' \href{http://dx.doi.org/10.1002/prop.202000085}{{\em
  Fortsch. Phys.} {\bfseries 68} (2020) 2000085},
  \href{http://arxiv.org/abs/2009.03312}{{\ttfamily arXiv:2009.03312
  [hep-th]}}.

\bibitem{Alvarez-Garcia:2020pxd}
R.~{\'A}lvarez-Garc{\'\i}a, R.~Blumenhagen, M.~Brinkmann, and L.~Schlechter,
  ``{Small Flux Superpotentials for Type IIB Flux Vacua Close to a Conifold},''
  \href{http://dx.doi.org/10.1002/prop.202000088}{{\em Fortsch. Phys.}
  {\bfseries 68} (2020) 2000088},
  \href{http://arxiv.org/abs/2009.03325}{{\ttfamily arXiv:2009.03325
  [hep-th]}}.

\bibitem{Demirtas:2019sip}
M.~Demirtas, M.~Kim, L.~Mcallister, and J.~Moritz, ``{Vacua with Small Flux
  Superpotential},''
  \href{http://dx.doi.org/10.1103/PhysRevLett.124.211603}{{\em Phys. Rev.
  Lett.} {\bfseries 124} no.~21, (2020) 211603},
  \href{http://arxiv.org/abs/1912.10047}{{\ttfamily arXiv:1912.10047
  [hep-th]}}.

\bibitem{McAllister:2025qwq}
L.~McAllister and A.~Schachner, ``{TASI Lectures on de Sitter Vacua},''
\newblock 12, 2025.
\newblock \href{http://arxiv.org/abs/2512.17095}{{\ttfamily arXiv:2512.17095
  [hep-th]}}.

\bibitem{McAllister:2024lnt}
L.~McAllister, J.~Moritz, R.~Nally, and A.~Schachner, ``{Candidate de Sitter
  vacua},'' \href{http://dx.doi.org/10.1103/PhysRevD.111.086015}{{\em Phys.
  Rev. D} {\bfseries 111} no.~8, (2025) 086015},
  \href{http://arxiv.org/abs/2406.13751}{{\ttfamily arXiv:2406.13751
  [hep-th]}}.

\bibitem{Compagnin:2026pwm}
F.~Compagnin, N.~MacFadden, L.~McAllister, J.~Moritz, R.~Nally, and
  A.~Schachner, ``{A Landscape from a Polytope: One Million Candidate de Sitter
  Vacua},'' \href{http://arxiv.org/abs/2612.06295}{{\ttfamily arXiv:2612.06295
  [hep-th]}}.

\bibitem{Dubey:2023dvu}
A.~Dubey, S.~Krippendorf, and A.~Schachner, ``{JAXVacua {\textemdash} a
  framework for sampling string vacua},''
  \href{http://dx.doi.org/10.1007/JHEP12(2023)146}{{\em JHEP} {\bfseries 12}
  (2023) 146}, \href{http://arxiv.org/abs/2306.06160}{{\ttfamily
  arXiv:2306.06160 [hep-th]}}.

\bibitem{Schachner:2026stringforge}
A.~Schachner, ``{StringForge: shared database infrastructure for string
  compactification workflows},''. \emph{work in progress}.

\bibitem{Schachner:2026cydatabase}
A.~Schachner, ``{CY-Database: TDF -- Trilayer, Double Favourable Calabi--Yau
  Database}.'' \url{https://huggingface.co/datasets/aschachner/cy-database},
  2026.
\newblock Hugging Face, TDF revision \texttt{67a06a440094}.

\bibitem{milnor1968singular}
J.~Milnor, {\em Singular Points of Complex Hypersurfaces}.
\newblock No.~61 in Annals of Mathematics Studies. Princeton University Press,
  Princeton, N.J., 1968.

\bibitem{Clemens1977}
C.~H. Clemens, ``Degeneration of k{\"a}hler manifolds,''
  \href{http://dx.doi.org/10.1215/S0012-7094-77-04410-6}{{\em Duke Mathematical
  Journal} {\bfseries 44} no.~2, (1977) 215--290}.

\bibitem{Danielsson:2006xw}
U.~H. Danielsson, N.~Johansson, and M.~Larfors, ``{The World next door: Results
  in landscape topography},''
  \href{http://dx.doi.org/10.1088/1126-6708/2007/03/080}{{\em JHEP} {\bfseries
  03} (2007) 080}, \href{http://arxiv.org/abs/hep-th/0612222}{{\ttfamily
  arXiv:hep-th/0612222}}.

\bibitem{Chialva:2007sv}
D.~Chialva, U.~H. Danielsson, N.~Johansson, M.~Larfors, and M.~Vonk,
  ``{Deforming, revolving and resolving - New paths in the string theory
  landscape},'' \href{http://dx.doi.org/10.1088/1126-6708/2008/02/016}{{\em
  JHEP} {\bfseries 02} (2008) 016},
  \href{http://arxiv.org/abs/0710.0620}{{\ttfamily arXiv:0710.0620 [hep-th]}}.

\bibitem{Johnson:2008kc}
M.~C. Johnson and M.~Larfors, ``{Field dynamics and tunneling in a flux
  landscape},'' \href{http://dx.doi.org/10.1103/PhysRevD.78.083534}{{\em Phys.
  Rev. D} {\bfseries 78} (2008) 083534},
  \href{http://arxiv.org/abs/0805.3705}{{\ttfamily arXiv:0805.3705 [hep-th]}}.

\bibitem{Ahlqvist:2010ki}
P.~Ahlqvist, B.~R. Greene, D.~Kagan, E.~A. Lim, S.~Sarangi, and I.-S. Yang,
  ``{Conifolds and Tunneling in the String Landscape},''
  \href{http://dx.doi.org/10.1007/JHEP03(2011)119}{{\em JHEP} {\bfseries 03}
  (2011) 119}, \href{http://arxiv.org/abs/1011.6588}{{\ttfamily arXiv:1011.6588
  [hep-th]}}.

\bibitem{Braun:2011av}
A.~P. Braun, N.~Johansson, M.~Larfors, and N.-O. Walliser, ``{Restrictions on
  infinite sequences of type IIB vacua},''
  \href{http://dx.doi.org/10.1007/JHEP10(2011)091}{{\em JHEP} {\bfseries 10}
  (2011) 091}, \href{http://arxiv.org/abs/1108.1394}{{\ttfamily arXiv:1108.1394
  [hep-th]}}.

\bibitem{Schachner:2026jaxvacua}
A.~Schachner, ``{Compiling string theory: the \texttt{StringJAX} project},''.
  \emph{work in progress}.

\bibitem{Grimm:2004uq}
T.~W. Grimm and J.~Louis, ``{The Effective action of N = 1 Calabi-Yau
  orientifolds},''
  \href{http://dx.doi.org/10.1016/j.nuclphysb.2004.08.005}{{\em Nucl. Phys. B}
  {\bfseries 699} (2004) 387--426},
  \href{http://arxiv.org/abs/hep-th/0403067}{{\ttfamily arXiv:hep-th/0403067}}.

\bibitem{Crino:2022zjk}
C.~Crin{\`o}, F.~Quevedo, A.~Schachner, and R.~Valandro, ``{A database of
  Calabi-Yau orientifolds and the size of D3-tadpoles},''
  \href{http://dx.doi.org/10.1007/JHEP08(2022)050}{{\em JHEP} {\bfseries 08}
  (2022) 050}, \href{http://arxiv.org/abs/2204.13115}{{\ttfamily
  arXiv:2204.13115 [hep-th]}}.

\bibitem{Douglas:2008jx}
M.~R. Douglas and G.~Torroba, ``{Kinetic terms in warped compactifications},''
  \href{http://dx.doi.org/10.1088/1126-6708/2009/05/013}{{\em JHEP} {\bfseries
  05} (2009) 013}, \href{http://arxiv.org/abs/0805.3700}{{\ttfamily
  arXiv:0805.3700 [hep-th]}}.

\bibitem{Lust:2022xoq}
S.~L{\"u}st and L.~Randall, ``{Effective Theory of Warped Compactifications and
  the Implications for KKLT},''
  \href{http://dx.doi.org/10.1002/prop.202200103}{{\em Fortsch. Phys.}
  {\bfseries 70} no.~7-8, (2022) 2200103},
  \href{http://arxiv.org/abs/2206.04708}{{\ttfamily arXiv:2206.04708
  [hep-th]}}.

\bibitem{Hebecker:2025tui}
A.~Hebecker, S.~L{\"u}st, A.~Schachner, and S.~Schreyer, ``{Effective
  potentials, warping, and implications for F-term uplifting},''
  \href{http://dx.doi.org/10.1007/JHEP05(2026)286}{{\em JHEP} {\bfseries 05}
  (2026) 286}, \href{http://arxiv.org/abs/2512.17995}{{\ttfamily
  arXiv:2512.17995 [hep-th]}}.

\bibitem{Kachru:2019dvo}
S.~Kachru, M.~Kim, L.~Mcallister, and M.~Zimet, ``{de Sitter vacua from ten
  dimensions},'' \href{http://dx.doi.org/10.1007/JHEP12(2021)111}{{\em JHEP}
  {\bfseries 12} (2021) 111}, \href{http://arxiv.org/abs/1908.04788}{{\ttfamily
  arXiv:1908.04788 [hep-th]}}.

\bibitem{Demirtas:2021nlu}
M.~Demirtas, M.~Kim, L.~McAllister, J.~Moritz, and A.~Rios-Tascon, ``{Small
  cosmological constants in string theory},''
  \href{http://dx.doi.org/10.1007/JHEP12(2021)136}{{\em JHEP} {\bfseries 12}
  (2021) 136}, \href{http://arxiv.org/abs/2107.09064}{{\ttfamily
  arXiv:2107.09064 [hep-th]}}.

\bibitem{Chauhan:2025rdj}
A.~Chauhan, M.~Cicoli, S.~Krippendorf, A.~Maharana, P.~Piantadosi, and
  A.~Schachner, ``{Deep observations of the Type IIB flux landscape},''
  \href{http://dx.doi.org/10.1007/JHEP07(2025)271}{{\em JHEP} {\bfseries 07}
  (2025) 271}, \href{http://arxiv.org/abs/2501.03984}{{\ttfamily
  arXiv:2501.03984 [hep-th]}}.

\bibitem{Hosono:1994av}
S.~Hosono, A.~Klemm, and S.~Theisen, ``{Lectures on mirror symmetry},''
  \href{http://dx.doi.org/10.1007/3-540-58453-6_13}{{\em Lect. Notes Phys.}
  {\bfseries 436} (1994) 235--280},
  \href{http://arxiv.org/abs/hep-th/9403096}{{\ttfamily arXiv:hep-th/9403096}}.

\bibitem{Candelas:1990rm}
P.~Candelas, X.~C. De~La~Ossa, P.~S. Green, and L.~Parkes, ``{A Pair of
  Calabi-Yau manifolds as an exactly soluble superconformal theory},''
  \href{http://dx.doi.org/10.1016/0550-3213(91)90292-6}{{\em Nucl. Phys. B}
  {\bfseries 359} (1991) 21--74}.

\bibitem{Ceresole:1992su}
A.~Ceresole, R.~D'Auria, S.~Ferrara, W.~Lerche, and J.~Louis, ``{Picard-Fuchs
  equations and special geometry},''
  \href{http://dx.doi.org/10.1142/S0217751X93000047}{{\em Int. J. Mod. Phys. A}
  {\bfseries 8} (1993) 79--114},
  \href{http://arxiv.org/abs/hep-th/9204035}{{\ttfamily arXiv:hep-th/9204035}}.

\bibitem{Candelas:1993dm}
P.~Candelas, X.~De~La~Ossa, A.~Font, S.~H. Katz, and D.~R. Morrison, ``{Mirror
  symmetry for two parameter models. 1.},''
  \href{http://dx.doi.org/10.1016/0550-3213(94)90322-0}{{\em Nucl. Phys. B}
  {\bfseries 416} (1994) 481--538},
  \href{http://arxiv.org/abs/hep-th/9308083}{{\ttfamily arXiv:hep-th/9308083}}.

\bibitem{Hosono:1993qy}
S.~Hosono, A.~Klemm, S.~Theisen, and S.-T. Yau, ``{Mirror symmetry, mirror map
  and applications to Calabi-Yau hypersurfaces},''
  \href{http://dx.doi.org/10.1007/BF02100589}{{\em Commun. Math. Phys.}
  {\bfseries 167} (1995) 301--350},
  \href{http://arxiv.org/abs/hep-th/9308122}{{\ttfamily arXiv:hep-th/9308122}}.

\bibitem{Demirtas:2023als}
M.~Demirtas, M.~Kim, L.~McAllister, J.~Moritz, and A.~Rios-Tascon,
  ``{Computational Mirror Symmetry},''
  \href{http://dx.doi.org/10.1007/JHEP01(2024)184}{{\em JHEP} {\bfseries 01}
  (2024) 184}, \href{http://arxiv.org/abs/2303.00757}{{\ttfamily
  arXiv:2303.00757 [hep-th]}}.

\bibitem{Antoniadis:1997eg}
I.~Antoniadis, S.~Ferrara, R.~Minasian, and K.~S. Narain, ``{R**4 couplings in
  M and type II theories on Calabi-Yau spaces},''
  \href{http://dx.doi.org/10.1016/S0550-3213(97)00572-5}{{\em Nucl. Phys. B}
  {\bfseries 507} (1997) 571--588},
  \href{http://arxiv.org/abs/hep-th/9707013}{{\ttfamily arXiv:hep-th/9707013}}.

\bibitem{Hosono:1994ax}
S.~Hosono, A.~Klemm, S.~Theisen, and S.-T. Yau, ``{Mirror symmetry, mirror map
  and applications to complete intersection Calabi-Yau spaces},''
  \href{http://dx.doi.org/10.1016/0550-3213(94)00440-P}{{\em Nucl. Phys. B}
  {\bfseries 433} (1995) 501--554},
  \href{http://arxiv.org/abs/hep-th/9406055}{{\ttfamily arXiv:hep-th/9406055}}.

\bibitem{Gopakumar:1998ii}
R.~Gopakumar and C.~Vafa, ``{M theory and topological strings. 1.},''
  \href{http://arxiv.org/abs/hep-th/9809187}{{\ttfamily arXiv:hep-th/9809187}}.

\bibitem{Gopakumar:1998jq}
R.~Gopakumar and C.~Vafa, ``{M theory and topological strings. 2.},''
  \href{http://arxiv.org/abs/hep-th/9812127}{{\ttfamily arXiv:hep-th/9812127}}.

\bibitem{Chauhan:2026dss}
A.~Chauhan, M.~Cicoli, A.~Maharana, and P.~Piantadosi, ``{Flux Vacua Near the
  Boundary of Large Complex Structure},''
  \href{http://arxiv.org/abs/2607.20777}{{\ttfamily arXiv:2607.20777
  [hep-th]}}.

\bibitem{Bastian:2021eom}
B.~Bastian, T.~W. Grimm, and D.~van~de Heisteeg, ``{Modeling General Asymptotic
  Calabi{\textendash}Yau Periods},''
  \href{http://dx.doi.org/10.1002/prop.70010}{{\em Fortsch. Phys.} {\bfseries
  73} no.~7, (2025) e70010}, \href{http://arxiv.org/abs/2105.02232}{{\ttfamily
  arXiv:2105.02232 [hep-th]}}.

\bibitem{Bastian:2021hpc}
B.~Bastian, T.~W. Grimm, and D.~van~de Heisteeg, ``{Engineering small flux
  superpotentials and mass hierarchies},''
  \href{http://dx.doi.org/10.1007/JHEP02(2023)149}{{\em JHEP} {\bfseries 02}
  (2023) 149}, \href{http://arxiv.org/abs/2108.11962}{{\ttfamily
  arXiv:2108.11962 [hep-th]}}.

\bibitem{Bastian:2023shf}
B.~Bastian, D.~van~de Heisteeg, and L.~Schlechter, ``{Beyond large complex
  structure: quantized periods and boundary data for one-modulus
  singularities},'' \href{http://dx.doi.org/10.1007/JHEP07(2024)151}{{\em JHEP}
  {\bfseries 07} (2024) 151}, \href{http://arxiv.org/abs/2306.01059}{{\ttfamily
  arXiv:2306.01059 [hep-th]}}.

\bibitem{Gendler:2022ztv}
N.~Gendler, B.~Heidenreich, L.~McAllister, J.~Moritz, and T.~Rudelius,
  ``{Moduli space reconstruction and Weak Gravity},''
  \href{http://dx.doi.org/10.1007/JHEP12(2023)134}{{\em JHEP} {\bfseries 12}
  (2023) 134}, \href{http://arxiv.org/abs/2212.10573}{{\ttfamily
  arXiv:2212.10573 [hep-th]}}.

\bibitem{Gao:2025geq}
X.~Gao, Q.~Lou, and Y.-N. Wang, ``{Vacuum Tunneling from Conifold Transitions
  in IIB},'' \href{http://arxiv.org/abs/2505.15305}{{\ttfamily arXiv:2505.15305
  [hep-th]}}.

\bibitem{CaboBizet:2016uzv}
N.~Cabo~Bizet, O.~Loaiza-Brito, and I.~Zavala, ``{Mirror quintic vacua:
  hierarchies and inflation},''
  \href{http://dx.doi.org/10.1007/JHEP10(2016)082}{{\em JHEP} {\bfseries 10}
  (2016) 082}, \href{http://arxiv.org/abs/1605.03974}{{\ttfamily
  arXiv:1605.03974 [hep-th]}}.

\bibitem{Blumenhagen:2016bfp}
R.~Blumenhagen, D.~Herschmann, and F.~Wolf, ``{String Moduli Stabilization at
  the Conifold},'' \href{http://dx.doi.org/10.1007/JHEP08(2016)110}{{\em JHEP}
  {\bfseries 08} (2016) 110}, \href{http://arxiv.org/abs/1605.06299}{{\ttfamily
  arXiv:1605.06299 [hep-th]}}.

\bibitem{Demirtas:2022hqf}
M.~Demirtas, A.~Rios-Tascon, and L.~McAllister, ``{CYTools: A Software Package
  for Analyzing Calabi-Yau Manifolds},''
  \href{http://arxiv.org/abs/2211.03823}{{\ttfamily arXiv:2211.03823
  [hep-th]}}.

\bibitem{Nate:2026pfvs}
N.~MacFadden, ``pfvs.'' \url{https://github.com/natemacfadden/pfvs}, 2026.

\bibitem{Cole:2019enn}
A.~Cole, A.~Schachner, and G.~Shiu, ``{Searching the Landscape of Flux Vacua
  with Genetic Algorithms},''
  \href{http://dx.doi.org/10.1007/JHEP11(2019)045}{{\em JHEP} {\bfseries 11}
  (2019) 045}, \href{http://arxiv.org/abs/1907.10072}{{\ttfamily
  arXiv:1907.10072 [hep-th]}}.

\bibitem{Plauschinn:2023hjw}
E.~Plauschinn and L.~Schlechter, ``{Flux vacua of the mirror octic},''
  \href{http://dx.doi.org/10.1007/JHEP01(2024)157}{{\em JHEP} {\bfseries 01}
  (2024) 157}, \href{http://arxiv.org/abs/2310.06040}{{\ttfamily
  arXiv:2310.06040 [hep-th]}}.

\bibitem{Kreuzer:2000xy}
M.~Kreuzer and H.~Skarke, ``{Complete classification of reflexive polyhedra in
  four-dimensions},'' \href{http://dx.doi.org/10.4310/ATMP.2000.v4.n6.a2}{{\em
  Adv. Theor. Math. Phys.} {\bfseries 4} (2000) 1209--1230},
  \href{http://arxiv.org/abs/hep-th/0002240}{{\ttfamily arXiv:hep-th/0002240}}.

\bibitem{Moritz:2023jdb}
J.~Moritz, ``{Orientifolding Kreuzer-Skarke},''
  \href{http://arxiv.org/abs/2305.06363}{{\ttfamily arXiv:2305.06363
  [hep-th]}}.

\bibitem{Jefferson:2022ssj}
P.~Jefferson and M.~Kim, ``{On the intermediate Jacobian of M5-branes},''
  \href{http://dx.doi.org/10.1007/JHEP05(2024)180}{{\em JHEP} {\bfseries 05}
  (2024) 180}, \href{http://arxiv.org/abs/2211.00210}{{\ttfamily
  arXiv:2211.00210 [hep-th]}}.

\bibitem{vacuavault}
A.~Schachner, ``Vacua vault.''
  \url{https://huggingface.co/datasets/aschachner/vacua_vault}, 2026.

\bibitem{Denef:2008wq}
F.~Denef, ``{Les Houches Lectures on Constructing String Vacua},'' {\em Les
  Houches} {\bfseries 87} (2008) 483--610,
  \href{http://arxiv.org/abs/0803.1194}{{\ttfamily arXiv:0803.1194 [hep-th]}}.

\bibitem{Ebelt:2023clh}
J.~Ebelt, S.~Krippendorf, and A.~Schachner, ``{W0{\_}sample =
  np.random.normal(0,1)?},''
  \href{http://dx.doi.org/10.1016/j.physletb.2024.138786}{{\em Phys. Lett. B}
  {\bfseries 855} (2024) 138786},
  \href{http://arxiv.org/abs/2307.15749}{{\ttfamily arXiv:2307.15749
  [hep-th]}}.

\bibitem{Crino:2020qwk}
C.~Crin{\`o}, F.~Quevedo, and R.~Valandro, ``{On de Sitter String Vacua from
  Anti-D3-Branes in the Large Volume Scenario},''
  \href{http://dx.doi.org/10.1007/JHEP03(2021)258}{{\em JHEP} {\bfseries 03}
  (2021) 258}, \href{http://arxiv.org/abs/2010.15903}{{\ttfamily
  arXiv:2010.15903 [hep-th]}}.

\bibitem{CaboBizet:2024itt}
N.~Cabo~Bizet, O.~Loaiza-Brito, and Y.~Olgu{\'\i}n-Trejo, ``{Scale hierarchies
  near the conifold},''
  \href{http://dx.doi.org/10.1140/epjp/s13360-024-05248-2}{{\em Eur. Phys. J.
  Plus} {\bfseries 139} no.~6, (2024) 499},
  \href{http://arxiv.org/abs/2405.21032}{{\ttfamily arXiv:2405.21032
  [hep-th]}}.

\bibitem{Bakker:2023xkt}
B.~Bakker, T.~W. Grimm, C.~Schnell, and J.~Tsimerman, ``{Finiteness for
  self-dual classes in integral variations of Hodge structure},''
  \href{http://arxiv.org/abs/2112.06995}{{\ttfamily arXiv:2112.06995
  [math.AG]}}.

\bibitem{Grimm:2020cda}
T.~W. Grimm, ``{Moduli space holography and the finiteness of flux vacua},''
  \href{http://dx.doi.org/10.1007/JHEP10(2021)153}{{\em JHEP} {\bfseries 10}
  (2021) 153}, \href{http://arxiv.org/abs/2010.15838}{{\ttfamily
  arXiv:2010.15838 [hep-th]}}.

\bibitem{Grimm:2021vpn}
T.~W. Grimm, ``{Taming the landscape of effective theories},''
  \href{http://dx.doi.org/10.1007/JHEP11(2022)003}{{\em JHEP} {\bfseries 11}
  (2022) 003}, \href{http://arxiv.org/abs/2112.08383}{{\ttfamily
  arXiv:2112.08383 [hep-th]}}.

\bibitem{Grimm:2023lrf}
T.~W. Grimm and J.~Monnee, ``{Finiteness theorems and counting conjectures for
  the flux landscape},'' \href{http://dx.doi.org/10.1007/JHEP08(2024)039}{{\em
  JHEP} {\bfseries 08} (2024) 039},
  \href{http://arxiv.org/abs/2311.09295}{{\ttfamily arXiv:2311.09295
  [hep-th]}}.

\bibitem{Johnson:2008vn}
M.~C. Johnson and M.~Larfors, ``{An Obstacle to populating the string theory
  landscape},'' \href{http://dx.doi.org/10.1103/PhysRevD.78.123513}{{\em Phys.
  Rev. D} {\bfseries 78} (2008) 123513},
  \href{http://arxiv.org/abs/0809.2604}{{\ttfamily arXiv:0809.2604 [hep-th]}}.

\bibitem{Aguirre:2009tp}
A.~Aguirre, M.~C. Johnson, and M.~Larfors, ``{Runaway dilatonic domain
  walls},'' \href{http://dx.doi.org/10.1103/PhysRevD.81.043527}{{\em Phys. Rev.
  D} {\bfseries 81} (2010) 043527},
  \href{http://arxiv.org/abs/0911.4342}{{\ttfamily arXiv:0911.4342 [hep-th]}}.

\bibitem{Coudarchet:2026evb}
T.~Coudarchet, B.~Freivogel, B.~Hassfeld, and A.~Hebecker, ``{The Lorentzian
  Geometry of Tunneling in Global de Sitter at Late Time},''
  \href{http://arxiv.org/abs/2608.00159}{{\ttfamily arXiv:2608.00159
  [hep-th]}}.

\bibitem{Coudarchet:2026irf}
T.~Coudarchet, B.~Freivogel, B.~Hassfeld, and A.~Hebecker, ``{Bubble nucleation
  at the horizon: CDL done doubly well},''
  \href{http://arxiv.org/abs/2612.02575}{{\ttfamily arXiv:2612.02575
  [hep-th]}}.

\bibitem{Denef:2001xn}
F.~Denef, B.~R. Greene, and M.~Raugas, ``{Split attractor flows and the
  spectrum of BPS D-branes on the quintic},''
  \href{http://dx.doi.org/10.1088/1126-6708/2001/05/012}{{\em JHEP} {\bfseries
  05} (2001) 012}, \href{http://arxiv.org/abs/hep-th/0101135}{{\ttfamily
  arXiv:hep-th/0101135}}.

\bibitem{Chialva:2008zw}
D.~Chialva and U.~H. Danielsson, ``{Chain inflation revisited},''
  \href{http://dx.doi.org/10.1088/1475-7516/2008/10/012}{{\em JCAP} {\bfseries
  10} (2008) 012}, \href{http://arxiv.org/abs/0804.2846}{{\ttfamily
  arXiv:0804.2846 [hep-th]}}.

\bibitem{Yang:2012bs}
I.-S. Yang, ``{The Strong Multifield Slowroll Condition and Spiral
  Inflation},'' \href{http://dx.doi.org/10.1103/PhysRevD.85.123532}{{\em Phys.
  Rev. D} {\bfseries 85} (2012) 123532},
  \href{http://arxiv.org/abs/1202.3388}{{\ttfamily arXiv:1202.3388 [hep-th]}}.

\bibitem{Hebecker:2026FtermGeom}
A.~Hebecker, A.~Schachner, and G.~M. Sifo, ``{The Geometry of the F-term
  uplift},''. \emph{work in progress}.

\bibitem{Marchesano:2021gyv}
F.~Marchesano, D.~Prieto, and M.~Wiesner, ``{F-theory flux vacua at large
  complex structure},'' \href{http://dx.doi.org/10.1007/JHEP08(2021)077}{{\em
  JHEP} {\bfseries 08} (2021) 077},
  \href{http://arxiv.org/abs/2105.09326}{{\ttfamily arXiv:2105.09326
  [hep-th]}}.

\bibitem{Coudarchet:2022fcl}
T.~Coudarchet, F.~Marchesano, D.~Prieto, and M.~A. Urkiola, ``{Analytics of
  type IIB flux vacua and their mass spectra},''
  \href{http://dx.doi.org/10.1007/JHEP01(2023)152}{{\em JHEP} {\bfseries 01}
  (2023) 152}, \href{http://arxiv.org/abs/2212.02533}{{\ttfamily
  arXiv:2212.02533 [hep-th]}}.

\bibitem{Hebecker:2017lxm}
A.~Hebecker, P.~Henkenjohann, and L.~T. Witkowski, ``{Flat Monodromies and a
  Moduli Space Size Conjecture},''
  \href{http://dx.doi.org/10.1007/JHEP12(2017)033}{{\em JHEP} {\bfseries 12}
  (2017) 033}, \href{http://arxiv.org/abs/1708.06761}{{\ttfamily
  arXiv:1708.06761 [hep-th]}}.

\bibitem{Hebecker:2018fln}
A.~Hebecker, D.~Junghans, and A.~Schachner, ``{Large Field Ranges from Aligned
  and Misaligned Winding},''
  \href{http://dx.doi.org/10.1007/JHEP03(2019)192}{{\em JHEP} {\bfseries 03}
  (2019) 192}, \href{http://arxiv.org/abs/1812.05626}{{\ttfamily
  arXiv:1812.05626 [hep-th]}}.

\bibitem{jaxvacuagit}
A.~Schachner, ``Jaxvacua.'' \url{https://github.com/stringjax/jaxvacua}, 2026.

\bibitem{Witten:1993yc}
E.~Witten, ``{Phases of N=2 theories in two-dimensions},''
  \href{http://dx.doi.org/10.1016/0550-3213(93)90033-L}{{\em Nucl. Phys. B}
  {\bfseries 403} (1993) 159--222},
  \href{http://arxiv.org/abs/hep-th/9301042}{{\ttfamily arXiv:hep-th/9301042}}.

\bibitem{Aspinwall:1993nu}
P.~S. Aspinwall, B.~R. Greene, and D.~R. Morrison, ``{Calabi-Yau moduli space,
  mirror manifolds and space-time topology change in string theory},''
  \href{http://dx.doi.org/10.1016/0550-3213(94)90321-2}{{\em Nucl. Phys. B}
  {\bfseries 416} (1994) 414--480},
  \href{http://arxiv.org/abs/hep-th/9309097}{{\ttfamily arXiv:hep-th/9309097}}.

\bibitem{Morrison:1994fr}
D.~R. Morrison and M.~R. Plesser, ``{Summing the instantons: Quantum cohomology
  and mirror symmetry in toric varieties},''
  \href{http://dx.doi.org/10.1016/0550-3213(95)00061-V}{{\em Nucl. Phys. B}
  {\bfseries 440} (1995) 279--354},
  \href{http://arxiv.org/abs/hep-th/9412236}{{\ttfamily arXiv:hep-th/9412236}}.

\bibitem{Greene:1996cy}
B.~R. Greene, ``{String theory on Calabi-Yau manifolds},'' in {\em {Theoretical
  Advanced Study Institute in Elementary Particle Physics (TASI 96): Fields,
  Strings, and Duality}}, pp.~543--726.
\newblock 6, 1996.
\newblock \href{http://arxiv.org/abs/hep-th/9702155}{{\ttfamily
  arXiv:hep-th/9702155}}.

\bibitem{1997alg.geom..7008W}
P.~M.~H. {Wilson}, ``{Flops, Type III contractions and Gromov-Witten invariants
  on Calabi-Yau threefolds},''
  \href{http://dx.doi.org/10.48550/arXiv.alg-geom/9707008}{{\em arXiv e-prints}
  (July, 1997) alg--geom/9707008},
  \href{http://arxiv.org/abs/alg-geom/9707008}{{\ttfamily
  arXiv:alg-geom/9707008 [math.AG]}}.

\bibitem{Grimm:2021ckh}
T.~W. Grimm, E.~Plauschinn, and D.~van~de Heisteeg, ``{Moduli stabilization in
  asymptotic flux compactifications},''
  \href{http://dx.doi.org/10.1007/JHEP03(2022)117}{{\em JHEP} {\bfseries 03}
  (2022) 117}, \href{http://arxiv.org/abs/2110.05511}{{\ttfamily
  arXiv:2110.05511 [hep-th]}}.

\bibitem{Krippendorf:2026bjz}
S.~Krippendorf, M.~Larfors, Z.~Liu, A.~Schachner, and M.~Walden, ``{Towards a
  foundation model for Type IIB flux vacua},''
  \href{http://arxiv.org/abs/2611.19950}{{\ttfamily arXiv:2611.19950
  [hep-th]}}.

\end{thebibliography}\endgroup

\end{document}